\documentclass[aps,pra,reprint,aps,twocolumn,superscriptaddress,showkeys]{revtex4}

\usepackage{amsmath,amsthm,amssymb,graphicx,xcolor,float,makecell,multirow}

\usepackage{esint}
\usepackage[unicode=true]{hyperref}
\hypersetup{
     colorlinks=true,       		
     linkcolor=blue,          	
     citecolor=red,            
     urlcolor=magenta,           	
 }

\usepackage{mathrsfs,mathtools,mathdots,dsfont}
\usepackage{listings}
\usepackage{subfigure}

\newtheorem*{theorem*}{Theorem}

\newtheorem*{corollary*}{Corollary}

\newtheorem*{lemma*}{Lemma}

\newtheorem*{proposition*}{Example*}

\newtheorem*{conjecture*}{Conjecture}
\theoremstyle{definition}

\newtheorem*{definition*}{Definition}
\theoremstyle{remark}
\newtheorem{remark}{Remark}
\newtheorem*{remark*}{Remark}

\begin{document}

\title{A Genuinely Non-Abelian Plane-Wave Solution of the SU(2) Yang-Mills Equations}

\author{Yu-Xuan Zhang}
\affiliation{School of Physics, Nankai University, Tianjin 300071, People's Republic of China}

\author{Jing-Ling Chen}
\email{chenjl@nankai.edu.cn}
\affiliation{Theoretical Physics Division, Chern Institute of Mathematics, Nankai University, Tianjin 300071, People's Republic of
	 	China}

\date{\today}

\begin{abstract}
We construct and classify exact complex plane-wave solutions of the vacuum SU(2)
Yang--Mills equations using a simple ansatz for the gauge potentials. By
reducing the nonlinear Yang--Mills equations to algebraic constraint
conditions, we obtain a complete classification. For nonzero coupling and
nonvanishing transverse and color-space parameters, the solutions can be
reduced to a single fixed color generator by an SU(2) gauge transformation
if and only if \(\vec{\beta}\times\vec{\ell}=0\). Therefore, the genuinely
non-Abelian solutions are precisely those with
\(\vec{\beta}\times\vec{\ell}\neq0\), occurring in subbranches of Cases
(iii) and (vi). Their field strengths are of plane-wave type, satisfy the
standard dispersion relation \(\omega=ck\), and contain a nonlinear second
harmonic proportional to \((\vec{\beta}\times\vec{\ell})\cdot\vec{S}\).
Although their quadratic Lorentz invariants vanish, the gauge-invariant
Hermitian energy density can remain nonzero and exhibit a bounded
modulation. We also show that a common amplitude rescaling generates an
exact zero-action critical family connecting the vacuum to genuinely
non-Abelian waves, with the phase-averaged Hermitian energy density growing
nonlinearly with the amplitude.
We further extend the solutions to arbitrary smooth wave profiles and construct a complex external current that generates a non-Abelian pulse from vacuum. Using this pulse as a background, we obtain an explicit relation between a probe gluon's incoming and outgoing color amplitudes.
These results provide a complete and
transparent classification of Abelian-type and genuinely non-Abelian
propagating waves in SU(2) Yang--Mills theory.
\end{abstract}


\maketitle



\section{Introduction}

Since its formulation in 1954, Yang--Mills (YM) theory has stood as one of the cornerstones of modern theoretical physics, providing the mathematical framework for the standard model of particle physics through non-Abelian gauge groups~\cite{Yang1954}. The classical YM equations are inherently nonlinear due to the commutator term in the field strength. This nonlinearity, which distinguishes YM theory from the Abelian Maxwell theory, gives rise to a rich spectrum of phenomena but also renders the search for exact, propagating wave solutions a formidable challenge~\cite{Weinberg1995,Zee2010}.

The quest for exact solutions to YM equations has a long and distinguished history. Early efforts focused primarily on static or spherically symmetric configurations, leading to the discovery of magnetic monopoles~\cite{tHooft1974,Polyakov1974}, dyons~\cite{JuliaZee1975}, and instantons in Euclidean space via the self-duality condition~\cite{BPST1975,ADHM1978}. These solutions have profoundly influenced our understanding of non-perturbative phenomena such as vacuum tunneling and confinement. Extended solutions including flux tubes and vortex lines were also constructed~\cite{NielsenOlesen1973}. However, genuine wave solutions propagating in Minkowski spacetime --- the non-Abelian analogs of electromagnetic plane waves --- have remained comparatively scarce.

Early plane-wave solutions were studied by Wu and Yang~\cite{WuYang1969} and subsequently by Coleman~\cite{Coleman1977}, who found non-Abelian plane waves with special algebraic properties. These were later generalized in various directions~\cite{Guven1980,OhTeh1979,OhTeh1985,OhLaiTeh1986}. More recently, significant progress has been made by Rabinowitch, who identified a wide class of non-Abelian transverse progressive wave solutions to the SU(2) YM equations~\cite{Rabinowitch2024,Rabinowitch2025a,Rabinowitch2026,Rabinowitch2019}. These solutions are exact, obtained in closed form, and describe the propagation of non-Abelian waves with finite energies that can take any positive value~\cite{Rabinowitch2025a,Rabinowitch2026}. Despite these advances, many known wave-like solutions either reduce to Abelian waves in a suitable gauge or belong to special null-field classes~\cite{Coleman1977,Guven1980}. Truly propagating wave solutions that explicitly exploit the non-Abelian self-interaction structure of the YM equations and exhibit genuinely non-Abelian features remain relatively rare.

Parallel to the search for wave solutions, there has been growing interest in gauge potentials that couple to spin degrees of freedom. The concept of a spin vector potential, i.e., a gauge potential proportional to \((\vec{r}\times\vec{S})/r^2\), has been introduced in the study of spin-dependent Aharonov--Bohm effects~\cite{ChenFanXie2025}; see also \cite{Aharonov1959} for the original Aharonov--Bohm effect. Remarkably, recent work has shown that such spin-dependent potentials can serve as exact static solutions of the SU(2) YM equations~\cite{ZhouZhangOhChen2025a,ZhangChen2026a}. In particular, the gauge potential configuration
$\{\vec{A}=k (\vec{r}\times\vec{S})/{r^2}, \varphi=\kappa/r\}$,
where $\vec{S}=(S_x, S_y, S_z)$ is the vector of SU(2) generators, constitutes a local exact solution of the SU(2) YM equations on the punctured region $r\neq 0$~\cite{ZhouZhangOhChen2025a}. This observation naturally raises a compelling question: Can one extend this spin-dependent static solution to a propagating wave solution that preserves the spin-coupling structure while exhibiting genuine non-Abelian wave behavior?

In this work, we answer this question affirmatively. We propose a simple but powerful ansatz for the gauge potentials:
$\vec{A}(\vec{r},t)=\vec{\tau}\,{\rm e}^{{\rm i}(\vec{k}\cdot\vec{r}-\omega t)},\;
\varphi(\vec{r},t)=(\vec{\tau}\cdot\hat{k})\, {\rm e}^{{\rm i}(\vec{k}\cdot\vec{r}-\omega t)}$,
where $\vec{\tau}=\vec{R}_0 \openone+\vec{R}_1 S_x +\vec{R}_2 S_y+\vec{R}_3 S_z$ is a vector expanded by the SU(2) generators, and $\vec{R}_j$'s $(j=0, 1, 2, 3)$ being some constant vectors that are independent of $\vec{r}$. After setting the forms $\vec{R}_a = \beta_a\vec{u}+\ell_a\hat{k}$, $(a=1,2,3)$, with $\hat{k}=\vec{k}/k$, $\vec{u}\cdot \hat{k}=0$, $\vec{\beta}=(\beta_1, \beta_2, \beta_3)$ and $\vec{\ell}=(\ell_1, \ell_2, \ell_3)$, we find that the exact solutions of YM equations impose the constraint condition $g^2 (\vec{u}\cdot\vec{u})[(\vec{\ell}\cdot\vec{\beta})\vec{\beta}-(\vec{\beta}\cdot\vec{\beta}) \vec{\ell} ]=0$. By solving such a constraint condition, one obtains a complete classification of exact plane-wave solutions, which fall into the following two families.

\emph{Family I: Abelian Plane-Waves and Gauge-Equivalent Solutions.---}This family includes Cases~(i),~(ii),~(iv), and~(v), together with the subbranches of Cases~(iii) and~(vi) satisfying $\vec{\beta}\times\vec{\ell}=0$. For these solutions, the traceless gauge potentials contain only one fixed color generator, and the field strengths reduce to those of ordinary Maxwell's plane waves (possibly with matrix-valued amplitude factors). For special parameter choices, the field strengths can vanish entirely, corresponding to pure gauge configurations.

\emph{Family II: Genuinely Non-Abelian Plane-Waves.---}For $g\neq0$, this family consists of the subbranches with $\vec{u}\neq0$, $\vec{\beta}\neq0$, and $\vec{\beta}\times\vec{\ell}\neq0$. They occur in Case~(iii), where $\vec{u}\cdot\vec{u}=0$ corresponds to circular transverse polarization, and in Case~(vi), where $\vec{u}\cdot\vec{u}\neq0$, $\vec{\beta}\cdot\vec{\beta}=0$, $\vec{\ell}\cdot\vec{\beta}=0$, and $\ell \neq 0$. These solutions cannot be reduced to a single fixed color generator by an SU(2) gauge transformation. In the present gauge, the nonlinear self-interaction produces a second harmonic and can give rise to a bounded energy-density modulation, quantified below by the phase-averaged energy density and modulation depth. Their field strengths also have a null structure with vanishing quadratic Lorentz invariants, while the Hermitian energy density can remain nonzero. This family represents the main new result of our work.

The paper is organized as follows. In Sec.~\ref{sec:II}, we briefly review the YM equations and recast them in terms of the ``electric'' and ``magnetic'' fields. In Sec.~\ref{sec:III}, we derive the full set of constraint conditions by substituting our ansatz into the YM equations. In Sec.~\ref{sec:IV}, we solve these constraints and present the complete classification of exact wave solutions, discussing both the Abelian and genuinely non-Abelian branches in detail. In Sec.~\ref{sec:profiles}, we extend these solutions to arbitrary wave profiles and construct a source that generates a pulse. In Sec.~\ref{sec:V}, we discuss the physical properties of the solutions, including their energy distribution, and calculate how a probe gluon propagates through a non-Abelian pulse. Sec.~\ref{sec:VI} contains our conclusions.
\vspace{5mm}

\section{Brief Review of the YM Equations}\label{sec:II}

The YM equations in vacuum without sources are given by \cite{Yang1954}
      \begin{subequations}
            \begin{align}
                  & D_\mu {F}^{\mu\nu} \equiv\partial_\mu {F}^{\mu\nu}
                        + {\rm i} g \Bigl[{A}_\mu ,\ {F}^{\mu\nu}\Bigr]=0,
                        \label{eq:YM1a} \\
                  & D_\mu {F}_{\nu\gamma} +D_\nu {F}_{\gamma\mu}
                        +D_\gamma {F}_{\mu\nu} =0, \label{eq:YM1b}
            \end{align}
      \end{subequations}
with $\mu, \nu=0, 1, 2, 3$. Here the covariant derivative $D_{\mu}$ is defined as
\begin{eqnarray}\label{eq:cova}
D_{\mu}=\partial_{\mu}+ {\rm i} g {A}_{\mu},
\end{eqnarray}
and the field strength tensor is
      \begin{eqnarray}\label{eq:nonabelian}
            {F}_{\mu\nu} &=& \frac{1}{{\rm i} g} [D_\mu, D_\nu] \nonumber\\
            &=&\partial_\mu {A}_{\nu}
                  -\partial_\nu {A}_{\mu}
                  + {\rm i} g [{A}_{\mu},\ {A}_{\nu}],
      \end{eqnarray}
where $g$ is the gauge coupling parameter, ${A}_\mu=(\varphi, -\vec{A})$, $\varphi$ is the scalar potential, and $\vec{A}=(A_x, A_y, A_z)$, or $\vec{A}=(A_1, A_2, A_3)$, is the vector potential. In this work, the gauge potentials are allowed to be complex-valued. We take the gauge transformations to belong to the SU(2) gauge group,
\begin{eqnarray}\label{eq:SU2-gauge-transform}
{\cal U}(x)\in {\rm SU}(2),\qquad {\cal U}^{\dagger}{\cal U}=\openone,
\end{eqnarray}
under which
\begin{eqnarray}
A_\mu\longrightarrow A_\mu^{{\cal U}}={\cal U}A_\mu{\cal U}^{-1}+\frac{1}{{\rm i}g}{\cal U}(\partial_\mu{\cal U}^{-1}).
\end{eqnarray}
In the following, all gauge transformations are understood in this SU(2) sense, while the complex field configurations are considered directly. The identity component commutes with the SU(2) generators and gives a decoupled Abelian part; the gauge-reducibility discussion below therefore refers to the traceless color part. The matrix form of field tensors $F_{\mu\nu}$ is given by \cite{1999Jackson}
   \begin{equation}
       F_{\mu\nu}=\begin{bmatrix}
            0 & {E}_x & {E}_y & {E}_z \\
            -{E}_x & 0 & -{B}_z & {B}_y \\
            -{E}_y & {B}_z & 0 & -{B}_x \\
            -{E}_z & -{B}_y & {B}_x & 0
      \end{bmatrix},
   \end{equation}
%
Based on which, we can have the vector forms of ``magnetic'' field and ``electric'' field as
            \begin{eqnarray}\label{eq:mag-2}
                  \vec{{B}} &=& \vec{\nabla}\times\vec{{A}}
                        - {\rm i} g\left(\vec{{A}}\times\vec{{A}}\right),
                        \nonumber\\
                  \vec{{E}} &=& -\dfrac{1}{c}
                              \dfrac{\partial\,\vec{{A}}}{\partial\,t}
                        -\vec{\nabla}\varphi- {\rm i} g \left[\varphi,\ \vec{{A}}
                        \right],
            \end{eqnarray}
with $c$ being the speed of light in vacuum. Accordingly, we can write down the YM equations in terms of $\{\vec{B}, \vec{E}, \vec{A}, \varphi\}$ as

\onecolumngrid

      \begin{subequations}
            \begin{eqnarray}
                  && \vec{\nabla}\cdot\vec{E}\ {-}\boxed{{\rm i} g\Bigl(
                        \vec{A}\cdot\vec{E}
                        -\vec{E}\cdot\vec{A}\Bigr)}=0, \label{eq:DivEYM-a} \\
                  && -\dfrac{1}{c} \dfrac{\partial \vec{B}}{\partial\,t}
                        -\vec{\nabla}\times\vec{E} {-}\boxed{{\rm i} g\biggl(\Bigl[\varphi,\
                                    \vec{B}\Bigr]
                              -\vec{A}\times\vec{E}
                              -\vec{E}\times\vec{A}\biggr)}=0, \label{eq:CurlEYM} \\
                  && \vec{\nabla}\cdot\vec{B}\ {-}\boxed{{\rm i} g\Bigl(
                        \vec{A}\cdot\vec{B}
                        -\vec{B}\cdot\vec{A}\Bigr)}=0, \label{eq:DivBYM} \\
                  && -\dfrac{1}{c} \dfrac{\partial \vec{E}}{\partial\,t}
                        +\vec{\nabla}\times\vec{B}  {-}\boxed{{\rm i} g\biggl(\Bigl[\varphi,\
                                    \vec{E}\Bigr]
                              +\vec{A}\times\vec{B}
                              +\vec{B}\times\vec{A}\biggr)}=0. \label{eq:CurlBYM-a}
            \end{eqnarray}
      \end{subequations}
\vspace{5mm}
\twocolumngrid
\vspace{5mm}

\noindent Here the YM equation (\ref{eq:YM1a}) yields Eq. (\ref{eq:DivEYM-a}) and Eq. (\ref{eq:CurlBYM-a}), the YM equation (\ref{eq:YM1b}) is just the Bianchi identity, which yields Eq. (\ref{eq:CurlEYM}) and Eq. (\ref{eq:DivBYM}).

If one neglects the ``boxed'' terms (or let $g=0$), then Eqs. (\ref{eq:DivEYM-a})-(\ref{eq:CurlBYM-a}) reduce to the usual forms of Maxwell's equations (in vacuum without sources) as follows:
\begin{subequations}
            \begin{eqnarray}
                  && \vec{\nabla}\cdot\vec{{E}}=0, \label{eq:DivEYM-M} \\
                  && -\dfrac{1}{c} \dfrac{\partial \vec{{B}}}{\partial\,t}
                        -\vec{\nabla}\times\vec{{E}}=0, \label{eq:CurlEYM-M} \\
                  && \vec{\nabla}\cdot\vec{{B}}=0, \label{eq:DivBYM-M} \\
                  && -\dfrac{1}{c} \dfrac{\partial \vec{E}}{\partial\,t}
                        +\vec{\nabla}\times\vec{{B}}=0. \label{eq:CurlBYM-M}
            \end{eqnarray}
\end{subequations}

Eq. (\ref{eq:CurlEYM}) and Eq. (\ref{eq:DivBYM}) are originated from the Bianchi identity (\ref{eq:YM1b}), which is automatically satisfied.
Therefore, to find the exact solutions of the YM equations, we only need to focus on Eq. (\ref{eq:DivEYM-a}) and Eq. (\ref{eq:CurlBYM-a}),
which are the generalized Gauss's law and Amp\`ere's law, respectively.

In the following, we study complex-valued solutions of the YM equations. The equations have the same differential and commutator structure as in the real-valued case. Studying these solutions helps us understand the solution structure of the equations and, equivalently, the stationary-point structure of the YM action. For example, semiclassical analysis starts with stationary configurations of the action and examines fluctuations around them. After analytic continuation of the action to complex field configurations, its stationary equation remains Eq.~(\ref{eq:YM1a}), so these solutions provide exact backgrounds for such an analysis. Complex self-dual plane-wave backgrounds have already been used to calculate one-loop scattering amplitudes~\cite{AdamoIldertonMacLeod2021}. In Discussion~4, we calculate how a probe gluon propagates through a non-Abelian pulse. This example shows how varying the background amplitude can affect the probe even though the classical action remains zero.

The solutions also have a real, nonnegative, SU(2)-gauge-invariant Hermitian energy density. In Discussion~3, we use this density to examine their energy distribution and the effects of the non-Abelian interaction.

\onecolumngrid

\section{The Constraint Conditions}\label{sec:III}

In this section, we come to work out the constraint conditions based on Eq. (\ref{eq:DivEYM-a}) and Eq. (\ref{eq:CurlBYM-a}).
Similar to Ref. \cite{Fan2024}, for the vector potential $\vec{{A}}(\vec{r},t)$ and the scalar potential $\varphi (\vec{r},t)$, we set the simple ansatz as
\begin{eqnarray}\label{eq:ansatz}
\vec{{A}}(\vec{r},t) &=& \vec{\tau}\,{\rm e}^{{\rm i}\,(\vec{k}\cdot\vec{r}-\omega\,t)}, \nonumber\\
\varphi (\vec{r},t)&=& \vec{{A}}(\vec{r},t) \cdot \hat{k}= (\vec{\tau}\cdot \hat{k}) \,{\rm e}^{{\rm i}\,(\vec{k}\cdot\vec{r}-\omega\,t)},
\end{eqnarray}
where $t$ is time, $\vec{r}=(x, y, z)$ is the position, $\omega$ is the frequency, $\vec{k}=(k_x, k_y, k_z)$ is the wave vector, $k=|\vec{k}|$ is the wave number, $\hat{k}=\vec{k}/k$ is the propagation direction, and $\vec{\tau}=(\tau_x, \tau_y, \tau_z)$ is a certain vector, which is independent of $\vec{r}$. In the following, let us derive the \emph{constraint conditions} step by step.

\emph{Step 1.---Separation of Time $t$ and Position $\vec{r}$.} Let the vector potential and the scalar potential be
      \begin{eqnarray}
            \vec{{A}}(\vec{r},t) &=& \vec{{A}}(\vec{r})\,{\rm e}^{
                  -{\rm i}\,\omega\,t}, \nonumber\\
            \varphi (\vec{r},t)&=& \varphi(\vec{r})\,{\rm e}^{-{\rm i}\,\omega\,t},
      \end{eqnarray}
which implies that spatial part and time part can be separated in $\vec{\mathcal{A}}(\vec{r},t)$ and $\varphi(\vec{r},t)$. After denoting
      \begin{eqnarray}
            &&  \vec{\mathcal{M}}\equiv\vec{\mathcal{M}}(\vec{r})=\vec{{A}}(\vec{r})
                  \times\vec{{A}}(\vec{r}), \\
           && \vec{\mathcal{N}}\equiv\vec{\mathcal{N}}(\vec{r})= \left[ \varphi(\vec{r}),\ \vec{{A}}(\vec{r})
                        \right],
      \end{eqnarray}
we then have
      \begin{equation}
            \vec{{A}}(\vec{r},t)\times\vec{{A}}(\vec{r},t)=\vec{\mathcal{M}}\,
                  {\rm e}^{-{\rm i}\,2\,\omega\,t},
      \end{equation}
Consequently, we have the ``magnetic'' field as
      \begin{eqnarray}\label{eq:B-1}
             \vec{{B}}&=&\vec{\nabla}\times\vec{{A}}(\vec{r},t)
                  -{\rm i}\,g\; \vec{{A}}(\vec{r},t)\times\vec{{A}}(\vec{r},t)\nonumber\\
            &=&\Big[\vec{\nabla}\times\vec{{A}}(\vec{r})\Big]
                        {\rm e}^{-{\rm i}\,\omega\,t}
                  -{\rm i}\,g\,\vec{\mathcal{M}}\,{\rm e}^{
                        -{\rm i}\,2\,\omega\,t}
      \end{eqnarray}
and the ``electric'' field as
      \begin{eqnarray}\label{eq:E-1}
                   \vec{{E}}&=&-\dfrac{1}{c}
                        \dfrac{\partial\,\vec{{A}}}{\partial\,t}
                              -\vec{\nabla}\varphi-{\rm i}\,g\left[
                                    \varphi,\ \vec{{A}}\right]\nonumber\\
                  &=&{\rm i}\,k\,\vec{{A}}(\vec{r})\,{\rm e}^{
                              -{\rm i}\,\omega\,t}
                        -\Big[\vec{\nabla}\varphi(\vec{r})\Big]{\rm e}^{
                              -{\rm i}\,\omega\,t}
                        - {\rm i}g\,\vec{\mathcal{N}}\,{\rm e}^{
                              -{\rm i}\,2\,\omega\,t},
\end{eqnarray}
with the dispersion relation
\begin{eqnarray}
k=\frac{\omega}{c}.
\end{eqnarray}

\emph{Step 2.---Constraint Conditions Obtained from Eq. (\ref{eq:DivEYM-a}).} After substituting Eq. (\ref{eq:E-1}) into Eq. (\ref{eq:DivEYM-a}), we have
  \begin{eqnarray}
  &&\vec{\nabla}\cdot\vec{{E}} - {\rm i}\,
  g\Bigl(\vec{{A}}\cdot
                                          \vec{{E}}
                                    -\vec{{E}}\cdot
                                          \vec{{A}}\Bigr) \nonumber\\
                        &=& \biggl\{{\rm i}\,k\Big[\vec{\nabla}\cdot
                                          \vec{{A}}(\vec{r})\Big]
                                    -\nabla^2 \varphi(\vec{r})\biggr\}
                                          {\rm e}^{-{\rm i}\,\omega\,t}  -{\rm i}\,g\biggl\{\varphi(\vec{r})\Big[
                                          \vec{\nabla}\cdot
                                                \vec{{A}}(\vec{r})
                                          \Big]
                                    -\Big[\vec{\nabla}\cdot
                                          \vec{{A}}(\vec{r})\Big]
                                                \varphi(\vec{r})
                                    \biggr\}{\rm e}^{-{\rm i}\,2\,
                                          \omega\,t} \nonumber\\
                               &&\textcolor{black}{-{2\rm i}\,g\bigg\{
                                          \Big[\vec{\nabla}\varphi(\vec{r})
                                                \Big]\cdot\vec{{A}}(
                                                      \vec{r})
                                          -\vec{{A}}(\vec{r})\cdot
                                                \Big[\vec{\nabla}\varphi(
                                                      \vec{r})\Big]\bigg\}
                                    {\rm e}^{-{\rm i}\,2\,\omega\,t}} -g^2 \Big[\vec{{A}}(
                                          \vec{r})\cdot\vec{\mathcal{N}}
                                    -\vec{\mathcal{N}}\cdot
                                          \vec{{A}}(\vec{r})
                                    \Big]{\rm e}^{-{\rm i}\,3\,\omega\,t}=0,
                  \end{eqnarray}
 which holds for arbitrary $\omega$, then we arrive at the following three constraint equations:

 \begin{eqnarray}\label{eq:cond-1a}
&& {\rm i}\,k\Big[\vec{\nabla}\cdot \vec{{A}}(\vec{r})\Big]-\nabla^2 \varphi(\vec{r})=0, \nonumber\\
&&  g\biggl\{\varphi(\vec{r})\Big[\vec{\nabla}\cdot \vec{{A}}(\vec{r}) \Big]
-\Big[\vec{\nabla}\cdot \vec{{A}}(\vec{r})\Big] \varphi(\vec{r}) +\textcolor{black}{2\,\Big[\vec{\nabla}\varphi(\vec{r})\Big]\cdot\vec{{A}}(\vec{r})
-2 \vec{{A}}(\vec{r})\cdot \Big[\vec{\nabla}\varphi(\vec{r})\Big]}\bigg\} =0, \nonumber\\
&& g^2 \Big[\vec{{A}}(
\vec{r})\cdot\vec{\mathcal{N}}-\vec{\mathcal{N}}\cdot\vec{{A}}(\vec{r})\Big]=0.
\end{eqnarray}

\emph{Step 3.---Constraint Conditions Obtained from Eq. (\ref{eq:CurlBYM-a}).} Because
\begin{eqnarray}
\dfrac{1}{c} \dfrac{\partial \vec{E}}{\partial\,t}
&=&\dfrac{1}{c} \dfrac{\partial}{\partial\,t}
                                    \biggl\{{\rm i}\,k\,
                                          \vec{{A}}(\vec{r})\,
                                          {\rm e}^{-{\rm i}\,\omega\,t}
                                    -\Big[\vec{\nabla}\varphi(\vec{r})\Big]
                                          {\rm e}^{-{\rm i}\,\omega\,t}
                                    -{\rm i}g\,\vec{\mathcal{N}}\,{\rm e}^{
                                          -{\rm i}\,2\,\omega\,t}\biggr\} \nonumber\\
&=& k^2 \vec{{A}}(\vec{r})\,{\rm e}^{
                                          -{\rm i}\,\omega\,t}
                                    +{\rm i}\,k\Big[\vec{\nabla}\varphi(
                                          \vec{r})\Big]{\rm e}^{-{\rm i}\,
                                                \omega\,t}
                                    -2\,k\,g\,
                                          \vec{\mathcal{N}}\,{\rm e}^{
                                                -{\rm i}\,2\,\omega\,t},
\end{eqnarray}

\begin{eqnarray}
                               \vec{\nabla}\times\vec{{B}}
                              &=&\vec{\nabla}\times\biggl\{
                                    \Big[\vec{\nabla}\times
                                                \vec{{A}}(\vec{r})
                                                \Big]{\rm e}^{-{\rm i}\,
                                                      \omega\,t}
                                          -{\rm i}\,g\,\vec{\mathcal{M}}\,
                                                {\rm e}^{-{\rm i}\,2\,
                                                      \omega\,t}\biggr\}
                              =\vec{\nabla}\times\Big[\vec{\nabla}
                                          \times\vec{{A}}(\vec{r})
                                          \Big]{\rm e}^{-{\rm i}\,\omega\,t}
                                    -{\rm i}\,g\bigl(\vec{\nabla}\times
                                          \vec{\mathcal{M}}\bigr){\rm e}^{
                                                -{\rm i}\,2\,\omega\,t} \nonumber\\
                              &=& \biggl\{\vec{\nabla}\Big[\vec{\nabla}\cdot
                                                \vec{{A}}(\vec{r})
                                                \Big]
                                          -\nabla^2 \vec{{A}}(
                                                \vec{r})\biggr\}{\rm e}^{
                                                      -{\rm i}\,\omega\,t}
                                    -{\rm i}\,g\bigl(\vec{\nabla}\times
                                          \vec{\mathcal{M}}\bigr){\rm e}^{
                                                -{\rm i}\,2\,\omega\,t}.
\end{eqnarray}

\begin{eqnarray}
                               \Bigl[\varphi,\ \vec{{E}}\Bigr]
                              &=&\bigg[\varphi(\vec{r})\,{\rm e}^{
                                          -{\rm i}\,\omega\,t},\
                                    {\rm i}\,k\,\vec{{A}}(\vec{r})\,
                                          {\rm e}^{-{\rm i}\,\omega\,t}
                                    -\Big\{\vec{\nabla}\varphi(\vec{r})
                                          \Big\}{\rm e}^{-{\rm i}\,
                                                \omega\,t}
                                    -{\rm i}\, g\,\vec{\mathcal{N}}\,{\rm e}^{
                                          -{\rm i}\,2\,\omega\,t}\bigg] \nonumber\\
                              &=& {\rm i}\,k\Big[\varphi(\vec{r}),\
                                          \vec{{A}}(\vec{r})\Big]
                                          {\rm e}^{-{\rm i}\,2\,\omega\,t}
                                    -\Big[\varphi(\vec{r}),\ \vec{\nabla}
                                          \varphi(\vec{r})\Big]{\rm e}^{
                                          -{\rm i}\,2\,\omega\,t}
                                    -{\rm i}\,g\,\Big[\varphi(\vec{r}),\
                                          \vec{\mathcal{N}}\Big]{\rm e}^{
                                                -{\rm i}\,3\,\omega\,t},
\end{eqnarray}

\begin{eqnarray}
                              && \vec{{A}}\times\vec{{B}}
                                    +\vec{{B}}\times
                                          \vec{{A}} \nonumber\\
                              &=& \vec{{A}}(\vec{r})\,{\rm e}^{
                                          -{\rm i}\,\omega\,t} \times
                                    \biggl\{\Big[\vec{\nabla}\times
                                                \vec{{A}}(\vec{r})
                                                \Big]{\rm e}^{-{\rm i}\,
                                                      \omega\,t}
                                          -{\rm i}\,g\,\vec{\mathcal{M}}\,
                                                {\rm e}^{-{\rm i}\,2\,
                                                      \omega\,t}\biggr\}
                                    +\biggl\{\Big[\vec{\nabla}\times
                                                      \vec{{A}}(
                                                            \vec{r})
                                                      \Big]{\rm e}^{-{\rm i}
                                                            \,\omega\,t}
                                                -{\rm i}\,g\,
                                                      \vec{\mathcal{M}}\,
                                                      {\rm e}^{-{\rm i}\,2\,
                                                            \omega\,t}
                                          \biggr\}\times\vec{{A}}(
                                                \vec{r})\,{\rm e}^{-{\rm i}
                                                      \,\omega\,t} \nonumber\\
                              &=& \biggl\{\vec{{A}}(\vec{r})\times
                                          \Big[\vec{\nabla}\times
                                                \vec{{A}}(\vec{r})
                                                \Big]
                                          +\Big[\vec{\nabla}\times
                                                \vec{{A}}(\vec{r})
                                                \Big]\times
                                                      \vec{{A}}(
                                                            \vec{r})
                                          \biggr\}{\rm e}^{-{\rm i}\,2\,
                                                \omega\,t}
                                    -{\rm i}\,g\Big[\vec{{A}}(
                                          \vec{r})\times\vec{\mathcal{M}}
                                          +\vec{\mathcal{M}}\times
                                                \vec{{A}}(\vec{r})
                                          \Big]{\rm e}^{-{\rm i}\,3\,
                                                \omega\,t},
\end{eqnarray}
then we have
\begin{eqnarray}
&& -\dfrac{1}{c} \dfrac{\partial \vec{{E}}}{\partial\,t}
                                    +\vec{\nabla}\times\vec{{B}}
                                    {-}{\rm i}\,g\biggl(\Bigl[\varphi,\
                                                \vec{{E}}\Bigr]
                                          +\vec{{A}}\times
                                                \vec{{B}}
                                          +\vec{{B}}\times
                                                \vec{{A}}\biggr) \nonumber\\
                              &=& -k^2 \vec{{A}}(\vec{r})\,{\rm e}^{
                                          -{\rm i}\,\omega\,t}
                                    -{\rm i}\,k\Big[\vec{\nabla}\varphi(
                                          \vec{r})\Big]{\rm e}^{-{\rm i}\,
                                                \omega\,t}
                                    +\biggl\{\vec{\nabla}\Big[
                                          \vec{\nabla}\cdot
                                                \vec{{A}}(\vec{r})
                                          \Big]-\nabla^2 \vec{{A}}(
                                                \vec{r})\biggr\}{\rm e}^{
                                                      -{\rm i}\,\omega\,t} \nonumber\\
                               &     & + \textcolor{black}{3}g\,k \,
                                          \vec{\mathcal{N}}
                                          {\rm e}^{-{\rm i}\,2\,\omega\,t}
                                    {-}{\rm i}\,g\biggl\{\vec{{A}}(
                                          \vec{r})\times\Big[\vec{\nabla}
                                                \times\vec{{A}}(
                                                      \vec{r})\Big]
                                          +\Big[\vec{\nabla}\times
                                                \vec{{A}}(\vec{r})
                                                \Big]\times
                                                      \vec{{A}}(
                                                            \vec{r})
                                          \biggr\}{\rm e}^{-{\rm i}\,2\,
                                                \omega\,t} \nonumber\\
                                &    & -{\rm i}\,g\bigl(\vec{\nabla}\times
                                          \vec{\mathcal{M}}\bigr){\rm e}^{
                                                -{\rm i}\,2\,\omega\,t}
                                    {+}{\rm i}\,g\Big[\varphi(\vec{r}),\
                                          \vec{\nabla}\varphi(\vec{r})\Big]
                                          {\rm e}^{-{\rm i}\,2\,\omega\,t}
                                          \nonumber\\
                                 &   & {-}g^2 \,\Big[
                                          \varphi(\vec{r}),\
                                          \vec{\mathcal{N}}\Big]{\rm e}^{
                                                -{\rm i}\,3\,\omega\,t}
                                    {-}g^2 \Big[\vec{{A}}(
                                          \vec{r})\times\vec{\mathcal{M}}
                                          +\vec{\mathcal{M}}\times
                                                \vec{{A}}(\vec{r})
                                          \Big]{\rm e}^{-{\rm i}\,3\,
                                                \omega\,t}=0.
\end{eqnarray}
 Similarly, due to the arbitrariness of $\omega$, we arrive at the following three constraint equations:
 \begin{eqnarray}\label{eq:cond-2b}
&&  \biggl\{\vec{\nabla}\Big[\vec{\nabla}\cdot
                                                \vec{{A}}(\vec{r})
                                          \Big]-\nabla^2 \vec{{A}}(
                                                \vec{r})\biggr\}-k^2 \vec{{A}}(\vec{r})  -{\rm i}\,k\Big[\vec{\nabla}\varphi(
                                          \vec{r})\Big]
                                    =0, \nonumber\\
&& g \left\{\textcolor{black}{3}\,k \,\vec{\mathcal{N}}
{-}{\rm i}\, \vec{{A}}(\vec{r})\times\Big[\vec{\nabla}
                                                \times\vec{{A}}(
                                                      \vec{r})\Big]
                                          {-}{\rm i}\, \Big[\vec{\nabla}\times
                                                \vec{{A}}(\vec{r})
                                                \Big]\times
                                                      \vec{{A}}(
                                                            \vec{r})
                                           -{\rm i}\,\bigl(\vec{\nabla}\times
                                          \vec{\mathcal{M}}\bigr)
                                    {+}{\rm i}\,\Big[\varphi(\vec{r}),\
                                          \vec{\nabla}\varphi(\vec{r})\Big] \right\}=0, \nonumber\\
&& g^2 \, \left\{\Big[
                                          \varphi(\vec{r}),\
                                          \vec{\mathcal{N}}\Big]
                                    + \vec{{A}}(
                                          \vec{r})\times\vec{\mathcal{M}}
                                          +\vec{\mathcal{M}}\times
                                                \vec{{A}}(\vec{r})
                                           \right\}=0.
\end{eqnarray}

\emph{Step 4.---The Six Constraint Conditions.} In summary, based on Eq. (\ref{eq:cond-1a}) and Eq. (\ref{eq:cond-2b}), to obtain exact solutions of the YM equations we have the six \emph{constraint conditions} as follows
\begin{subequations}
\begin{align}
& {\rm i}\,k\Big[\vec{\nabla}\cdot \vec{{A}}(\vec{r})\Big]-\nabla^2 \varphi(\vec{r})=0, \label{eq:con-1}\\
&  \biggl\{\vec{\nabla}\Big[\vec{\nabla}\cdot
                                                \vec{{A}}(\vec{r})
                                          \Big]-\nabla^2 \vec{{A}}(
                                                \vec{r})\biggr\}-k^2 \vec{{A}}(\vec{r})  -{\rm i}\,k\Big[\vec{\nabla}\varphi(
                                          \vec{r})\Big]
                                    =0, \label{eq:con-2}\\
&  g\biggl\{\varphi(\vec{r})\Big[\vec{\nabla}\cdot \vec{{A}}(\vec{r}) \Big]
-\Big[\vec{\nabla}\cdot \vec{{A}}(\vec{r})\Big] \varphi(\vec{r})
+\textcolor{black}{2\,\Big[\vec{\nabla}\varphi(\vec{r})\Big]\cdot\vec{{A}}(\vec{r})
-2 \vec{{A}}(\vec{r})\cdot \Big[\vec{\nabla}\varphi(\vec{r})\Big]}\bigg\} =0, \label{eq:con-3}\\
& g \left\{\textcolor{black}{3}\,k \,\vec{\mathcal{N}}
{-}{\rm i}\, \vec{{A}}(\vec{r})\times\Big[\vec{\nabla}
                                                \times\vec{{A}}(
                                                      \vec{r})\Big]
                                          {-}{\rm i}\, \Big[\vec{\nabla}\times
                                                \vec{{A}}(\vec{r})
                                                \Big]\times
                                                      \vec{{A}}(
                                                            \vec{r})
                                           -{\rm i}\,\bigl(\vec{\nabla}\times
                                          \vec{\mathcal{M}}\bigr)
                                    {+}{\rm i}\,\Big[\varphi(\vec{r}),\
                                          \vec{\nabla}\varphi(\vec{r})\Big] \right\}=0, \label{eq:con-4}\\
& g^2 \Big[\vec{{A}}(
\vec{r})\cdot\vec{\mathcal{N}}-\vec{\mathcal{N}}\cdot\vec{{A}}(\vec{r})\Big]=0, \label{eq:con-5}\\
& g^2 \, \left\{\Big[
                                          \varphi(\vec{r}),\
                                          \vec{\mathcal{N}}\Big]
                                    + \vec{{A}}(
                                          \vec{r})\times\vec{\mathcal{M}}
                                          +\vec{\mathcal{M}}\times
                                                \vec{{A}}(\vec{r})
                                           \right\}=0. \label{eq:con-6}
\end{align}
\end{subequations}
Totally, we have two $g^0$-term constraint conditions, two $g^1$-term constraint conditions, and two $g^2$-term constraint conditions.

\vspace{5mm}
\twocolumngrid
\vspace{5mm}

\section{Solving the Constraint Conditions}\label{sec:IV}

\subsection{The U(1) Waves}

In this subsection, let us study the U(1) waves, i.e., the usual electromagnetic wave. In this situation, one has $g=0$, essentially we only need to consider the Maxwell's equations. From the viewpoint of mathematics, for Eq. (\ref{eq:con-1}) - Eq. (\ref{eq:con-6}) we only need to consider the first two constraint conditions, namely, Eq. (\ref{eq:con-1}) and (\ref{eq:con-2}).

Now we set the vector potential $\vec{{A}}(\vec{r})$ and the scalar potential $\varphi (\vec{r})$ to be
\begin{eqnarray}\label{eq:setting}
\vec{{A}}(\vec{r}) &=& \vec{\tau}\,{\rm e}^{{\rm i}\,\vec{k}\cdot \vec{r}}, \nonumber\\
\varphi (\vec{r})&=& (\vec{\tau}\cdot \hat {k})\,{\rm e}^{{\rm i}\,\vec{k}\cdot \vec{r}} \equiv \vec{{A}}(\vec{r}) \cdot \hat{k},
\end{eqnarray}
One finds that, under the setting (\ref{eq:setting}), Eqs. (\ref{eq:con-1}) and (\ref{eq:con-2}) are automatically satisfied for any vector $\vec{\tau}$. The verifications are given below.

\begin{remark} \textcolor{black}{Verification of Eq. (\ref{eq:con-1}).} We can have
\begin{eqnarray}
{\rm i} k \left[\vec{\nabla}\cdot \vec{{A}}(\vec{r})\right]  &=&  {\rm i} k \left[\tau_x \frac{\partial \, {\rm e}^{{\rm i}\,\vec{k}\cdot \vec{r}}}{\partial x} +
\tau_y \frac{\partial \, {\rm e}^{{\rm i}\,\vec{k}\cdot \vec{r}}}{\partial y} +\tau_z \frac{\partial \, {\rm e}^{{\rm i}\,\vec{k}\cdot \vec{r}}}{\partial z} \right] \nonumber\\
&=&  {\rm i} k \left[ {\rm i} (\vec{\tau} \cdot \vec{k}) {\rm e}^{{\rm i}\,\vec{k}\cdot \vec{r}}\right]=
-k^2 (\vec{\tau} \cdot \hat{k}) {\rm e}^{{\rm i}\,\vec{k}\cdot \vec{r}}, \nonumber\\
\nabla^2 \varphi(\vec{r})&=& -k^2 (\vec{\tau} \cdot \hat{k}) {\rm e}^{{\rm i}\,\vec{k}\cdot \vec{r}},
\end{eqnarray}
thus Eq. (\ref{eq:con-1}) is satisfied for any vector $\vec{\tau}$. $\blacksquare$
\end{remark}

\begin{remark} \textcolor{black}{Verification of Eq. (\ref{eq:con-2}).} We can have
\begin{eqnarray}
&\vec{\nabla}\Big[\vec{\nabla}\cdot \vec{{A}}(\vec{r})\Big] =  \vec{\nabla}\Big[{\rm i} k (\vec{\tau} \cdot \hat{k}) {\rm e}^{{\rm i}\,\vec{k}\cdot \vec{r}}\Big]= {\rm i}\,k\Big[\vec{\nabla}\varphi(\vec{r})\Big], \nonumber\\
&\nabla^2 \vec{{A}}(\vec{r}) = \vec{\tau}\, \nabla^2
\left[{\rm e}^{{\rm i}\,\vec{k}\cdot \vec{r}}\right]=-k^2 \vec{\tau} {\rm e}^{{\rm i}\,\vec{k}\cdot \vec{r}}=-k^2 \vec{{A}}(\vec{r}),
\end{eqnarray}
thus
Eq. (\ref{eq:con-2}) is satisfied for any vector $\vec{\tau}$. $\blacksquare$
\end{remark}

\begin{remark} {The Plane Waves $\vec{{B}}(\vec{r},t)$ and $\vec{{E}}(\vec{r},t)$.}
In this case, we can calculate the magnetic field and the electric field. For the U(1) case, we can take
\begin{eqnarray}
\vec{\tau}= \vec{R}_0,
\end{eqnarray}
where $\vec{R}_0$ is an ordinary (real) vector and physically represents the amplitude of $\vec{A}(\vec{r})$.  Then one has
\begin{eqnarray}
\vec{{A}}(\vec{r},t) &=& \vec{\tau}\,{\rm e}^{{\rm i}\,(\vec{k}\cdot\vec{r}-\omega\,t)}
=\vec{R}_0 \,{\rm e}^{{\rm i}\,(\vec{k}\cdot\vec{r}-\omega\,t)}, \nonumber\\
\varphi (\vec{r},t)&=& \left(\vec{R}_0 \cdot\hat{k}\right) \,{\rm e}^{{\rm i}\,(\vec{k}\cdot\vec{r}-\omega\,t)},
\end{eqnarray}
thus
\begin{eqnarray}
\vec{\nabla}\times \vec{{A}}(\vec{r})
&=& {\rm i} {\rm e}^{{\rm i}\,\vec{k}\cdot \vec{r}}(\vec{k} \times \vec{\tau})
=  {\rm i} (\vec{k} \times \vec{R}_0){\rm e}^{{\rm i}\,\vec{k}\cdot \vec{r}},\nonumber\\
\vec{\nabla}\varphi(\vec{r})
&=&  {\rm i} k \varphi(\vec{r}) \hat{k}=  {\rm i} k
\left(\vec{R}_0 \cdot\hat{k}\right) \hat{k} \,{\rm e}^{{\rm i}\,\vec{k}\cdot\vec{r}},
\end{eqnarray}
Based on which, we have the magnetic field as
\begin{eqnarray}
 \vec{{B}}(\vec{r},t) &=& \Big[\vec{\nabla}\times\vec{{A}}(\vec{r})\Big] {\rm e}^{-{\rm i}\,\omega\,t}
 ={\rm i} (\vec{k} \times \vec{R}_0) \,{\rm e}^{{\rm i}\,(\vec{k}\cdot\vec{r}-\omega\,t)}\nonumber\\
 &=& {\rm i} k (\hat{k} \times \vec{R}_0) \,{\rm e}^{{\rm i}\,(\vec{k}\cdot\vec{r}-\omega\,t)},
 \end{eqnarray}
and the electric field as
\begin{eqnarray}
\vec{{E}}(\vec{r},t)&=& {\rm i}\,k\,\vec{{A}}(\vec{r})\,{\rm e}^{
                              -{\rm i}\,\omega\,t}
                        -\Big[\vec{\nabla}\varphi(\vec{r})\Big]{\rm e}^{
                              -{\rm i}\,\omega\,t} \nonumber\\
                              &=& {\rm i}\,k\,\vec{R}_0  \,{\rm e}^{{\rm i}\,(\vec{k}\cdot\vec{r}-\omega\,t)}
-{\rm i} k  \left(\vec{R}_0 \cdot\hat{k}\right)  \hat{k} \, {\rm e}^{{\rm i}\,(\vec{k}\cdot\vec{r}-\omega\,t)}\nonumber\\
      &=& {\rm i}\,k\,\left[\vec{R}_0 - \left(\vec{R}_0 \cdot\hat{k}\right) \hat{k}\right] \,{\rm e}^{{\rm i}\,(\vec{k}\cdot\vec{r}-\omega\,t)}\nonumber\\
      &=& -{\rm i}\,k\,\left[\hat{k}\times(\hat{k}\times\vec{R}_0)\right] \,{\rm e}^{{\rm i}\,(\vec{k}\cdot\vec{r}-\omega\,t)},
\end{eqnarray}
i.e.,
\begin{eqnarray}
\vec{{E}}(\vec{r}, t)&=& -\hat{k} \times \vec{B}(\vec{r}, t).
\end{eqnarray}
One can verify that $\vec{{B}}(\vec{r},t)$ and $\vec{{E}}(\vec{r},t)$ satisfy the following standard wave equations:
\begin{subequations}
\begin{eqnarray}\label{eq:waveequation}
&&\nabla^2 \vec{{E}}-\frac{1}{c^2} \frac{\partial^2 \vec{E}}{\partial t^2}=0, \label{eq:waveequation-1}\\
&&\nabla^2 \vec{{B}}-\frac{1}{c^2} \frac{\partial^2 \vec{B}}{\partial t^2}=0, \label{eq:waveequation-2}
\end{eqnarray}
\end{subequations}
then the electromagnetic fields $\vec{{B}}(\vec{r},t)$ and $\vec{{E}}(\vec{r},t)$ are plane waves, which are characterized by the standard plane waves ${\rm e}^{{\rm i}\,(\vec{k}\cdot\vec{r}-\omega\,t)}$. Moreover, (i) one may check that the commutators $[A_\mu, A_\nu]=0$, thus $\vec{{B}}(\vec{r},t)$ and $\vec{{E}}(\vec{r},t)$ are Abelian waves, i.e., U(1) waves; (ii) one finds that Eqs. (\ref{eq:waveequation-1}) and (\ref{eq:waveequation-2}) are linear differential equations, hence these waves are linear waves. $\blacksquare$
\end{remark}

\subsection{The SU(2) Waves}

\subsubsection{Deriving the Constraint Condition $\vec{Q}_1= \vec{Q}_2=\vec{Q}_3=0$}

Similarly, we still set the vector potential $\vec{{A}}(\vec{r})$ and the scalar potential $\varphi (\vec{r})$ as shown in Eq. (\ref{eq:setting}).
Interestingly, one finds that, under the setting (\ref{eq:setting}), Eqs. (\ref{eq:con-3}) and (\ref{eq:con-4}) are also automatically satisfied for any vector $\vec{\tau}$. The verifications are given below.

\begin{remark} {Verification of Eq. (\ref{eq:con-3}).} We can have
\begin{eqnarray}
\vec{\nabla}\cdot \vec{{A}}(\vec{r}) &=&  {\rm i} k (\vec{\tau} \cdot \hat{k}) {\rm e}^{{\rm i}\,\vec{k}\cdot \vec{r}}=  {\rm i} k \varphi(\vec{r}),
\end{eqnarray}
then
\begin{eqnarray}
&& \varphi(\vec{r})\Big[\vec{\nabla}\cdot \vec{{A}}(\vec{r}) \Big]
-\Big[\vec{\nabla}\cdot \vec{{A}}(\vec{r})\Big] \varphi(\vec{r})
=0.
\end{eqnarray}
Hence, Eq. (\ref{eq:con-3}) can be simplified to
\begin{eqnarray}
&& \textcolor{black}{\Big[\vec{\nabla}\varphi(\vec{r})\Big]\cdot\vec{{A}}(\vec{r})
-\vec{{A}}(\vec{r})\cdot \Big[\vec{\nabla}\varphi(\vec{r})\Big]} =0. \label{eq:con-c-2}
\end{eqnarray}
Because
\begin{eqnarray}
\vec{\nabla}\varphi(\vec{r}) &=& (\vec{\tau} \cdot \hat{k}) \left[ \frac{\partial \, {\rm e}^{{\rm i}\,\vec{k}\cdot \vec{r}} }{\partial x} \vec{e}_x+
\frac{\partial \, {\rm e}^{{\rm i}\,\vec{k}\cdot \vec{r}} }{\partial y} \vec{e}_y
+\frac{\partial \, {\rm e}^{{\rm i}\,\vec{k}\cdot \vec{r}} }{\partial z} \vec{e}_z \right]\nonumber\\
&=& {\rm i} (\vec{\tau} \cdot \hat{k}) {\rm e}^{{\rm i}\,\vec{k}\cdot \vec{r}} \left( k_x \vec{e}_x+ k_y \vec{e}_y+k_z \vec{e}_z
\right) \nonumber\\
&=& {\rm i} \varphi(\vec{r}) \vec{k}= {\rm i} k \varphi(\vec{r}) \hat{k},
\end{eqnarray}
then we have
\begin{eqnarray}
&&{\Big[\vec{\nabla}\varphi(\vec{r})\Big]\cdot\vec{{A}}(\vec{r})
-\vec{{A}}(\vec{r})\cdot \Big[\vec{\nabla}\varphi(\vec{r})\Big]}\nonumber\\
&=& {\rm i} k \varphi(\vec{r}) \left[\hat{k}\cdot \vec{{A}}(\vec{r})\right]- \left[ \vec{{A}}(\vec{r})\cdot \hat{k}\right]{\rm i} k \varphi(\vec{r})\nonumber\\
&=& {\rm i} k \varphi(\vec{r}) \varphi(\vec{r})- \varphi(\vec{r}){\rm i} k \varphi(\vec{r})=0,
\end{eqnarray}
i.e., Eq. (\ref{eq:con-3}) is satisfied for any vector $\vec{\tau}$. $\blacksquare$
\end{remark}

\begin{remark} {Verification of Eq. (\ref{eq:con-4}).} We need to consider four terms.

(i) The term $[\varphi(\vec{r}),\, \vec{\nabla}\varphi(\vec{r})]$. We can have
\begin{eqnarray}
\Big[\varphi(\vec{r}),\, \vec{\nabla}\varphi(\vec{r})\Big] &=& \Big[\varphi(\vec{r}),\, {\rm i} k \varphi(\vec{r}) \hat{k}\Big] \nonumber\\
&=& {\rm i} k \Big[\varphi(\vec{r}),\, \varphi(\vec{r})\Big]  \hat{k}=0.
\end{eqnarray}

(ii) The term $-{\rm i}\, \vec{{A}}(\vec{r})\times[\vec{\nabla}\times\vec{{A}}(\vec{r})]
-{\rm i}\, [\vec{\nabla}\times \vec{{A}}(\vec{r}) ]\times \vec{{A}}(\vec{r})$. We can have

\begin{eqnarray}\label{eq:tau-0}
\vec{\nabla}\times \vec{{A}}(\vec{r})&=&  \vec{\nabla}\times \left[\vec{\tau}\,{\rm e}^{{\rm i}\,\vec{k}\cdot \vec{r}}\right]\nonumber\\
&=& {\rm i} {\rm e}^{{\rm i}\,\vec{k}\cdot \vec{r}}
[(\tau_z k_y -\tau_y k_z)\vec{e}_x+(\tau_x k_z -\tau_z k_x)\vec{e}_y \nonumber\\
&&+ (\tau_y k_x -\tau_x k_y)\vec{e}_z]\nonumber\\
&=& {\rm i} {\rm e}^{{\rm i}\,\vec{k}\cdot \vec{r}}
(\vec{k} \times \vec{\tau}),
\end{eqnarray}

\begin{eqnarray}
\vec{{A}}(\vec{r}) \times \left[\vec{\nabla}\times \vec{{A}}(\vec{r})\right]
&=& \vec{\tau}\,{\rm e}^{{\rm i}\,\vec{k}\cdot \vec{r}} \times \left[{\rm i} {\rm e}^{{\rm i}\,\vec{k}\cdot \vec{r}}
(\vec{k} \times \vec{\tau})\right]\nonumber\\
&=& {\rm i} {\rm e}^{{\rm i}\,2\vec{k}\cdot \vec{r}} \left[\vec{\tau}\times
(\vec{k} \times \vec{\tau})\right],
\end{eqnarray}
\begin{eqnarray}
\left[\vec{\nabla}\times \vec{{A}}(\vec{r})\right] \times \vec{{A}}(\vec{r})
&=& {\rm i} {\rm e}^{{\rm i}\,2\vec{k}\cdot \vec{r}} \left[(\vec{k} \times \vec{\tau})\times \vec{\tau}\right].
\end{eqnarray}
Let us consider the $z$-component, we then have
\begin{eqnarray}\label{eq:tau-1}
&&\left[\vec{\tau}\times
(\vec{k} \times \vec{\tau})\right]_z+ \left[(\vec{k} \times \vec{\tau})\times \vec{\tau}\right]_z\nonumber\\
&=& \tau_x (\vec{k} \times \vec{\tau})_y- \tau_y (\vec{k} \times \vec{\tau})_x  + (\vec{k} \times \vec{\tau})_x \tau_y -(\vec{k} \times \vec{\tau})_y \tau_x \nonumber\\
&=& \left[\tau_x, (\vec{k} \times \vec{\tau})_y \right]- \left[\tau_y, (\vec{k} \times \vec{\tau})_x\right] \nonumber\\
&=& [\tau_x, (\tau_x k_z -\tau_z k_x)]- [\tau_y, (\tau_z k_y -\tau_y k_z)] \nonumber\\
&=& k_x[\tau_z, \tau_x]- k_y[\tau_y, \tau_z] \nonumber\\
&=& k_x (\vec{\tau}\times \vec{\tau})_y- k_y (\vec{\tau}\times \vec{\tau})_x \nonumber\\
&=& \left[\vec{k}\times (\vec{\tau}\times \vec{\tau})\right]_z.
\end{eqnarray}
Due to symmetry, generally we obtain
\begin{eqnarray}\label{eq:tau-2b}
\vec{\tau}\times
(\vec{k} \times \vec{\tau})+ (\vec{k} \times \vec{\tau})\times \vec{\tau}
&=&\vec{k}\times (\vec{\tau}\times \vec{\tau}),
\end{eqnarray}
i.e., finally we have
\begin{eqnarray}
&&-{\rm i}\, \vec{{A}}(\vec{r})\times\Big[\vec{\nabla}\times\vec{{A}}(\vec{r})\Big]
-{\rm i}\, \Big[\vec{\nabla}\times \vec{{A}}(\vec{r}) \Big]\times \vec{{A}}(\vec{r})\nonumber\\
&=& {\rm e}^{{\rm i}\,2\vec{k}\cdot \vec{r}} [\vec{k}\times (\vec{\tau}\times \vec{\tau})].
\end{eqnarray}

(iii) The term $ -{\rm i}\,\bigl(\vec{\nabla}\times\vec{\mathcal{M}}\bigr)$. We have
\begin{eqnarray}
&&  \vec{\mathcal{M}}=\vec{{A}}(\vec{r})\times\vec{{A}}(\vec{r})= (\vec{\tau}\times \vec{\tau}) {\rm e}^{{\rm i}\,2\vec{k}\cdot \vec{r}},
\end{eqnarray}
then
\begin{eqnarray}
&&  \vec{\nabla}\times\vec{\mathcal{M}}=2 {\rm i} {\rm e}^{{\rm i}\,2\vec{k}\cdot \vec{r}}  [\vec{k}\times (\vec{\tau}\times \vec{\tau})],
\end{eqnarray}
therefore one has
\begin{eqnarray}
&&  -{\rm i}\,\bigl(\vec{\nabla}\times\vec{\mathcal{M}}\bigr)=2 {\rm e}^{{\rm i}\,2\vec{k}\cdot \vec{r}}  [\vec{k}\times (\vec{\tau}\times \vec{\tau})].
\end{eqnarray}

(iv) The term $3\,k \,\vec{\mathcal{N}}$. We have
\begin{eqnarray}
\vec{\mathcal{N}} &=& \left[ \varphi(\vec{r}),\ \vec{{A}}(\vec{r})\right]
=\left[(\vec{\tau}\cdot \hat {k})\,{\rm e}^{{\rm i}\,\vec{k}\cdot \vec{r}},\ \vec{\tau}\,{\rm e}^{{\rm i}\,\vec{k}\cdot \vec{r}}\right]\nonumber\\
&=& {\rm e}^{{\rm i}\,2\vec{k}\cdot \vec{r}} \left[(\vec{\tau}\cdot \hat {k}),\ \vec{\tau}\right],
\end{eqnarray}
i.e.,
\begin{eqnarray}
3 k\vec{\mathcal{N}} &=&  3 k {\rm e}^{{\rm i}\,2\vec{k}\cdot \vec{r}} \left[(\vec{\tau}\cdot \hat {k}),\ \vec{\tau}\right] \nonumber\\
&=& 3 {\rm e}^{{\rm i}\,2\vec{k}\cdot \vec{r}} \left[(\vec{\tau}\cdot \vec {k}),\ \vec{\tau}\right].
\end{eqnarray}
Let us consider the $z$-component, we obtain
\begin{eqnarray}
\left[(\vec{\tau}\cdot \vec {k}), \tau_z\right] &=& \left[ \tau_x k_x+ \tau_y k_y+ \tau_z k_z, \tau_z\right]\nonumber\\
&=& k_x [\tau_x, \tau_z]+k_y[\tau_y, \tau_z]\nonumber\\
&=& -k_x (\vec{\tau}\times\vec{\tau})_y+k_y (\vec{\tau}\times\vec{\tau})_x \nonumber\\
&=& - [\vec{k} \times (\vec{\tau}\times\vec{\tau})]_z.
\end{eqnarray}
Due to symmetry, generally we have
\begin{eqnarray}
\left[(\vec{\tau}\cdot \vec {k}), \vec{\tau}\right]
&=& - \vec{k} \times (\vec{\tau}\times\vec{\tau}),
\end{eqnarray}
i.e.,
\begin{eqnarray}
3 k\vec{\mathcal{N}} &=&
-3 {\rm e}^{{\rm i}\,2\vec{k}\cdot \vec{r}} \left[ \vec{k} \times (\vec{\tau}\times\vec{\tau})\right].
\end{eqnarray}
By adding the above four terms (i)-(iv), we find that Eq. (\ref{eq:con-4}) is automatically satisfied for any vector $\vec{\tau}$. $\blacksquare$
\end{remark}

In the following, let us calculate the two $g^2$-term constraint conditions. In this situation, we need to know the explicit form of the vector $\vec{\tau}$. As it is well-known that the simplest non-Abelian case is the SU(2). To study the SU(2) waves, similarly we can set the general form of $\vec{\tau}$ as follows \cite{Fan2024}
\begin{eqnarray}
\vec{\tau}=\vec{R}_0 \openone+\vec{R}_1 S_x +\vec{R}_2 S_y+\vec{R}_3 S_z,
\end{eqnarray}
where $\openone$ is the identity matrix operator, $\vec{S}=\{S_x, S_y, S_z\}$ is the angular momentum operator satisfying the SU(2) commutative relations
\begin{eqnarray}
[S_j, S_k]={\rm i}\hbar\,\epsilon_{jkl} S_l, \;\;\;\;\;\; j,k,l\in\{x,y,z\},
\end{eqnarray}
$\hbar$ is Planck's constant, $\epsilon_{jkl}$ is the Levi-Civita symbol, and $\vec{R}_\ell$'s $(\ell=0, 1, 2, 3)$ represent some constant vectors that are independent of $\vec{r}$. We can have \begin{eqnarray}
&& \tau_x={R}_0^x \openone+{R}_1^x S_x +{R}_2^x S_y+{R}_3^x S_z, \nonumber\\
&& \tau_y={R}_0^y \openone+{R}_1^y S_x +{R}_2^y S_y+{R}_3^y S_z, \nonumber\\
&& \tau_z={R}_0^z \openone+{R}_1^z S_x +{R}_2^z S_y+{R}_3^z S_z.
\end{eqnarray}
Then we obtain
\onecolumngrid

\begin{eqnarray}
[\tau_y, \tau_z]
&=& [{R}_0^y \openone+{R}_1^y S_x +{R}_2^y S_y+{R}_3^y S_z, {R}_0^z \openone+{R}_1^z S_x +{R}_2^z S_y+{R}_3^z S_z]\nonumber\\
&=& [{R}_1^y S_x +{R}_2^y S_y+{R}_3^y S_z, {R}_1^z S_x +{R}_2^z S_y+{R}_3^z S_z]\nonumber\\
&=& [{R}_1^y S_x, {R}_2^z S_y+{R}_3^z S_z]+
[{R}_2^y S_y, {R}_1^z S_x +{R}_3^z S_z]+
[{R}_3^y S_z, {R}_1^z S_x +{R}_2^z S_y] \nonumber\\
&=& \left({R}_1^y {R}_2^z-{R}_1^z {R}_2^y \right) [S_x,  S_y]
+ \left({R}_2^y {R}_3^z-{R}_2^z {R}_3^y \right) [S_y,  S_z]
+ \left({R}_3^y {R}_1^z-{R}_3^z {R}_1^y \right) [S_z,  S_x] \nonumber\\
&=& \left(\vec{R}_1 \times \vec{R}_2\right)_x [S_x,  S_y]
+ \left(\vec{R}_2 \times \vec{R}_3\right)_x [S_y,  S_z]
+ \left(\vec{R}_3 \times \vec{R}_1\right)_x [S_z,  S_x]
\end{eqnarray}
\begin{eqnarray}
[\tau_z, \tau_x]
&=& [{R}_0^z \openone+{R}_1^z S_x +{R}_2^z S_y+{R}_3^z S_z, {R}_0^x \openone+{R}_1^x S_x +{R}_2^x S_y+{R}_3^x S_z]\nonumber\\
&=& \left(\vec{R}_1 \times \vec{R}_2\right)_y [S_x,  S_y]
+ \left(\vec{R}_2 \times \vec{R}_3\right)_y [S_y,  S_z]
+ \left(\vec{R}_3 \times \vec{R}_1\right)_y [S_z,  S_x],
\end{eqnarray}
i.e.,
\begin{eqnarray}
[\tau_y, \tau_z]
&=&{\rm i}\hbar \left[\left(\vec{R}_1 \times \vec{R}_2\right)_x S_z
+ \left(\vec{R}_2 \times \vec{R}_3\right)_x S_x
+ \left(\vec{R}_3 \times \vec{R}_1\right)_x S_y\right],
\end{eqnarray}
\begin{eqnarray}
[\tau_z, \tau_x]
&=&{\rm i}\hbar \left[\left(\vec{R}_1 \times \vec{R}_2\right)_y S_z
+ \left(\vec{R}_2 \times \vec{R}_3\right)_y S_x
+ \left(\vec{R}_3 \times \vec{R}_1\right)_y S_y\right],
\end{eqnarray}
and in general we have the vector form as
\begin{eqnarray}
\vec{\tau}\times \vec{\tau}
&=&{\rm i}\hbar \left[\left(\vec{R}_1 \times \vec{R}_2\right) S_z
+ \left(\vec{R}_2 \times \vec{R}_3\right) S_x
+ \left(\vec{R}_3 \times \vec{R}_1\right) S_y\right].
\end{eqnarray}

\begin{remark} {Calculation of Eq. (\ref{eq:con-5}).} We can have
\begin{eqnarray}
 \vec{{A}}(\vec{r}) &=& \vec{\tau}\,{\rm e}^{{\rm i}\,\vec{k}\cdot \vec{r}}
 = \left(\vec{R}_0 \openone+\vec{R}_1 S_x +\vec{R}_2 S_y+\vec{R}_3 S_z\right)\,{\rm e}^{{\rm i}\,\vec{k}\cdot \vec{r}},
\end{eqnarray}
\begin{eqnarray}
 \vec{\mathcal{N}}&=& - {\rm e}^{{\rm i}\,2\vec{k}\cdot \vec{r}} \left[ \hat{k} \times (\vec{\tau}\times\vec{\tau})\right] \nonumber\\
 &=& - {\rm e}^{{\rm i}\,2\vec{k}\cdot \vec{r}} {\rm i}\hbar
 \left\{ \left[\hat{k}\times\left(\vec{R}_1 \times \vec{R}_2\right)\right] S_z
+ \left[\hat{k}\times\left(\vec{R}_2 \times \vec{R}_3\right)\right] S_x
+ \left[\hat{k}\times\left(\vec{R}_3 \times \vec{R}_1\right)\right] S_y\right\}.
\end{eqnarray}
For simplicity, let us denote
\begin{eqnarray}
\vec{W}= \big[\hat{k}\times(\vec{R}_1\times\vec{R}_2)\big] S_z
+\big[\hat{k}\times(\vec{R}_2\times\vec{R}_3)\big] S_x
+\big[\hat{k}\times(\vec{R}_3\times\vec{R}_1)\big] S_y,
\end{eqnarray}
then the condition
\begin{eqnarray}
\vec{{A}}(\vec{r})\cdot\vec{\mathcal{N}}-\vec{\mathcal{N}}\cdot\vec{{A}}(\vec{r})=0,
\end{eqnarray}
means
\begin{eqnarray}
\vec{\tau}\cdot \vec{W} - \vec{W}\cdot \vec{\tau}=0,
\end{eqnarray}
which is equivalent to
\begin{eqnarray}
[S_x,\, \vec{R}_1\cdot\vec{W}]
+[S_y,\, \vec{R}_2\cdot\vec{W}]
+[S_z,\, \vec{R}_3\cdot\vec{W}]=0.
\end{eqnarray}

Now we compute each commutator:
\begin{align}
[S_x,\vec{R}_1\cdot\vec{W}]
&= {\rm i}\hbar\Big[
\big(\vec{R}_1\cdot[\hat{k}\times(\vec{R}_3\times\vec{R}_1)]\big) S_z
-
\big(\vec{R}_1\cdot[\hat{k}\times(\vec{R}_1\times\vec{R}_2)]\big) S_y
\Big], \\[6pt]
[S_y,\vec{R}_2\cdot\vec{W}]
&= {\rm i}\hbar\Big[
\big(\vec{R}_2\cdot[\hat{k}\times(\vec{R}_1\times\vec{R}_2)]\big) S_x
-
\big(\vec{R}_2\cdot[\hat{k}\times(\vec{R}_2\times\vec{R}_3)]\big) S_z
\Big], \\[6pt]
[S_z,\vec{R}_3\cdot\vec{W}]
&= {\rm i}\hbar\Big[
\big(\vec{R}_3\cdot[\hat{k}\times(\vec{R}_2\times\vec{R}_3)]\big) S_y
-
\big(\vec{R}_3\cdot[\hat{k}\times(\vec{R}_3\times\vec{R}_1)]\big) S_x
\Big].
\end{align}
Summing these three equations gives
\begin{eqnarray}\label{eq:condition}
{\rm i} \hbar\Big[
V_x S_x + V_y S_y + V_z S_z
\Big]=0,
\end{eqnarray}
with
\begin{align}
V_x &= \vec{R}_2\cdot[\hat{k}\times(\vec{R}_1\times\vec{R}_2)]
      - \vec{R}_3\cdot[\hat{k}\times(\vec{R}_3\times\vec{R}_1)], \\[4pt]
V_y &= \vec{R}_3\cdot[\hat{k}\times(\vec{R}_2\times\vec{R}_3)]-\vec{R}_1\cdot[\hat{k}\times(\vec{R}_1\times\vec{R}_2)], \\[4pt]
V_z &= \vec{R}_1\cdot[\hat{k}\times(\vec{R}_3\times\vec{R}_1)]
      - \vec{R}_2\cdot[\hat{k}\times(\vec{R}_2\times\vec{R}_3)].
\end{align}
In addition, due to the following relation
\begin{eqnarray}
\vec{a}\cdot (\vec{b}\times \vec{c})=\vec{b}\cdot (\vec{c}\times \vec{a})=-\vec{b}\cdot (\vec{a}\times \vec{c}),
\end{eqnarray}
one may rewrite $V_x$, $V_y$, and $V_z$ as
\begin{align}
V_x &= -\hat{k}\cdot[\vec{R}_2\times(\vec{R}_1\times\vec{R}_2)]
      + \hat{k}\cdot[\vec{R}_3\times(\vec{R}_3\times\vec{R}_1)], \\[4pt]
V_y &= -\hat{k}\cdot[\vec{R}_3\times(\vec{R}_2\times\vec{R}_3)]+\hat{k}\cdot[\vec{R}_1\times(\vec{R}_1\times\vec{R}_2)], \\[4pt]
V_z &= -\hat{k}\cdot[\vec{R}_1\times(\vec{R}_3\times\vec{R}_1)]
      + \hat{k}\cdot[\vec{R}_2\times(\vec{R}_2\times\vec{R}_3)].
\end{align}
Since $S_x,S_y,S_z$ are linearly independent, the conditions in (\ref{eq:condition}) are satisfied if and only if
\begin{eqnarray}\label{eq:cond-v}
V_x =0, \;\;\; V_y=0, \;\;\; V_z=0.
\end{eqnarray}
or equivalently
\begin{eqnarray}
\vec{V} =(V_x, V_y, V_z)=0.
\end{eqnarray}
$\blacksquare$
\end{remark}

\begin{remark} \textcolor{black}{Calculation of Eq. (\ref{eq:con-6}).} Because
\begin{eqnarray}
\Big[(\vec{\tau}\cdot \hat {k}),\, S_x \Big] &=&
\Big[(\vec{R}_0 \openone+\vec{R}_1 S_x +\vec{R}_2 S_y+\vec{R}_3 S_z)\cdot \hat {k},\, S_x \Big]
=\Big[(\vec{R}_1 S_x +\vec{R}_2 S_y+\vec{R}_3 S_z)\cdot \hat {k},\, S_x \Big] \nonumber\\
&=& \Big[(\vec{R}_2\cdot \hat {k}) S_y+(\vec{R}_3\cdot \hat {k}) S_z,\, S_x \Big]
= {\rm i}\hbar \Big[-(\vec{R}_2\cdot \hat {k})S_z +(\vec{R}_3\cdot \hat {k}) S_y \Big],
\end{eqnarray}

\begin{eqnarray}
\Big[(\vec{\tau}\cdot \hat {k}),\, S_y \Big] &=&
\Big[(\vec{R}_0 \openone+\vec{R}_1 S_x +\vec{R}_2 S_y+\vec{R}_3 S_z)\cdot \hat {k},\, S_y\Big]
=\Big[(\vec{R}_1 S_x +\vec{R}_2 S_y+\vec{R}_3 S_z)\cdot \hat {k},\, S_y \Big] \nonumber\\
&=& \Big[(\vec{R}_1\cdot \hat {k}) S_x+(\vec{R}_3\cdot \hat {k}) S_z,\, S_y \Big]
= {\rm i}\hbar \Big[(\vec{R}_1\cdot \hat {k})S_z -(\vec{R}_3\cdot \hat {k}) S_x \Big],
\end{eqnarray}

\begin{eqnarray}
\Big[(\vec{\tau}\cdot \hat {k}),\, S_z \Big] &=&
\Big[(\vec{R}_0 \openone+\vec{R}_1 S_x +\vec{R}_2 S_y+\vec{R}_3 S_z)\cdot \hat {k},\, S_z\Big]
=\Big[(\vec{R}_1 S_x +\vec{R}_2 S_y+\vec{R}_3 S_z)\cdot \hat {k},\, S_z \Big] \nonumber\\
&=& \Big[(\vec{R}_1\cdot \hat {k}) S_x+(\vec{R}_2\cdot \hat {k}) S_y,\, S_z \Big]
= {\rm i}\hbar \Big[-(\vec{R}_1\cdot \hat {k})S_y +(\vec{R}_2\cdot \hat {k}) S_x \Big],
\end{eqnarray}
We can have
\begin{eqnarray}
\Big[\varphi(\vec{r}),\vec{\mathcal{N}}\Big]
&=& \Big[(\vec{\tau}\cdot \hat {k})\,{\rm e}^{{\rm i}\,\vec{k}\cdot \vec{r}},\,
- {\rm e}^{{\rm i}\,2\vec{k}\cdot \vec{r}} {\rm i}\hbar
 \left\{ \left[\hat{k}\times\left(\vec{R}_1 \times \vec{R}_2\right)\right] S_z
+ \left[\hat{k}\times\left(\vec{R}_2 \times \vec{R}_3\right)\right] S_x
+ \left[\hat{k}\times\left(\vec{R}_3 \times \vec{R}_1\right)\right] S_y\right\} \Big] \nonumber\\
&=& -{\rm i}\hbar {\rm e}^{{\rm i}\,3\vec{k}\cdot \vec{r}}\Big[(\vec{\tau}\cdot \hat {k}),\,
  \left[\hat{k}\times\left(\vec{R}_1 \times \vec{R}_2\right)\right] S_z
+ \left[\hat{k}\times\left(\vec{R}_2 \times \vec{R}_3\right)\right] S_x
+ \left[\hat{k}\times\left(\vec{R}_3 \times \vec{R}_1\right)\right] S_y \Big] \nonumber\\
&=& \hbar^2 {\rm e}^{{\rm i}\,3\vec{k}\cdot \vec{r}}\Big\{ \left[\hat{k}\times\left(\vec{R}_2 \times \vec{R}_3\right)\right]\Big[-(\vec{R}_2\cdot \hat {k})S_z +(\vec{R}_3\cdot \hat {k}) S_y \Big] \nonumber\\
&&+\left[\hat{k}\times\left(\vec{R}_3 \times \vec{R}_1\right)\right]\Big[(\vec{R}_1\cdot \hat {k})S_z -(\vec{R}_3\cdot \hat {k}) S_x \Big]
+\left[\hat{k}\times\left(\vec{R}_1 \times \vec{R}_2\right)\right]\Big[-(\vec{R}_1\cdot \hat {k})S_y +(\vec{R}_2\cdot \hat {k}) S_x \Big]\Big\},\nonumber\\
\end{eqnarray}
i.e.,
\begin{eqnarray}
\Big[\varphi(\vec{r}),\vec{\mathcal{N}}\Big]
&=& \hbar^2 {\rm e}^{{\rm i}\,3\vec{k}\cdot \vec{r}}
\Big\{ \left\{ -\left[\hat{k}\times\left(\vec{R}_3 \times \vec{R}_1\right)\right] (\vec{R}_3\cdot \hat {k}) + \left[\hat{k}\times\left(\vec{R}_1 \times \vec{R}_2\right)\right](\vec{R}_2\cdot \hat {k})\right\} S_x
\nonumber\\
&&+ \left\{ \left[\hat{k}\times\left(\vec{R}_2 \times \vec{R}_3\right)\right](\vec{R}_3\cdot \hat {k})-
\left[\hat{k}\times\left(\vec{R}_1 \times \vec{R}_2\right)\right](\vec{R}_1\cdot \hat {k})\right\} S_y
\nonumber\\
&&+ \left\{-\left[\hat{k}\times\left(\vec{R}_2 \times \vec{R}_3\right)\right](\vec{R}_2\cdot \hat {k})+ \left[\hat{k}\times\left(\vec{R}_3 \times \vec{R}_1\right)\right](\vec{R}_1\cdot \hat {k}) \right\}S_z.
\end{eqnarray}
Similarly, we can have
\begin{eqnarray}
 \vec{{A}}(\vec{r})\times\vec{\mathcal{M}}+\vec{\mathcal{M}}\times\vec{{A}}(\vec{r})
 &=& \left[\vec{\tau}\,{\rm e}^{{\rm i}\,\vec{k}\cdot \vec{r}}\right]\times \left[(\vec{\tau}\times \vec{\tau}) {\rm e}^{{\rm i}\,2\vec{k}\cdot \vec{r}}\right]+ \left[(\vec{\tau}\times \vec{\tau}) {\rm e}^{{\rm i}\,2\vec{k}\cdot \vec{r}}\right] \times \left[\vec{\tau}\,{\rm e}^{{\rm i}\,\vec{k}\cdot \vec{r}}\right] \nonumber\\
 &=& {\rm e}^{3 {\rm i}\,\vec{k}\cdot \vec{r}} \left[\vec{\tau}\times(\vec{\tau}\times \vec{\tau}) + (\vec{\tau}\times \vec{\tau})\times \vec{\tau} \right]
\end{eqnarray}
For simplicity, let
\begin{eqnarray}
\vec{w}=\vec{\tau}\times \vec{\tau}
&=&{\rm i}\hbar \left[\left(\vec{R}_1 \times \vec{R}_2\right) S_z
+ \left(\vec{R}_2 \times \vec{R}_3\right) S_x
+ \left(\vec{R}_3 \times \vec{R}_1\right) S_y\right],
\end{eqnarray}
then we have
\begin{eqnarray}
\vec{\tau}\times(\vec{\tau}\times \vec{\tau}) + (\vec{\tau}\times \vec{\tau})\times \vec{\tau} &=& \vec{\tau}\times \vec{w}+\vec{w}\times \vec{\tau}.
\end{eqnarray}
Let us study the $z$-component, we obtain
\begin{eqnarray}
\left(\vec{\tau}\times \vec{w}\right)_z+\left(\vec{w}\times \vec{\tau}\right)_z&=& (\tau_x w_y - \tau_y w_x) + (w_x \tau_y -w_y \tau_x)
=[\tau_x, w_y]-[\tau_y, w_x].
\end{eqnarray}
Because
\begin{eqnarray}
[\tau_x, w_y]-[\tau_y, w_x] &=& {\rm i} \hbar\left[{R}_1^x S_x +{R}_2^x S_y+{R}_3^x S_z, \left(\vec{R}_1 \times \vec{R}_2\right)_y S_z
+ \left(\vec{R}_2 \times \vec{R}_3\right)_y S_x
+ \left(\vec{R}_3 \times \vec{R}_1\right)_y S_y\right]-\nonumber\\
&& {\rm i} \hbar\left[{R}_1^y S_x +{R}_2^y S_y+{R}_3^y S_z, \left(\vec{R}_1 \times \vec{R}_2\right)_x S_z
+ \left(\vec{R}_2 \times \vec{R}_3\right)_x S_x
+ \left(\vec{R}_3 \times \vec{R}_1\right)_x S_y\right],
\end{eqnarray}
i.e.,
\begin{eqnarray}
[\tau_x, w_y]-[\tau_y, w_x] &=& {\rm i} \hbar
\left\{{R}_1^x \left(\vec{R}_3 \times \vec{R}_1\right)_y -{R}_1^y {\left(\vec{R}_3 \times \vec{R}_1\right)_x}  \right\}[S_x, S_y]\nonumber\\
&&+{\rm i} \hbar
\left\{{R}_2^x \left(\vec{R}_2 \times \vec{R}_3\right)_y -{R}_2^y {\left(\vec{R}_2 \times \vec{R}_3\right)_x}  \right\}[S_y, S_x]\nonumber\\
&&+{\rm i} \hbar
\left\{{R}_2^x \left(\vec{R}_1 \times \vec{R}_2\right)_y -{R}_2^y {\left(\vec{R}_1 \times \vec{R}_2\right)_x}  \right\}[S_y, S_z]
\nonumber\\
&&+{\rm i} \hbar
\left\{{R}_3^x \left(\vec{R}_3 \times \vec{R}_1\right)_y -{R}_3^y {\left(\vec{R}_3 \times \vec{R}_1\right)_x}  \right\}[S_z, S_y]
\nonumber\\
&&+{\rm i} \hbar
\left\{{R}_3^x \left(\vec{R}_2 \times \vec{R}_3\right)_y -{R}_3^y {\left(\vec{R}_2 \times \vec{R}_3\right)_x}  \right\}[S_z, S_x]
\nonumber\\
&&+{\rm i} \hbar
\left\{{R}_1^x \left(\vec{R}_1 \times \vec{R}_2\right)_y -{R}_1^y {\left(\vec{R}_1 \times \vec{R}_2\right)_x}  \right\}[S_x, S_z],
\end{eqnarray}

i.e.,
\begin{eqnarray}
[\tau_x, w_y]-[\tau_y, w_x]
&=& {\rm i} \hbar
\left[\vec{R}_1 \times \left(\vec{R}_3 \times \vec{R}_1\right)-\vec{R}_2 \times \left(\vec{R}_2 \times \vec{R}_3\right)\right]_z [S_x, S_y]\nonumber\\
&&+ {\rm i} \hbar
\left[\vec{R}_2 \times \left(\vec{R}_1 \times \vec{R}_2\right)-\vec{R}_3 \times \left(\vec{R}_3 \times \vec{R}_1\right)\right]_z [S_y, S_z]\nonumber\\
&&+ {\rm i} \hbar
\left[\vec{R}_3 \times \left(\vec{R}_2 \times \vec{R}_3\right)-\vec{R}_1 \times \left(\vec{R}_1 \times \vec{R}_2\right)\right]_z [S_z, S_x],
\end{eqnarray}
i.e.,
\begin{eqnarray}
[\tau_x, w_y]-[\tau_y, w_x]
&=& - \hbar^2
\left[\vec{R}_1 \times \left(\vec{R}_3 \times \vec{R}_1\right)-\vec{R}_2 \times \left(\vec{R}_2 \times \vec{R}_3\right)\right]_z S_z \nonumber\\
&&- \hbar^2
\left[\vec{R}_2 \times \left(\vec{R}_1 \times \vec{R}_2\right)-\vec{R}_3 \times \left(\vec{R}_3 \times \vec{R}_1\right)\right]_z S_x \nonumber\\
&&-  \hbar^2
\left[\vec{R}_3 \times \left(\vec{R}_2 \times \vec{R}_3\right)-\vec{R}_1 \times \left(\vec{R}_1 \times \vec{R}_2\right)\right]_z S_y.
\end{eqnarray}
Due to symmetry, we have the vector-form as
\begin{eqnarray}
\vec{\tau}\times \vec{w}+\vec{w}\times \vec{\tau}&=& - \hbar^2
\left[\vec{R}_1 \times \left(\vec{R}_3 \times \vec{R}_1\right)-\vec{R}_2 \times \left(\vec{R}_2 \times \vec{R}_3\right)\right] S_z \nonumber\\
&&- \hbar^2
\left[\vec{R}_2 \times \left(\vec{R}_1 \times \vec{R}_2\right)-\vec{R}_3 \times \left(\vec{R}_3 \times \vec{R}_1\right)\right] S_x \nonumber\\
&&-  \hbar^2
\left[\vec{R}_3 \times \left(\vec{R}_2 \times \vec{R}_3\right)-\vec{R}_1 \times \left(\vec{R}_1 \times \vec{R}_2\right)\right] S_y.
\end{eqnarray}
and then
\begin{eqnarray}
 \vec{{A}}(\vec{r})\times\vec{\mathcal{M}}+\vec{\mathcal{M}}\times\vec{{A}}(\vec{r})
 &=& -\hbar^2 {\rm e}^{3 {\rm i}\,\vec{k}\cdot \vec{r}}\, \biggr\{
\left[\vec{R}_1 \times \left(\vec{R}_3 \times \vec{R}_1\right)-\vec{R}_2 \times \left(\vec{R}_2 \times \vec{R}_3\right)\right] S_z\nonumber\\
&&+\left[\vec{R}_2 \times \left(\vec{R}_1 \times \vec{R}_2\right)-\vec{R}_3 \times \left(\vec{R}_3 \times \vec{R}_1\right)\right] S_x\nonumber\\
&&+\left[\vec{R}_3 \times \left(\vec{R}_2 \times \vec{R}_3\right)-\vec{R}_1 \times \left(\vec{R}_1 \times \vec{R}_2\right)\right] S_y
 \biggr\}.
\end{eqnarray}
By adding the above two terms, we finally have
\begin{eqnarray}\label{eq:g2-sum}
&&\Big[\varphi(\vec{r}),\, \vec{\mathcal{N}}\Big]
+\vec{{A}}(\vec{r})\times\vec{\mathcal{M}}
+\vec{\mathcal{M}}\times\vec{{A}}(\vec{r})
= \hbar^2 {\rm e}^{3 {\rm i}\,\vec{k}\cdot \vec{r}}
\left(\vec{Q}_1 S_x+\vec{Q}_2 S_y+\vec{Q}_3 S_z\right),
\end{eqnarray}
where the vectors
\begin{eqnarray}\label{eq:g2-Qx}
\vec{Q}_1
&=&-\left[\hat{k}\times\left(\vec{R}_3\times\vec{R}_1\right)\right]
\left(\vec{R}_3\cdot\hat{k}\right)
+\left[\hat{k}\times\left(\vec{R}_1\times\vec{R}_2\right)\right]
\left(\vec{R}_2\cdot\hat{k}\right)
\nonumber\\
&&-\vec{R}_2\times\left(\vec{R}_1\times\vec{R}_2\right)
+\vec{R}_3\times\left(\vec{R}_3\times\vec{R}_1\right),
\end{eqnarray}
\begin{eqnarray}\label{eq:g2-Qy}
\vec{Q}_2
&=&\left[\hat{k}\times\left(\vec{R}_2\times\vec{R}_3\right)\right]
\left(\vec{R}_3\cdot\hat{k}\right)
-\left[\hat{k}\times\left(\vec{R}_1\times\vec{R}_2\right)\right]
\left(\vec{R}_1\cdot\hat{k}\right)
\nonumber\\
&&-\vec{R}_3\times\left(\vec{R}_2\times\vec{R}_3\right)
+\vec{R}_1\times\left(\vec{R}_1\times\vec{R}_2\right),
\end{eqnarray}
\begin{eqnarray}\label{eq:g2-Qz}
\vec{Q}_3
&=&-\left[\hat{k}\times\left(\vec{R}_2\times\vec{R}_3\right)\right]
\left(\vec{R}_2\cdot\hat{k}\right)
+\left[\hat{k}\times\left(\vec{R}_3\times\vec{R}_1\right)\right]
\left(\vec{R}_1\cdot\hat{k}\right)
\nonumber\\
&&-\vec{R}_1\times\left(\vec{R}_3\times\vec{R}_1\right)
+\vec{R}_2\times\left(\vec{R}_2\times\vec{R}_3\right).
\end{eqnarray}
Since $S_x$, $S_y$, and $S_z$ are linearly independent, the constraint conditions related to Eq. (\ref{eq:con-6}) are equivalent to
\begin{eqnarray}\label{eq:g2-Qxyz}
\vec{Q}_1=\vec{Q}_2=\vec{Q}_3=0.
\end{eqnarray}
$\blacksquare$
\end{remark}

\begin{remark}
Let us compare the conditions in (\ref{eq:g2-Qxyz}) with the conditions in Eq. (\ref{eq:cond-v}). Because
\begin{eqnarray}
\hat{k}\cdot\vec{Q}_1
&=&-\hat{k}\cdot\left[\vec{R}_2\times\left(\vec{R}_1\times\vec{R}_2\right)\right]
+\hat{k}\cdot\left[\vec{R}_3\times\left(\vec{R}_3\times\vec{R}_1\right)\right]
=V_x,
\end{eqnarray}
\begin{eqnarray}
\hat{k}\cdot\vec{Q}_2
&=&-\hat{k}\cdot\left[\vec{R}_3\times\left(\vec{R}_2\times\vec{R}_3\right)\right]
+\hat{k}\cdot\left[\vec{R}_1\times\left(\vec{R}_1\times\vec{R}_2\right)\right]
=V_y,
\end{eqnarray}
\begin{eqnarray}
\hat{k}\cdot\vec{Q}_3
&=&-\hat{k}\cdot\left[\vec{R}_1\times\left(\vec{R}_3\times\vec{R}_1\right)\right]
+\hat{k}\cdot\left[\vec{R}_2\times\left(\vec{R}_2\times\vec{R}_3\right)\right]
=V_z,
\end{eqnarray}
therefore, if (\ref{eq:g2-Qxyz}) is satisfied, then (\ref{eq:cond-v}) is automatically satisfied.  Physically, the latter is just the projection of the former along the propagation direction $\hat{k}$ and gives no an additional restriction. Thus, we only need to focus on the conditions in (\ref{eq:g2-Qxyz}).
$\blacksquare$
\end{remark}

\twocolumngrid

\vspace{5mm}

\subsubsection{Solving the Constraint Condition $\vec{Q}_1=\vec{Q}_2=\vec{Q}_3=0$}

We now come to solve Eq. (\ref{eq:g2-Qxyz}) by using the approach of vector analysis. For convenience, let us define the vectors
\begin{eqnarray}\label{eq:transverse-Ra}
\vec{r}_a= \vec{R}_a-(\hat{k}\cdot\vec{R}_a)\hat{k},
\qquad (a=1,2,3).
\end{eqnarray}
Let us study the vector $\vec{Q}_1$. By using
\begin{eqnarray}
\vec{a}\times(\vec{b}\times\vec{c})
=\vec{b}(\vec{a}\cdot\vec{c})
-\vec{c}(\vec{a}\cdot\vec{b}),
\end{eqnarray}
the first two terms in Eq. (\ref{eq:g2-Qx}) become
\begin{eqnarray}
&&-\left[\hat{k}\times
(\vec{R}_3\times\vec{R}_1)\right]
(\vec{R}_3\cdot\hat{k})
+\left[\hat{k}\times
(\vec{R}_1\times\vec{R}_2)\right]
(\vec{R}_2\cdot\hat{k})
\nonumber\\
&&=
\left[-\vec{R}_3(\hat{k}\cdot\vec{R}_1)
(\hat{k}\cdot\vec{R}_3)
+\vec{R}_1(\hat{k}\cdot\vec{R}_3)^2\right] \nonumber\\
&&+ \left[\vec{R}_1(\hat{k}\cdot\vec{R}_2)^2
-\vec{R}_2(\hat{k}\cdot\vec{R}_1)(\hat{k}\cdot\vec{R}_2)\right],
\label{eq:Qx-longitudinal-part}
\end{eqnarray}
whereas the last two terms give
\begin{eqnarray}
&&-\vec{R}_2\times(\vec{R}_1\times\vec{R}_2)
+\vec{R}_3\times(\vec{R}_3\times\vec{R}_1)\nonumber\\
&=& \left[-\vec{R}_1(\vec{R}_2\cdot\vec{R}_2)
+\vec{R}_2(\vec{R}_1\cdot\vec{R}_2)\right] \nonumber\\
&&+ \left[\vec{R}_3(\vec{R}_3\cdot\vec{R}_1)
-\vec{R}_1(\vec{R}_3\cdot\vec{R}_3)\right].
\label{eq:Qx-triple-product-part}
\end{eqnarray}
Since
\begin{eqnarray}
\vec{r}_a\cdot\vec{r}_b
&=&
\vec{R}_a\cdot\vec{R}_b
-(\hat{k}\cdot\vec{R}_a)(\hat{k}\cdot\vec{R}_b),
\end{eqnarray}
adding Eqs. (\ref{eq:Qx-longitudinal-part}) and (\ref{eq:Qx-triple-product-part}) gives
\begin{eqnarray}\label{eq:Qx-projected-form-1}
\vec{Q}_1
&=&
\left[
(\hat{k}\cdot\vec{R}_2)^2
+(\hat{k}\cdot\vec{R}_3)^2
-\vec{R}_2\cdot\vec{R}_2
-\vec{R}_3\cdot\vec{R}_3
\right]\vec{R}_1
\nonumber\\
&&+
\left[
\vec{R}_1\cdot\vec{R}_2
-(\hat{k}\cdot\vec{R}_1)
(\hat{k}\cdot\vec{R}_2)
\right]\vec{R}_2
\nonumber\\
&&+
\left[
\vec{R}_1\cdot\vec{R}_3
-(\hat{k}\cdot\vec{R}_1)
(\hat{k}\cdot\vec{R}_3)
\right]\vec{R}_3
\nonumber\\
&=&-\left(\vec{r}_2\cdot\vec{r}_2
+\vec{r}_3\cdot\vec{r}_3\right)\vec{R}_1
+\left(\vec{r}_1\cdot\vec{r}_2\right)\vec{R}_2
+\left(\vec{r}_1\cdot\vec{r}_3\right)\vec{R}_3\nonumber\\
&=& 0.
\end{eqnarray}
Similarly, from  Eqs. (\ref{eq:g2-Qy}) and (\ref{eq:g2-Qz}) we have
\begin{eqnarray}\label{eq:Qy-projected-form}
\vec{Q}_2
&=&\left(\vec{r}_1\cdot\vec{r}_2\right)\vec{R}_1
-\left(\vec{r}_3\cdot\vec{r}_3
+\vec{r}_1\cdot\vec{r}_1\right)\vec{R}_2
+\left(\vec{r}_2\cdot\vec{r}_3\right)\vec{R}_3\nonumber\\
&=& 0,
\end{eqnarray}

\begin{eqnarray}\label{eq:Qz-projected-form}
\vec{Q}_3
&=&\left(\vec{r}_1\cdot\vec{r}_3\right)\vec{R}_1
+\left(\vec{r}_2\cdot\vec{r}_3\right)\vec{R}_2
-\left(\vec{r}_1\cdot\vec{r}_1
+\vec{r}_2\cdot\vec{r}_2\right)\vec{R}_3\nonumber\\
&=&0.
\end{eqnarray}

Now, for convenience, let us define the new vectors as
\begin{eqnarray}\label{eq:ta-definition}
\vec{t}_a=\hat{k}\times\vec{R}_a, \qquad (a=1,2,3),
\end{eqnarray}
which are perpendicular to $\hat{k}$. Due to the Lagrange identity, one has
\begin{eqnarray}
\vec{t}_a\cdot\vec{t}_b
&=&
(\hat{k}\times\vec{R}_a)\cdot
(\hat{k}\times\vec{R}_b) \nonumber\\
&=&
\vec{R}_a\cdot\vec{R}_b
-(\hat{k}\cdot\vec{R}_a)
 (\hat{k}\cdot\vec{R}_b)\nonumber\\
&=&
\vec{r}_a\cdot\vec{r}_b.
\label{eq:ta-ra-product}
\end{eqnarray}
Thus, all scalar coefficients in Eqs. (\ref{eq:Qx-projected-form-1})-(\ref{eq:Qz-projected-form}) can be expressed in terms of the
vectors $\vec{t}_a$.

We now take the cross product of each vector equation with
$\hat{k}$ from the left. Explicitly, for Eq. (\ref{eq:Qx-projected-form}), we have

\onecolumngrid

\begin{eqnarray}
\hat{k}\times\vec{Q}_1
&=&
\hat{k}\times
\biggl[
-\left(
\vec r_2\cdot\vec r_2
+
\vec r_3\cdot\vec r_3
\right)\vec R_1
+
\left(
\vec r_1\cdot\vec r_2
\right)\vec R_2
+
\left(
\vec r_1\cdot\vec r_3
\right)\vec R_3
\biggr]
\nonumber\\
&=&
-\left(
\vec r_2\cdot\vec r_2
+
\vec r_3\cdot\vec r_3
\right)
\left(
\hat{k}\times\vec R_1
\right)
+
\left(
\vec r_1\cdot\vec r_2
\right)
\left(
\hat{k}\times\vec R_2
\right)
+
\left(
\vec r_1\cdot\vec r_3
\right)
\left(
\hat{k}\times\vec R_3
\right)
\nonumber\\
&=&
-\left(
\vec t_2\cdot\vec t_2
+
\vec t_3\cdot\vec t_3
\right)\vec t_1
+
\left(
\vec t_1\cdot\vec t_2
\right)\vec t_2
+
\left(
\vec t_1\cdot\vec t_3
\right)\vec t_3=0,
\label{eq:tx-equation-expanded}
\end{eqnarray}
where in the last step, we have used Eqs. (\ref{eq:ta-definition}) and (\ref{eq:ta-ra-product}). Similarly, applying $\hat{k}\times$ to
Eq. (\ref{eq:Qy-projected-form}) gives
\begin{eqnarray}
\hat{k}\times\vec{Q}_2
&=&
\hat{k}\times
\biggl[
\left(
\vec r_1\cdot\vec r_2
\right)\vec R_1
-
\left(
\vec r_3\cdot\vec r_3
+
\vec r_1\cdot\vec r_1
\right)\vec R_2
+
\left(
\vec r_2\cdot\vec r_3
\right)\vec R_3
\biggr]\nonumber\\
&=&
\left(
\vec r_1\cdot\vec r_2
\right)
\left(
\hat{k}\times\vec R_1
\right)
-
\left(
\vec r_3\cdot\vec r_3
+
\vec r_1\cdot\vec r_1
\right)
\left(
\hat{k}\times\vec R_2
\right)
+
\left(
\vec r_2\cdot\vec r_3
\right)
\left(
\hat{k}\times\vec R_3
\right)
\nonumber\\
&=&
\left(
\vec t_1\cdot\vec t_2
\right)\vec t_1
-
\left(
\vec t_3\cdot\vec t_3
+
\vec t_1\cdot\vec t_1
\right)\vec t_2
+
\left(
\vec t_2\cdot\vec t_3
\right)\vec t_3=0.
\label{eq:ty-equation-expanded}
\end{eqnarray}
Finally, applying $\hat{k}\times$ to Eq. (\ref{eq:Qz-projected-form}) gives
\begin{eqnarray}
\hat{k}\times\vec{Q}_3
&=&
\hat{k}\times
\biggl[
\left(
\vec r_1\cdot\vec r_3
\right)\vec R_1
+
\left(
\vec r_2\cdot\vec r_3
\right)\vec R_3
-
\left(
\vec r_1\cdot\vec r_1
+
\vec r_2\cdot\vec r_2
\right)\vec R_3
\biggr]
\nonumber\\
&=&
\left(
\vec r_1\cdot\vec r_3
\right)
\left(
\hat{k}\times\vec R_1
\right)
+
\left(
\vec r_2\cdot\vec r_3
\right)
\left(
\hat{k}\times\vec R_2
\right)
-
\left(
\vec r_1\cdot\vec r_1
+
\vec r_2\cdot\vec r_2
\right)
\left(
\hat{k}\times\vec R_3
\right)
\nonumber\\
&=&
\left(
\vec t_1\cdot\vec t_3
\right)\vec t_1
+
\left(
\vec t_2\cdot\vec t_3
\right)\vec t_2
-
\left(
\vec t_1\cdot\vec t_1
+
\vec t_2\cdot\vec t_2
\right)\vec t_3=0.
\label{eq:tz-equation-expanded}
\end{eqnarray}
Namely, we have
\begin{subequations}\label{eq:ta-vector-equations}
\begin{align}
&
-\left(
\vec t_2\cdot\vec t_2
+
\vec t_3\cdot\vec t_3
\right)\vec t_1
+
\left(
\vec t_1\cdot\vec t_2
\right)\vec t_2
+
\left(
\vec t_1\cdot\vec t_3
\right)\vec t_3=0,
\label{eq:A-1}\\
&
\left(
\vec t_1\cdot\vec t_2
\right)\vec t_1
-
\left(
\vec t_3\cdot\vec t_3
+
\vec t_1\cdot\vec t_1
\right)\vec t_2
+
\left(
\vec t_2\cdot\vec t_3
\right)\vec t_3=0,
\label{eq:A-2}\\
&
\left(
\vec t_1\cdot\vec t_3
\right)\vec t_1
+
\left(
\vec t_2\cdot\vec t_3
\right)\vec t_2
-
\left(
\vec t_1\cdot\vec t_1
+
\vec t_2\cdot\vec t_2
\right)\vec t_3=0. \label{eq:A-3}
\end{align}
\end{subequations}
For each pair, define
\begin{eqnarray}\label{eq:Dab-definition}
D_{ab}
=
(\vec{t}_a\cdot\vec{t}_a)
(\vec{t}_b\cdot\vec{t}_b)
-
(\vec{t}_a\cdot\vec{t}_b)^2.
\end{eqnarray}
Taking the scalar product of Eq. (\ref{eq:A-1}) with $\vec{t}_1$, we obtain
\begin{eqnarray}
&&
-\left(
\vec{t}_2\cdot\vec{t}_2
+
\vec{t}_3\cdot\vec{t}_3
\right)
\left(
\vec{t}_1\cdot\vec{t}_1
\right)
+
\left(
\vec{t}_1\cdot\vec{t}_2
\right)^2
+
\left(
\vec{t}_1\cdot\vec{t}_3
\right)^2 \nonumber\\
&=&
-\left[
\left(
\vec{t}_1\cdot\vec{t}_1
\right)
\left(
\vec{t}_2\cdot\vec{t}_2
\right)
-
\left(
\vec{t}_1\cdot\vec{t}_2
\right)^2
\right]
-
\left[
\left(
\vec{t}_1\cdot\vec{t}_1
\right)
\left(
\vec{t}_3\cdot\vec{t}_3
\right)
-
\left(
\vec{t}_1\cdot\vec{t}_3
\right)^2
\right]
\nonumber\\
&=&-D_{12}-D_{13}=0.
\end{eqnarray}
Similarly, we have
\begin{align}
&\left(
\vec{t}_1\cdot\vec{t}_2
\right)^2
-
\left(
\vec{t}_3\cdot\vec{t}_3
+
\vec{t}_1\cdot\vec{t}_1
\right)
\left(
\vec{t}_2\cdot\vec{t}_2
\right)
+
\left(
\vec{t}_2\cdot\vec{t}_3
\right)^2
=-D_{12}-D_{23}=0,\\
&\left(
\vec{t}_1\cdot\vec{t}_3
\right)^2
+
\left(
\vec{t}_2\cdot\vec{t}_3
\right)^2
-
\left(
\vec{t}_1\cdot\vec{t}_1
+
\vec{t}_2\cdot\vec{t}_2
\right)
\left(
\vec{t}_3\cdot\vec{t}_3
\right)
=-D_{13}-D_{23}=0.
\end{align}

\twocolumngrid

Consequently,
\begin{subequations}\label{eq:Dab-relations}
\begin{align}
D_{12}+D_{13}&=0,\\
D_{12}+D_{23}&=0,\\
D_{13}+D_{23}&=0.
\end{align}
\end{subequations}
Hence one has
\begin{eqnarray}\label{eq:Dab-zero}
D_{12}=D_{13}=D_{23}=0.
\end{eqnarray}
Since every $\vec{t}_a$ is perpendicular to $\hat{k}$,
$\vec{t}_a\times\vec{t}_b$ is parallel to $\hat{k}$,  the Lagrange identity gives
\begin{eqnarray}
D_{ab}&=&
(\vec{t}_a\cdot\vec{t}_a)
(\vec{t}_b\cdot\vec{t}_b)
-
(\vec{t}_a\cdot\vec{t}_b)^2 \nonumber\\
&=&
(\vec{t}_a\times\vec{t}_b)
\cdot
(\vec{t}_a\times\vec{t}_b)
=
\left[
\hat{k}\cdot
(\vec{t}_a\times\vec{t}_b)
\right]^2.
\label{eq:Dab-cross-product}
\end{eqnarray}
Therefore, Eq. (\ref{eq:Dab-zero}) implies
\begin{eqnarray}\label{eq:ta-pairwise-parallel}
\vec{t}_1\times\vec{t}_2
=
\vec{t}_1\times\vec{t}_3
=
\vec{t}_2\times\vec{t}_3
=0.
\end{eqnarray}
Hence the three vectors $\vec{t}_1,\vec{t}_2,\vec{t}_3$ lie on one common (complex or real) line.

If all three vectors $\vec{t}_a$ vanish, then
$\hat{k}\times\vec{R}_a=0$, and the solution is purely longitudinal:
\begin{eqnarray}\label{eq:pure-longitudinal-solution}
\vec{R}_a=\ell_a\hat{k},
\qquad (a=1, 2, 3),
\end{eqnarray}
where the coefficients $\ell_a$ are arbitrary. Otherwise, there exist a nonzero transverse vector $\vec{t}$ and
coefficients $\beta_a$, not all zero, such that
\begin{eqnarray}\label{eq:ta-common-direction}
\vec{t}_a=\beta_a\vec{t}.
\end{eqnarray}
Let us define
\begin{eqnarray}
\vec{u}=-\hat{k}\times\vec{t},
\qquad
\ell_a=\hat{k}\cdot\vec{R}_a.
\end{eqnarray}
By using $\vec{a}\times(\vec{b}\times\vec{c}) =\vec{b}(\vec{a}\cdot\vec{c}) -\vec{c}(\vec{a}\cdot\vec{b})$, we have
\begin{eqnarray}
-\hat{k}\times
(\hat{k}\times\vec{R}_a)
=
\vec{R}_a
-(\hat{k}\cdot\vec{R}_a)\hat{k},
\end{eqnarray}
i.e.,
\begin{eqnarray}
\vec{R}_a = -\hat{k}\times (\hat{k}\times\vec{R}_a)+\ell_a\hat{k},
\qquad
(a=1,2,3).
\end{eqnarray}
i.e.,
\begin{eqnarray}
\vec{R}_a = -\hat{k}\times \vec{t}_a+\ell_a\hat{k},
\qquad
(a=1,2,3).
\end{eqnarray}
i.e.,
\begin{eqnarray}
\vec{R}_a = \beta_a \left[-\hat{k}\times \vec{t}\right]+\ell_a\hat{k},
\qquad
(a=1,2,3).
\end{eqnarray}
i.e.,
\begin{eqnarray}
\vec{R}_a = \beta_a\vec{u}+\ell_a\hat{k},
\qquad
(a=1,2,3).
\end{eqnarray}
where
\begin{eqnarray}\label{eq:Ra-u-c-l}
\hat{k}\cdot\vec{u}=0,
\end{eqnarray}
Moreover, one has
\begin{eqnarray}
\vec{u}\cdot\vec{u}=\vec{t}\cdot\vec{t}.
\end{eqnarray}

Let
\begin{eqnarray}
\vec{\beta}=(\beta_1, \beta_2, \beta_3)^T,
\qquad
\vec{\ell}=(\ell_1, \ell_2, \ell_3)^T.
\end{eqnarray}
From Eqs. (\ref{eq:ta-common-direction}) and
(\ref{eq:Ra-u-c-l}), we have
\begin{eqnarray}
\vec{t}_a\cdot\vec{t}_b
=
(\vec{u}\cdot\vec{u})\beta_a \beta_b.
\end{eqnarray}
Based on the above results, we have
\begin{eqnarray}\label{eq:Qx-projected-form}
\vec{Q}_1
&=&-\left(\vec{r}_2\cdot\vec{r}_2
+\vec{r}_3\cdot\vec{r}_3\right)\vec{R}_1
+\left(\vec{r}_1\cdot\vec{r}_2\right)\vec{R}_2
+\left(\vec{r}_1\cdot\vec{r}_3\right)\vec{R}_3 \nonumber\\
&=&-\left(\vec{t}_2\cdot\vec{t}_2
+\vec{t}_3\cdot\vec{t}_3\right)\vec{R}_1
+\left(\vec{t}_1\cdot\vec{t}_2\right)\vec{R}_2
+\left(\vec{t}_1\cdot\vec{t}_3\right)\vec{R}_3 \nonumber\\
&=& \left[-\left(\vec{t}_2\cdot\vec{t}_2
+\vec{t}_3\cdot\vec{t}_3\right)\beta_1
+\left(\vec{t}_1\cdot\vec{t}_2\right)\beta_2
\right.\nonumber\\
&&\left.+\left(\vec{t}_1\cdot\vec{t}_3\right)\beta_3 \right] \vec{u} \nonumber\\
&& +
\left[-\left(\vec{t}_2\cdot\vec{t}_2
+\vec{t}_3\cdot\vec{t}_3\right)\ell_1
+\left(\vec{t}_1\cdot\vec{t}_2\right)\ell_2
\right.\nonumber\\
&&\left.+\left(\vec{t}_1\cdot\vec{t}_3\right)\ell_3 \right] \hat{k}
\nonumber\\
&=& (\vec{u}\cdot\vec{u})\left[-\left(\beta^2_2+\beta^2_3\right)\beta_1
+\beta_1\beta^2_2
+\beta_1\beta^2_3 \right] \vec{u} \nonumber\\
&&+
(\vec{u}\cdot\vec{u})\left[-\left(\beta^2_2+\beta^2_3\right) \ell_1
+\beta_1\beta_2 \ell_2
+\beta_1\beta_3\ell_3 \right] \hat{k}
\nonumber\\
&=& (\vec{u}\cdot\vec{u})\left[-\left(\beta^2_2+\beta^2_3\right) \ell_1
+\beta_1\beta_2 \ell_2
+\beta_1\beta_3\ell_3 \right] \hat{k}
\nonumber\\
&=& (\vec{u}\cdot\vec{u})[-\left(\beta^2_1+\beta^2_2+\beta^2_3\right) \ell_1 \nonumber\\
&&+\beta_1\beta_1 \ell_1+\beta_1\beta_2 \ell_2
+\beta_1\beta_3\ell_3 ] \hat{k}
\nonumber\\
&=& (\vec{u}\cdot\vec{u})\left[-\left(\vec{\beta}\cdot\vec{\beta}\right) \ell_1
+\left(\vec{\ell}\cdot\vec{\beta}\right)\beta_1 \right] \hat{k}
\nonumber\\
&=& (\vec{u}\cdot\vec{u})\left[\left(\vec{\ell}\cdot\vec{\beta}\right)\beta_1-\left(\vec{\beta}\cdot\vec{\beta}\right) \ell_1 \right] \hat{k}.
\end{eqnarray}
Generally, we have
\begin{eqnarray}\label{eq:Qa-master-form}
\vec{Q}_a
&=& (\vec{u}\cdot\vec{u})\left[\left(\vec{\ell}\cdot\vec{\beta}\right)\beta_a-\left(\vec{\beta}\cdot\vec{\beta}\right) \ell_a \right] \hat{k},
\end{eqnarray}
with $a=1, 2, 3$. Consequently, the constraint condition $\vec{Q}_1= \vec{Q}_2= \vec{Q}_3=0$ is equivalent to
\begin{eqnarray}\label{eq:master-complex-constraint}
(\vec{u}\cdot\vec{u})\left[\left(\vec{\ell}\cdot\vec{\beta}\right)\vec{\beta}-\left(\vec{\beta}\cdot\vec{\beta}\right) \vec{\ell} \right]=0,
\end{eqnarray}
with $\hat{k}\cdot\vec{u}=0$.

We now focus on Eq. (\ref{eq:master-complex-constraint}). For a nonzero transverse part, both $\vec{u}$ and $\vec{\beta}$ are nonzero.

\emph{Analysis 1.---} First, suppose that
\begin{eqnarray}\label{eq:null-transverse-branch}
\vec{u}\cdot\vec{u}=0.
\end{eqnarray}
There is then no further restriction on $\vec{\beta}$ or $\vec{\ell}$. If
$\{\vec{e}_1,\vec{e}_2,\hat{k}\}$ is an orthonormal basis and
\[
\vec{u}=u_1\vec{e}_1+u_2\vec{e}_2,
\]
then
\[
u_1^2+u_2^2=0.
\]
Thus, (i) If $u_1$ and $u_2$ are complex numbers, then we have
\begin{eqnarray}\label{eq:null-transverse-vector}
&&\vec{u}
=
u_0(\vec{e}_1+{\rm i}\vec{e}_2)
\qquad\hbox{or}\qquad
\vec{u}
=
u_0(\vec{e}_1-{\rm i}\vec{e}_2),
\nonumber\\
&& u_0\neq0.
\end{eqnarray}
(ii) If $u_1$ and $u_2$ are real numbers, then we have
\begin{eqnarray}
u_1=u_2=0,
\end{eqnarray}
i.e., $\vec{u}$ is a zero vector.

\emph{Analysis 2.---} Second, suppose that
\begin{eqnarray}\label{eq:nonnull-transverse-branch}
\vec{u}\cdot\vec{u}\neq0.
\end{eqnarray}
Equation (\ref{eq:master-complex-constraint}) then reduces to
\begin{eqnarray}\label{eq:coefficient-condition}
(\vec{\ell}\cdot\vec{\beta})\vec{\beta}
-
(\vec{\beta}\cdot\vec{\beta})\vec{\ell}
=0.
\end{eqnarray}
If
\begin{eqnarray}
\vec{\beta}\cdot\vec{\beta}\neq0,
\end{eqnarray}
then
\begin{eqnarray}\label{eq:l-parallel-c}
\vec{\ell}
=
\frac{\vec{\ell}\cdot\vec{\beta}}
{\vec{\beta}\cdot\vec{\beta}}\, \vec{\beta}.
\end{eqnarray}
Hence $\vec{\ell}$ is parallel to $\vec{\beta}$, and
\begin{eqnarray}
\vec{R}_a
=
\beta_a
\left(
\vec{u}
+
\frac{\vec{\ell}\cdot\vec{\beta}}
{\vec{\beta}\cdot\vec{\beta}}\,
\hat{k}
\right).
\end{eqnarray}
In this case, the three vectors
$\vec{R}_1,\vec{R}_2,\vec{R}_3$ are parallel.

\emph{Analysis 3.---} Third, if
\begin{eqnarray}
\vec{\beta}\cdot\vec{\beta}=0,
\qquad
\vec{\beta}\neq0,
\end{eqnarray}
i.e., $\vec{\beta}$ is a complex vector, then Eq. (\ref{eq:coefficient-condition}) becomes
\begin{eqnarray}\label{eq:null-c-condition}
\vec{\ell}\cdot\vec{\beta}=0.
\end{eqnarray}
Here $\vec{\ell}$ need not be parallel to $\vec{\beta}$, and the three
vectors $\vec{R}_a$ need not be parallel.

Consequently, for $\vec{R}_a = \beta_a\vec{u}+\ell_a\hat{k}$, all possible solutions satisfying $\vec{Q}_1= \vec{Q}_2=\vec{Q}_3=0$ are listed as following six cases (with $\vec{u}\cdot \hat{k}=0$):

\onecolumngrid

\begin{eqnarray}\label{eq:complete-sixth-solutions}
\begin{array}{lll}
{\rm (i)}
&
\vec{u}=0,  \;\;\; ({\rm i.e.,}\;\; \vec{R}_a=\ell_a\hat{k}), &
\vec{\ell}\ \hbox{is arbitrary},
\\[2mm]
{\rm (ii)}
&
\vec{\beta}=0, \;\;\; ({\rm i.e.,}\;\; \vec{R}_a=\ell_a\hat{k}),
&
\vec{\ell}\ \hbox{is arbitrary},
\\[2mm]
{\rm (iii)}
&
\vec{u}\neq0,\quad
\vec{u}\cdot\vec{u}=0,\quad
\vec{\beta}\neq0,
&
\vec{\ell}\ \hbox{is arbitrary},
\\[2mm]
{\rm (iv)}
&
\vec{u}\neq0,\quad
\vec{u}\cdot\vec{u}\neq0,\quad \vec{\beta}\neq 0, \quad
\vec{\beta}\cdot\vec{\beta}\neq0,
&
\displaystyle
\vec{\ell}
=
\frac{\vec{\ell}\cdot\vec{\beta}}
{\vec{\beta}\cdot\vec{\beta}}\, \vec{\beta},
\\[4mm]
{\rm (v)}
&
\vec{u}\neq0,\quad
\vec{u}\cdot\vec{u}\neq0,\quad \vec{\ell}=0, \;\; ({\rm i.e.,}\;\; \vec{R}_a=\beta_a\vec{u}),
&
\vec{\beta}\ \hbox{is arbitrary}.
\\[4mm]
{\rm (vi)}
&
\vec{u}\neq0,\quad
\vec{u}\cdot\vec{u}\neq0,\quad
\vec{\beta}\neq0, \quad
\vec{\beta}\cdot\vec{\beta}=0,
&
\vec{\ell} \neq0, \quad \vec{\ell}\cdot\vec{\beta}=0.
\end{array}
\end{eqnarray}

\twocolumngrid

\subsubsection{The SU(2) Waves}

In this section, let us work out the explicit forms of the SU(2) waves, i.e., the corresponding ``magnetic'' field $\vec{B}(\vec{r}, t)$ in Eq. (\ref{eq:B-1}) and ``electric'' field $\vec{E}(\vec{r}, t)$ in Eq. (\ref{eq:E-1}).

\vspace{5mm}

\centerline{\emph{3.1. Case (i) $\vec{u}=0$, $\vec{\ell}$ is arbitrary}}

\vspace{5mm}

Because $\vec{u}=0$, we then have
\begin{eqnarray}
\vec{R}_a=\ell_a\hat{k},
\qquad (a=1, 2, 3),
\end{eqnarray}
hence
\begin{eqnarray}
\vec{R}_1\times \vec{R}_2=0, \;\;\; \vec{R}_1\times \vec{R}_3=0, \;\;\; \vec{R}_2\times \vec{R}_3=0,
\end{eqnarray}
which directly leads to
\begin{eqnarray}
\vec{Q}_1=0, \;\;\; \vec{Q}_2=0, \;\;\;\ \vec{Q}_3=0,
\end{eqnarray}
thus the constraint condition (\ref{eq:g2-Qxyz}) is automatically satisfied.

One can have
\begin{eqnarray}
\vec{\tau}&=& \vec{R}_0 \openone+\vec{R}_1 S_x +\vec{R}_2 S_y+\vec{R}_3 S_z\nonumber\\
&=& \vec{R}_0 \openone+ \left(\ell_1 S_x +\ell_2 S_y+\ell_3 S_z\right) \hat{k} \nonumber\\
&=& \vec{R}_0 \openone+ \left(\vec{\ell}\cdot \vec{S}\right)\hat{k},\nonumber\\
\vec{\tau} \cdot \hat{k} &=& \left(\vec{R}_0 \cdot\hat{k}\right) \openone + \vec{\ell}\cdot \vec{S},
\end{eqnarray}
\begin{eqnarray}
\vec{\tau} \times \vec{\tau} =0,
\end{eqnarray}
\begin{eqnarray}
\vec{{A}}(\vec{r},t)
&=& \left[\vec{R}_0 \openone+ \left(\vec{\ell}\cdot \vec{S}\right)\hat{k}\right] \,{\rm e}^{{\rm i}\,(\vec{k}\cdot\vec{r}-\omega\,t)}, \\
\varphi (\vec{r},t)&=& \left[\left(\vec{R}_0 \cdot\hat{k}\right) \openone+
\vec{\ell}\cdot \vec{S}\right] \,{\rm e}^{{\rm i}\,(\vec{k}\cdot\vec{r}-\omega\,t)},
\end{eqnarray}
then
\begin{eqnarray}
\vec{\nabla}\times \vec{{A}}(\vec{r})
&=& {\rm i} {\rm e}^{{\rm i}\,\vec{k}\cdot \vec{r}}(\vec{k} \times \vec{\tau})
=  {\rm i} {\rm e}^{{\rm i}\,\vec{k}\cdot \vec{r}}(\vec{k} \times \vec{R}_0),
\end{eqnarray}
\begin{eqnarray}
&&  \vec{\mathcal{M}}=\vec{{A}}(\vec{r})\times\vec{{A}}(\vec{r})= (\vec{\tau}\times \vec{\tau}) {\rm e}^{{\rm i}\,2\vec{k}\cdot \vec{r}}=0,
\end{eqnarray}
\begin{eqnarray}
\vec{\nabla}\varphi(\vec{r})
&=&  {\rm i} k \varphi(\vec{r}) \hat{k}=  {\rm i} k  \left[\left(\vec{R}_0 \cdot\hat{k}\right) \openone+
\vec{\ell}\cdot \vec{S}\right] \,{\rm e}^{{\rm i}\,\vec{k}\cdot\vec{r}} \hat{k},\nonumber\\
\end{eqnarray}
\begin{eqnarray}
 \vec{\mathcal{N}}&=& - {\rm e}^{{\rm i}\,2\vec{k}\cdot \vec{r}} \left[ \hat{k} \times (\vec{\tau}\times\vec{\tau})\right]=0.
 \end{eqnarray}
Based on which, we have the ``magnetic'' field as
\begin{eqnarray}\label{eq:B-1b}
 \vec{{B}} &=& \Big[\vec{\nabla}\times\vec{{A}}(\vec{r})\Big]
                        {\rm e}^{-{\rm i}\,\omega\,t}
                  -{\rm i}\,g\,\vec{\mathcal{M}}\,{\rm e}^{
                        -{\rm i}\,2\,\omega\,t} \nonumber\\
 &=& \Big[\vec{\nabla}\times\vec{{A}}(\vec{r})\Big]
                        {\rm e}^{-{\rm i}\,\omega\,t} ={\rm i} (\vec{k} \times \vec{R}_0) \,{\rm e}^{{\rm i}\,(\vec{k}\cdot\vec{r}-\omega\,t)},             \end{eqnarray}
and the ``electric'' field as
      \begin{eqnarray}\label{eq:E-1b}
                   \vec{{E}}&=&{\rm i}\,k\,\vec{{A}}(\vec{r})\,{\rm e}^{
                              -{\rm i}\,\omega\,t}
                        -\Big[\vec{\nabla}\varphi(\vec{r})\Big]{\rm e}^{
                              -{\rm i}\,\omega\,t}
                        - {\rm i}g\,\vec{\mathcal{N}}\,{\rm e}^{
                              -{\rm i}\,2\,\omega\,t} \nonumber\\
&= & {\rm i}\,k\,\vec{{A}}(\vec{r})\,{\rm e}^{
                              -{\rm i}\,\omega\,t}
                        -\Big[\vec{\nabla}\varphi(\vec{r})\Big]{\rm e}^{
                              -{\rm i}\,\omega\,t}\nonumber\\
      &=& {\rm i}\,k\,\left[\vec{R}_0 \openone+ \left(\vec{\ell}\cdot \vec{S}\right) \hat{k}\right] \,{\rm e}^{{\rm i}\,(\vec{k}\cdot\vec{r}-\omega\,t)} \nonumber\\
&& -{\rm i} k  \left[\left(\vec{R}_0 \cdot\hat{k}\right) \openone+
\vec{\ell}\cdot \vec{S} \right] \hat{k} \, {\rm e}^{{\rm i}\,(\vec{k}\cdot\vec{r}-\omega\,t)}\nonumber\\
      &=& {\rm i}\,k\,\left[\vec{R}_0 - \left(\vec{R}_0 \cdot\hat{k}\right) \hat{k}\right] \,{\rm e}^{{\rm i}\,(\vec{k}\cdot\vec{r}-\omega\,t)}\nonumber\\
&=& -{\rm i}\,k\,\left[\hat{k}\times(\hat{k}\times\vec{R}_0)\right] \,{\rm e}^{{\rm i}\,(\vec{k}\cdot\vec{r}-\omega\,t)} \nonumber\\
&=&-\hat{k} \times \vec{B}(\vec{r}, t).
\end{eqnarray}
One may easily check that $[A_a, A_b]=0$, $[\vec{A}, \varphi]=0$, $(a, b=1, 2, 3)$, thus in this case the YM equations essentially reduce to the usual Maxwell equations, and $\vec{B}(\vec{r}, t)$ and $\vec{E}(\vec{r}, t)$ are the linear U(1) waves.

\vspace{5mm}

\centerline{\emph{3.2. Case (ii) $\vec{\beta}=0$, $\vec{\ell}$ is arbitrary}}

\vspace{5mm}

Because
\begin{eqnarray}
\vec{R}_a = \beta_a\vec{u}+\ell_a\hat{k},
\qquad
(a=1,2,3),
\end{eqnarray}
for the case $\beta_a=0$, then one has
\begin{eqnarray}
\vec{R}_a = \ell_a\hat{k}, \qquad
(a=1,2,3).
\end{eqnarray}
Thus, for this case, we have the same result as Case (i).

\vspace{5mm}

\centerline{\emph{3.3. Case (iii) $\vec{u}\neq0$, $\vec{u}\cdot\vec{u}=0$, $\vec{\beta}\neq0$, $\vec{\ell}$ is arbitrary}}

\vspace{5mm}

In this case, we have
\begin{eqnarray}
\vec{R}_a = \beta_a\vec{u}+\ell_a\hat{k}, \qquad (a=1,2,3).
\end{eqnarray}
From
\begin{eqnarray}
\vec{u}\neq0, \;\;\;\; \vec{u}\cdot\vec{u}=0,
\end{eqnarray}
we have known that
\begin{eqnarray}
\vec{u}
=
u_0(\vec{e}_1 \pm {\rm i}\vec{e}_2),
\qquad
u_0\neq0.
\end{eqnarray}
For simplicity, we take
\begin{eqnarray}\label{eq:Ycon-3}
\vec{u}=u_0(\vec{e}_1+{\rm i}\vec{e}_2). \;\;\; u_0 \neq 0.
\end{eqnarray}
Automatically, we have $\vec{u}\cdot \hat{k}=0$.

Based on $\vec{u}\cdot\vec{u}=0$, from
\begin{eqnarray}
\vec{Q}_a
&=& (\vec{u}\cdot\vec{u})\left[\left(\vec{\ell}\cdot\vec{\beta}\right)\beta_a-\left(\vec{\beta}\cdot\vec{\beta}\right) \ell_a \right] \hat{k},
\end{eqnarray}
one finds that the constraint condition(\ref{eq:g2-Qxyz}) is satisfied.

\onecolumngrid

One can have
\par\noindent
\begin{minipage}[t]{0.48\textwidth}
\vspace{0pt}
\begin{eqnarray}
\vec{\tau}&=& \vec{R}_0 \openone+\vec{R}_1 S_x +\vec{R}_2 S_y+\vec{R}_3 S_z \nonumber\\
&=& \vec{R}_0 \openone+ (\beta_1\vec{u}+\ell_1\hat{k}) S_x +(\beta_2\vec{u}+\ell_2\hat{k}) S_y \nonumber\\
&&+ (\beta_3\vec{u}+\ell_3\hat{k}) S_z\nonumber\\
&=& \vec{R}_0 \openone+ (\vec{\beta}\cdot \vec{S}) \vec{u}+(\vec{\ell}\cdot\vec{S})\hat{k},
\end{eqnarray}

\begin{eqnarray}
\vec{\tau} \cdot \hat{k} &=& \left(\vec{R}_0 \cdot\hat{k}\right) \openone+\vec{\ell}\cdot \vec{S},
\end{eqnarray}
\end{minipage}\hfill
\begin{minipage}[t]{0.48\textwidth}
\vspace{0pt}
\begin{eqnarray}
\vec{{A}}(\vec{r},t) &=& \left[\vec{R}_0 \openone+ (\vec{\beta}\cdot \vec{S}) \vec{u}\right.\nonumber\\
&&\left.+(\vec{\ell}\cdot\vec{S})\hat{k}\right] {\rm e}^{{\rm i}\,(\vec{k}\cdot\vec{r}-\omega\,t)}, \\
\varphi (\vec{r},t)&=& \left[\left(\vec{R}_0 \cdot\hat{k}\right) \openone+\vec{\ell}\cdot \vec{S}\right] \,{\rm e}^{{\rm i}\,(\vec{k}\cdot\vec{r}-\omega\,t)},
\end{eqnarray}
\begin{eqnarray}
\vec{R}_1 \times \vec{R}_2 &=& (\beta_1\vec{u}+\ell_1\hat{k}) \times (\beta_2\vec{u}+\ell_2\hat{k}) \nonumber\\
&=&(\beta_1 \ell_2-\beta_2\ell_1)(\vec{u}\times \hat{k}) \nonumber\\
&=& (\vec{\beta}\times \vec{\ell})_z (\vec{u}\times \hat{k}),
\end{eqnarray}
\end{minipage}
\par
then we obtain

\begin{eqnarray}
\vec{\nabla}\times \vec{{A}}(\vec{r})
&=& {\rm i} {\rm e}^{{\rm i}\,\vec{k}\cdot \vec{r}}
(\vec{k} \times \vec{\tau})
= {\rm i} {\rm e}^{{\rm i}\,\vec{k}\cdot \vec{r}}
\left[(\vec{k} \times\vec{R}_0) \openone+  (\vec{\beta}\cdot \vec{S}) (\vec{k} \times\vec{u})\right],
\end{eqnarray}

\begin{eqnarray}
\vec{\tau}\times \vec{\tau}
&=& {\rm i}\hbar \left[\left(\vec{R}_2 \times \vec{R}_3\right) S_x
+ \left(\vec{R}_3 \times \vec{R}_1\right) S_y+\left(\vec{R}_1 \times \vec{R}_2\right) S_z\right]\nonumber\\
&=& {\rm i}\hbar \left[ (\vec{\beta}\times \vec{\ell})_x S_x
+ (\vec{\beta}\times \vec{\ell})_y S_y+ (\vec{\beta}\times \vec{\ell})_z S_z\right] (\vec{u}\times \hat{k})
= {\rm i}\hbar \left[ (\vec{\beta}\times \vec{\ell}) \cdot \vec{S}\right] (\vec{u}\times \hat{k}),
\end{eqnarray}

\begin{eqnarray}
&&  \vec{\mathcal{M}}=\vec{{A}}(\vec{r})\times\vec{{A}}(\vec{r})= (\vec{\tau}\times \vec{\tau}) {\rm e}^{{\rm i}\,2\vec{k}\cdot \vec{r}}
= {\rm i}\hbar \left[ (\vec{\beta}\times \vec{\ell}) \cdot \vec{S}\right] (\vec{u}\times \hat{k}) {\rm e}^{{\rm i}\,2\vec{k}\cdot \vec{r}},
\end{eqnarray}
\begin{eqnarray}
\vec{\nabla}\varphi(\vec{r})
&=&  {\rm i} k \varphi(\vec{r}) \hat{k}=  {\rm i} k  \left[\left(\vec{R}_0 \cdot\hat{k}\right) \openone+
\vec{\ell}\cdot\vec{S}\right] \,{\rm e}^{{\rm i}\,\vec{k}\cdot\vec{r}} \hat{k},
\end{eqnarray}
\begin{eqnarray}
 \vec{\mathcal{N}}&=& - {\rm e}^{{\rm i}\,2\vec{k}\cdot \vec{r}} \left[ \hat{k} \times (\vec{\tau}\times\vec{\tau})\right]
 = - {\rm i}\hbar {\rm e}^{{\rm i}\,2\vec{k}\cdot \vec{r}} \left[ (\vec{\beta}\times \vec{\ell}) \cdot \vec{S}\right][\hat{k}\times(\vec{u}\times \hat{k})]\nonumber\\
 &=&   - {\rm i}\hbar {\rm e}^{{\rm i}\,2\vec{k}\cdot \vec{r}} \left[ (\vec{\beta}\times \vec{\ell}) \cdot \vec{S}\right]
 \left[ \vec{u}(\hat{k}\cdot\hat{k})
-\hat{k}(\hat{k}\cdot\vec{u})\right]=
- {\rm i}\hbar {\rm e}^{{\rm i}\,2\vec{k}\cdot \vec{r}} \left[ (\vec{\beta}\times \vec{\ell}) \cdot \vec{S}\right]
  \vec{u},
 \end{eqnarray}

Based on which, we have the ``magnetic'' field as
\begin{eqnarray}\label{eq:B-1c}
 \vec{{B}}(\vec{r}, t) &=& \Big[\vec{\nabla}\times\vec{{A}}(\vec{r})\Big]
                        {\rm e}^{-{\rm i}\,\omega\,t}
                  -{\rm i}\,g\,\vec{\mathcal{M}}\,{\rm e}^{
                        -{\rm i}\,2\,\omega\,t}\nonumber\\
&=& {\rm i} \left[(\vec{k} \times\vec{R}_0) \openone+  (\vec{\beta}\cdot \vec{S}) (\vec{k} \times\vec{u})\right]
\,{\rm e}^{{\rm i}\,(\vec{k}\cdot\vec{r}-\omega\,t)}
+g\hbar \left[ (\vec{\beta}\times \vec{\ell}) \cdot \vec{S}\right] (\vec{u}\times \hat{k})\,{\rm e}^{2{\rm i}\,(\vec{k}\cdot\vec{r}-\omega\,t)}\nonumber\\
&=& {\rm i} \left[(\vec{k} \times\vec{R}_0) \openone+  (\vec{\beta}\cdot \vec{S}) (\vec{k} \times\vec{u})\right]
\,{\rm e}^{{\rm i}\,(\vec{k}\cdot\vec{r}-\omega\,t)}
-g\hbar \left[ (\vec{\beta}\times \vec{\ell}) \cdot \vec{S}\right] (\hat{k}\times \vec{u})\,{\rm e}^{2{\rm i}\,(\vec{k}\cdot\vec{r}-\omega\,t)},
\end{eqnarray}
and the ``electric'' field as
\begin{eqnarray}\label{eq:E-1c}
                   \vec{{E}}(\vec{r}, t)&=& {\rm i}\,k\,\vec{{A}}(\vec{r})\,{\rm e}^{
                              -{\rm i}\,\omega\,t}
                        -\Big[\vec{\nabla}\varphi(\vec{r})\Big]{\rm e}^{
                              -{\rm i}\,\omega\,t}
                        - {\rm i}g\,\vec{\mathcal{N}}\,{\rm e}^{
                              -{\rm i}\,2\,\omega\,t} \nonumber\\
&=& {\rm i}\,k\,\left[\vec{R}_0 \openone+ (\vec{\beta}\cdot \vec{S}) \vec{u}+(\vec{\ell}\cdot\vec{S})\hat{k}\right]
 \,{\rm e}^{{\rm i}\,(\vec{k}\cdot\vec{r}-\omega\,t)}-  {\rm i} k  \left[\left(\vec{R}_0 \cdot\hat{k}\right) \openone+
\vec{\ell}\cdot\vec{S}\right] \hat{k} \,{\rm e}^{{\rm i}\,(\vec{k}\cdot\vec{r}-\omega\,t)}\nonumber\\
&&-g\hbar \left[ (\vec{\beta}\times \vec{\ell}) \cdot \vec{S}\right]
  \vec{u}\,{\rm e}^{2{\rm i}\,(\vec{k}\cdot\vec{r}-\omega\,t)} \nonumber\\
&=& {\rm i}\,k\,\left[\vec{R}_0 \openone-\left(\vec{R}_0 \cdot\hat{k}\right)\hat{k} \openone+ (\vec{\beta}\cdot \vec{S}) \vec{u}\right]
 \,{\rm e}^{{\rm i}\,(\vec{k}\cdot\vec{r}-\omega\,t)}
 -g\hbar \left[ (\vec{\beta}\times \vec{\ell}) \cdot \vec{S}\right]
  \vec{u}\,{\rm e}^{2{\rm i}\,(\vec{k}\cdot\vec{r}-\omega\,t)}.
\end{eqnarray}
Due to
\begin{eqnarray}
&&\hat{k}\times(\hat{k}\times\vec{R}_0)
=\hat{k}(\hat{k}\cdot\vec{R}_0)
-\vec{R}_0(\hat{k}\cdot\hat{k})=-\vec{R}_0+(\vec{R}_0\cdot\hat{k}) \hat{k}, \nonumber\\
&&-\hat{k}\times(\hat{k}\times\vec{u})
=\vec{u}-(\vec{u}\cdot\hat{k}) \hat{k}=\vec{u},
\end{eqnarray}
one can verify that
\begin{eqnarray}
\vec{{E}}(\vec{r}, t)&=& -\hat{k} \times \vec{B}(\vec{r}, t).
\end{eqnarray}
%

\twocolumngrid


\begin{remark}
Interestingly, one finds that $\vec{{B}}(\vec{r}, t)$ and $\vec{{E}}(\vec{r}, t)$ still satisfy the standard wave equations (\ref{eq:waveequation-1}) and (\ref{eq:waveequation-2}), thus they are of the plane-wave type, characterized by the standard plane waves ${\rm e}^{{\rm i}\,(\vec{k}\cdot\vec{r}-\omega\,t)}$ and ${\rm e}^{2{\rm i}\,(\vec{k}\cdot\vec{r}-\omega\,t)}$. The double-frequency (second-harmonic) term originates from the non-Abelian self-interaction term $\vec{A}\times\vec{A}\neq 0$. For Case~(iii), Discussion~1 shows that $\vec{\beta}\times\vec{\ell}=0$ gives a single-generator solution, while $\vec{\beta}\times\vec{\ell}\neq0$ gives a genuinely non-Abelian solution. Since the second-harmonic amplitude is proportional to $(\vec{\beta}\times\vec{\ell})\cdot\vec{S}$, the genuinely non-Abelian branch contains the nonlinear second harmonic in the present gauge. $\blacksquare$
\end{remark}

\begin{remark}
The solution obtained in Case (iii) is referred to as a circularly polarized wave.
To see this, note that the transverse vector $\vec u$ satisfies
\begin{equation}
\vec u \cdot \vec u = 0,\qquad \vec u\neq 0,\qquad \vec u\cdot \hat{k}=0.
\end{equation}
Let $\{\vec e_1,\vec e_2,\hat{k}\}$ be a right-handed orthonormal basis, with $\vec e_1,\vec e_2\perp \hat{k}$.
Writing $\vec u = a\vec e_1 + b\vec e_2$, where $a,b\in\mathbb C$, the condition $\vec u\cdot\vec u=0$ gives
\begin{eqnarray}
a^2 + b^2 = 0 \;\Longrightarrow\; b = \pm {\rm i} a.
\end{eqnarray}
Hence
\begin{eqnarray}
\vec u = u_0(\vec e_1 \pm {\rm i} \vec e_2),\qquad u_0\neq 0,
\end{eqnarray}
which is exactly the standard Jones vector for a circularly polarized wave in classical electrodynamics.

In contrast, if $\vec u\cdot\vec u\neq 0$, the trace would be an ellipse (or a line in the degenerate case).
Therefore, the condition $\vec u\cdot\vec u=0$ with $\vec u\neq 0$ precisely characterizes the circular polarization of the transverse degrees of freedom in the non-Abelian wave solutions. $\blacksquare$
\end{remark}

\vspace{5mm}

\centerline{\emph{3.4. Case (iv) $\vec{u}\neq0$, $\vec{u}\cdot\vec{u}\neq0$, $\vec{\beta}\neq 0$, $\vec{\beta}\cdot\vec{\beta}\neq0$,}}

\centerline{\emph{and $\vec{\ell}=\dfrac{\vec{\ell}\cdot\vec{\beta}}{\vec{\beta}\cdot\vec{\beta}}\,\vec{\beta}$}}

\vspace{5mm}

Because
\begin{eqnarray}
\vec{u}\cdot\vec{u}\neq0, \;\;\;  \vec{\beta}\cdot\vec{\beta}\neq0, \;\;\;
\vec{\ell}=\frac{\vec{\ell}\cdot\vec{\beta}}{\vec{\beta}\cdot\vec{\beta}}\vec{\beta},
\end{eqnarray}
then from
\begin{eqnarray}
\vec{Q}_a
&=& (\vec{u}\cdot\vec{u})\left[\left(\vec{\ell}\cdot\vec{\beta}\right)\beta_a-\left(\vec{\beta}\cdot\vec{\beta}\right) \ell_a \right] \hat{k},
\end{eqnarray}
one finds that the constraint condition (\ref{eq:g2-Qxyz})automatically is satisfied.

In this case, we have
\begin{eqnarray}
\vec{R}_a = \beta_a\vec{u}+\ell_a\hat{k}, \qquad (a=1,2,3),
\end{eqnarray}
with $\vec{u}\cdot \hat{k}=0$. Because $\vec{\ell} \propto \vec{\beta}$, thus
\begin{eqnarray}
\vec{\beta} \times \vec{\ell}=0,
\end{eqnarray}
then we can have
\begin{eqnarray}
  \vec{\mathcal{M}} &=& \vec{{A}}(\vec{r})\times\vec{{A}}(\vec{r}) = (\vec{\tau}\times \vec{\tau}) {\rm e}^{{\rm i}\,2\vec{k}\cdot \vec{r}}\nonumber\\
&=& {\rm i}\hbar \left[ (\vec{\beta}\times \vec{\ell}) \cdot \vec{S}\right] (\vec{u}\times \hat{k}) {\rm e}^{{\rm i}\,2\vec{k}\cdot \vec{r}}=0,
\end{eqnarray}
\begin{eqnarray}
 \vec{\mathcal{N}}&=& - {\rm e}^{{\rm i}\,2\vec{k}\cdot \vec{r}} \left[ \hat{k} \times (\vec{\tau}\times\vec{\tau})\right]\nonumber\\
 &=& - {\rm i}\hbar {\rm e}^{{\rm i}\,2\vec{k}\cdot \vec{r}} \left[ (\vec{\beta}\times \vec{\ell}) \cdot \vec{S}\right][\hat{k}\times(\vec{u}\times \hat{k})]=0,
 \end{eqnarray}
and
\begin{eqnarray}
\vec{\tau}&=& \vec{R}_0 \openone+ (\vec{\beta}\cdot \vec{S}) \vec{u}+(\vec{\ell}\cdot\vec{S})\hat{k} \nonumber\\
&=& \vec{R}_0 \openone+ (\vec{\beta}\cdot \vec{S}) \left[ \vec{u}+\frac{\vec{\ell}\cdot\vec{\beta}}{\vec{\beta}\cdot\vec{\beta}}\hat{k}\right],
\end{eqnarray}

\begin{eqnarray}
\vec{\tau} \cdot \hat{k} &=&
\left(\vec{R}_0 \cdot\hat{k}\right) \openone+ \frac{\vec{\ell}\cdot\vec{\beta}}{\vec{\beta}\cdot\vec{\beta}} \, \left(\vec{\beta}\cdot \vec{S}\right),
\end{eqnarray}

\begin{eqnarray}
\vec{{A}}(\vec{r},t) &=&
\left\{\vec{R}_0 \openone+ (\vec{\beta}\cdot \vec{S}) \left[ \vec{u}+\frac{\vec{\ell}\cdot\vec{\beta}}{\vec{\beta}\cdot\vec{\beta}}\hat{k}\right]\right\} \,{\rm e}^{{\rm i}\,(\vec{k}\cdot\vec{r}-\omega\,t)}, \nonumber\\
\end{eqnarray}

\begin{eqnarray}
\varphi (\vec{r},t)&=& \left[\left(\vec{R}_0 \cdot\hat{k}\right) \openone+ \frac{\vec{\ell}\cdot\vec{\beta}}{\vec{\beta}\cdot\vec{\beta}} \, \left(\vec{\beta}\cdot \vec{S}\right)\right] \,{\rm e}^{{\rm i}\,(\vec{k}\cdot\vec{r}-\omega\,t)}.\nonumber\\
\end{eqnarray}
Based on which, we have the ``magnetic'' field as
\begin{eqnarray}
 \vec{{B}}(\vec{r}, t) &=& \Big[\vec{\nabla}\times\vec{{A}}(\vec{r})\Big]
                        {\rm e}^{-{\rm i}\,\omega\,t}
                  -{\rm i}\,g\,\vec{\mathcal{M}}\,{\rm e}^{
                        -{\rm i}\,2\,\omega\,t}\nonumber\\
&=& {\rm i} \left[(\vec{k} \times\vec{R}_0) \openone+  (\vec{\beta}\cdot \vec{S}) (\vec{k} \times\vec{u})\right]
\,{\rm e}^{{\rm i}\,(\vec{k}\cdot\vec{r}-\omega\,t)}\nonumber\\
&=& {\rm i} (\vec{k} \times\vec{\mathcal{R}}_0)
\,{\rm e}^{{\rm i}\,(\vec{k}\cdot\vec{r}-\omega\,t)},
\end{eqnarray}
and the ``electric'' field as
\begin{eqnarray}
\vec{{E}}(\vec{r}, t)&=& -\hat{k} \times \vec{B}(\vec{r}, t),
\end{eqnarray}
with
\begin{eqnarray}
\vec{\mathcal{R}}_0= \vec{R}_0 \openone + (\vec{\beta}\cdot \vec{S}) \vec{u}.
\end{eqnarray}

One may easily check that $[A_a, A_b]=0$ and $[\vec{A}, \varphi]=0$. The fixed matrix amplitude $\vec{\mathcal{R}}_0$ therefore gives an Abelian Maxwell-type wave.

\vspace{5mm}

\centerline{\emph{3.5. Case (v) $\vec{u}\neq0$, $\vec{u}\cdot\vec{u}\neq0$, $\vec{\ell}=0$, and $\vec{\beta}$ is arbitrary}}

\vspace{5mm}

Because
\begin{eqnarray}
\vec{u}\cdot\vec{u}\neq0,\;\;\; \vec{\ell}=0,
\end{eqnarray}
then from
\begin{eqnarray}
\vec{Q}_a
&=& (\vec{u}\cdot\vec{u})\left[\left(\vec{\ell}\cdot\vec{\beta}\right)\beta_a-\left(\vec{\beta}\cdot\vec{\beta}\right) \ell_a \right] \hat{k},
\end{eqnarray}
one finds that the constraint condition (\ref{eq:g2-Qxyz}) is satisfied.

In this case, we have
\begin{eqnarray}
\vec{R}_a = \beta_a\vec{u}, \qquad (a=1,2,3),
\end{eqnarray}
with $\vec{u}\cdot \hat{k}=0$. We can have
\begin{eqnarray}
\vec{\tau}&=& \vec{R}_0 \openone+ (\vec{\beta}\cdot \vec{S}) \vec{u}, \\
\vec{\tau} \cdot \hat{k} &=&
\left(\vec{R}_0 \cdot\hat{k}\right) \openone,
\end{eqnarray}
\begin{eqnarray}
\vec{{A}}(\vec{r},t) &=&\left[\vec{R}_0 \openone+ (\vec{\beta}\cdot \vec{S}) \vec{u}\right] \,{\rm e}^{{\rm i}\,(\vec{k}\cdot\vec{r}-\omega\,t)}, \\
\varphi (\vec{r},t)&=& \left(\vec{R}_0 \cdot\hat{k}\right)\,{\rm e}^{{\rm i}\,(\vec{k}\cdot\vec{r}-\omega\,t)},
\end{eqnarray}
\begin{eqnarray}
\vec{\tau}\times \vec{\tau}=0,
\end{eqnarray}
\begin{eqnarray}
&&  \vec{\mathcal{M}}= {\rm i}\hbar \left[ (\vec{\beta}\times \vec{\ell}) \cdot \vec{S}\right] (\vec{u}\times \hat{k}) {\rm e}^{{\rm i}\,2\vec{k}\cdot \vec{r}}=0,
\end{eqnarray}
\begin{eqnarray}
 \vec{\mathcal{N}}&=& - {\rm e}^{{\rm i}\,2\vec{k}\cdot \vec{r}} \left[ \hat{k} \times (\vec{\tau}\times\vec{\tau})\right]
=0.
 \end{eqnarray}
Based on which, we have the ``magnetic'' field as
\begin{eqnarray}
 \vec{{B}}(\vec{r}, t) &=& \Big[\vec{\nabla}\times\vec{{A}}(\vec{r})\Big]
                        {\rm e}^{-{\rm i}\,\omega\,t}
                  -{\rm i}\,g\,\vec{\mathcal{M}}\,{\rm e}^{
                        -{\rm i}\,2\,\omega\,t}\nonumber\\
&=& {\rm i} \left[(\vec{k} \times\vec{R}_0) \openone+  (\vec{\beta}\cdot \vec{S}) (\vec{k} \times\vec{u})\right]
\,{\rm e}^{{\rm i}\,(\vec{k}\cdot\vec{r}-\omega\,t)}\nonumber\\
&=& {\rm i} (\vec{k} \times\vec{\mathcal{R}}_0)
\,{\rm e}^{{\rm i}\,(\vec{k}\cdot\vec{r}-\omega\,t)},
\end{eqnarray}
and the ``electric'' field as
\begin{eqnarray}
\vec{{E}}(\vec{r}, t)&=& -\hat{k} \times \vec{B}(\vec{r}, t),
\end{eqnarray}
with
\begin{eqnarray}
\vec{\mathcal{R}}_0= \vec{R}_0 \openone + (\vec{\beta}\cdot \vec{S}) \vec{u}.
\end{eqnarray}
Similar to Case~(iv), the fields $\vec{B}$ and $\vec{E}$ form an Abelian Maxwell-type wave with a fixed matrix amplitude.

\vspace{5mm}

\centerline{\emph{3.6. Case (vi) $\vec{u}\neq0$, $\vec{u}\cdot\vec{u}\neq0$, $\vec{\beta}\neq0$, $\vec{\beta}\cdot\vec{\beta}=0$,
}}

\centerline{\emph{$\vec{\ell} \neq0$,  $\vec{\ell}\cdot\vec{\beta}=0$}}

\vspace{5mm}

In this case, we have
\begin{eqnarray}
\vec{R}_a = \beta_a\vec{u}+\ell_a\hat{k}, \qquad (a=1,2,3),
\end{eqnarray}
with $\vec{u}\cdot \hat{k}=0$. From
\begin{eqnarray}
\vec{Q}_a
&=& (\vec{u}\cdot\vec{u})\left[\left(\vec{\ell}\cdot\vec{\beta}\right)\beta_a-\left(\vec{\beta}\cdot\vec{\beta}\right) \ell_a \right] \hat{k},
\end{eqnarray}
one finds that the constraint condition (\ref{eq:g2-Qxyz}) is satisfied.
Because $\vec{\beta}=(\beta_1, \beta_2, \beta_3)\neq0$, $\vec{\beta}\cdot\vec{\beta}=0$,
$\vec{\ell}\cdot\vec{\beta}=0$, thus one has
\begin{eqnarray}
&& \vec{\beta}\cdot\vec{\beta}=\beta_1^2+\beta_2^2+\beta_3^2=0, \nonumber\\
&& \vec{\ell}\cdot\vec{\beta}=\ell_1\beta_1+\ell_2\beta_2+\ell_3\beta_3=0.
\end{eqnarray}

\begin{remark}Because $\vec{\beta}=(\beta_1, \beta_2, \beta_3)\neq 0$, from $\vec{\beta}\cdot\vec{\beta}=0$, we easily know that at least two of $\{\beta_1, \beta_2, \beta_3\}$ are not zero. Without loss of generality, we let
\begin{eqnarray}
\beta_1=b=b_1+{\rm i} b_2 \neq 0, \;\;\; \beta_2=d=d_1+{\rm i} d_2\neq 0,
\end{eqnarray}
where $b_1, b_2, d_1, d_2$ are real numbers. Then one has
\begin{eqnarray}
\beta_3= \pm\sqrt{-\beta_1^2-\beta_2^2}=\pm\sqrt{-b^2-d^2}.
\end{eqnarray}
For simplicity, we select
\begin{eqnarray}
\beta_3= \sqrt{-\beta_1^2-\beta_2^2}=\sqrt{-b^2-d^2},
\end{eqnarray}
thus we have
\begin{eqnarray}
\vec{\beta}=(b, d, \sqrt{-b^2-d^2}), \;\;\; b\neq 0, \;\;\; d\neq 0.
\end{eqnarray}
$\blacksquare$
\end{remark}

\emph{Analysis 1.---} Suppose $\beta_3=0$, i.e., $\vec{\beta}$ has only two nonzero components. Since
\begin{eqnarray}
\vec{\beta}\neq0,
\qquad
\vec{\beta}\cdot\vec{\beta}
=
\beta_1^2+\beta_2^2
=
0,
\end{eqnarray}
both $\beta_1$ and $\beta_2$ are nonzero, and
\begin{eqnarray}
\beta_2=\varepsilon\, {\rm i}\beta_1,
\qquad
\varepsilon=\pm1.
\end{eqnarray}
Writing $\beta_1=b\neq0$, we obtain
\begin{eqnarray}
\vec{\beta}
=
b(1, \varepsilon\, {\rm i}, 0).
\end{eqnarray}
The condition $\vec{\ell}\cdot\vec{\beta}=0$ becomes
\begin{eqnarray}
\ell_1+\varepsilon\, {\rm i}\ell_2=0,
\end{eqnarray}
or equivalently,
\begin{eqnarray}
\ell_2=\varepsilon\, {\rm i}\ell_1.
\end{eqnarray}
Therefore, every vector $\vec{\ell}$ satisfying
$\vec{\ell}\cdot\vec{\beta}=0$ can be written as
\begin{eqnarray}
\vec{\ell}
=
\alpha\vec{\beta}
+
\delta(0,0,1)
=
\left(
\alpha b,
\varepsilon\, {\rm i}\alpha b,
\delta
\right),
\end{eqnarray}
where $\alpha,\delta\in\mathbb{C}$, and $\vec{\ell}\neq0$.

In this case,
\begin{eqnarray}
\vec{\beta}\times\vec{\ell}
&=&
b(1,\varepsilon\, {\rm i},0)
\times
\left(
\alpha b,
\varepsilon\, {\rm i}\alpha b,
\delta
\right)
=\left(
\varepsilon\, {\rm i} b\delta,
-b\delta,
0
\right)\nonumber\\
&=& \varepsilon\, {\rm i} \delta b (1, \varepsilon\, {\rm i}, 0)=
\varepsilon\, {\rm i}\delta\vec{\beta}.
\end{eqnarray}
Thus $\vec{\beta}\times\vec{\ell}$ is always proportional to
$\vec{\beta}$, although it need not vanish.

The three vectors $\vec{R}_a$'s take the following explicit forms
\begin{eqnarray}
\vec{R}_1
&=&\beta_1\vec{u}+\ell_1\hat{k}=
b\left(\vec{u}+\alpha\hat{k}\right),
\nonumber\\
\vec{R}_2
&=&\beta_2\vec{u}+\ell_2\hat{k}=
\varepsilon\, {\rm i}b
\left(\vec{u}+\alpha\hat{k}\right),
\nonumber\\
\vec{R}_3
&=&\beta_3\vec{u}+\ell_3\hat{k}=
\delta\hat{k}.
\end{eqnarray}
Let
\begin{eqnarray}
&&\mathcal{C}
=
\vec{\beta}\cdot\vec{S}
=
b\left(S_x+\varepsilon \, {\rm i}S_y\right), \nonumber\\
&&\mathcal{L}
=
\vec{\ell}\cdot\vec{S}
=
\alpha \, \mathcal{C}+\delta S_z.
\end{eqnarray}
By using
\begin{eqnarray}
[\mathcal{L}, \mathcal{C}]&=& [\delta S_z, \mathcal{C}]
= \delta [S_z, b\left(S_x+\varepsilon \, {\rm i}S_y\right)]\nonumber\\
&=&\delta b [{\rm i}\hbar S_y -\varepsilon{\rm i} \, {\rm i}\hbar S_x]= \delta b [{\rm i}\hbar S_y +\varepsilon\, \hbar S_x] \nonumber\\
&=& \varepsilon\, \hbar \delta b [ S_x+\varepsilon\, {\rm i} S_y]
\end{eqnarray}
%
we find
\begin{eqnarray}
[\mathcal{L}, \mathcal{C}]
=
\varepsilon\hbar\delta \, \mathcal{C}.
\end{eqnarray}
Hence the commutator is proportional to the same color generator
$\mathcal{C}$. It vanishes when $\delta=0$ and is nonzero when
$\delta\neq0$.

For example, taking
\begin{eqnarray}
\varepsilon=1,
\qquad
b=1,
\qquad
\alpha=0,
\qquad
\delta=1,
\end{eqnarray}
gives
\begin{eqnarray}
\vec{\beta}
=
(1,{\rm i},0),
\qquad
\vec{\ell}
=
(0,0,1).
\end{eqnarray}
One can directly verify that
\begin{eqnarray}
\vec{\beta}\cdot\vec{\beta}=0,
\qquad
\vec{\ell}\cdot\vec{\beta}=0,
\qquad
\vec{\beta}\times\vec{\ell}
=
{\rm i}\vec{\beta}.
\end{eqnarray}
The corresponding vectors $\vec{R}_a$'s are
\begin{eqnarray}
\vec{R}_1=\vec{u},
\qquad
\vec{R}_2={\rm i}\vec{u},
\qquad
\vec{R}_3=\hat{k}.
\end{eqnarray}

\emph{Analysis 2.---} Suppose $\beta_3\neq0$. We can write
\begin{eqnarray}
\beta_1=b,
\qquad
\beta_2=d,
\qquad
\beta_3=\rho,
\end{eqnarray}
where
\begin{eqnarray}
\rho\neq0,
\qquad
b^2+d^2+\rho^2=0.
\end{eqnarray}
Thus
\begin{eqnarray}
\vec{\beta}=(b,d,\rho),
\qquad
\rho^2=-b^2-d^2.
\end{eqnarray}
The two vectors
\begin{eqnarray}
\vec{\beta}=(b,d,\rho),
\qquad
\vec{v}=(-d,b,0)
\end{eqnarray}
are linearly independent and both perpendicular to $\vec{\beta}$,
because
\begin{eqnarray}
\vec{\beta}\cdot\vec{\beta}=0,
\qquad
\vec{v}\cdot\vec{\beta}=-db+bd=0.
\end{eqnarray}
Consequently, every vector $\vec{\ell}$ satisfying
$\vec{\ell}\cdot\vec{\beta}=0$ can be written as
\begin{eqnarray}
\vec{\ell}
=
\alpha\vec{\beta}
+
\gamma\vec{v},
\end{eqnarray}
i.e.,
\begin{eqnarray}
\vec{\ell}
=
\left(
\alpha b-\gamma d,
\alpha d+\gamma b,
\alpha\rho
\right),
\end{eqnarray}
where $\alpha,\gamma\in\mathbb{C}$, and $\vec{\ell}\neq0$.

Since
\begin{eqnarray}
\vec{\beta}\times\vec{v}
&=&
(b,d,\rho)\times(-d,b,0)
\nonumber\\
&=&
\left(
-\rho b,
-\rho d,
b^2+d^2
\right)
\nonumber\\
&=&
\left(
-\rho b,
-\rho d,
-\rho^2
\right)
=
-\rho\vec{\beta},
\end{eqnarray}
we obtain
\begin{eqnarray}
\vec{\beta}\times\vec{\ell}
=
-\gamma\rho \, \vec{\beta}.
\end{eqnarray}
Thus in this analysis, $\vec{\beta}\times\vec{\ell}$ is also proportional to $\vec{\beta}$.

The three vectors $\vec{R}_a$'s are
\begin{eqnarray}
\vec{R}_1
&=&\beta_1\vec{u}+\ell_1\hat{k}=
b\left(\vec{u}+\alpha\hat{k}\right)
-\gamma d\hat{k},
\nonumber\\
\vec{R}_2
&=& \beta_2\vec{u}+\ell_2\hat{k}=
d\left(\vec{u}+\alpha\hat{k}\right)
+\gamma b\hat{k},
\nonumber\\
\vec{R}_3
&=&\beta_3\vec{u}+\ell_3\hat{k}=
\rho\left(\vec{u}+\alpha\hat{k}\right).
\end{eqnarray}
Let
\begin{eqnarray}
\mathcal{C}
&=&
\vec{\beta}\cdot\vec{S}
=
b S_x+d S_y+\rho S_z,
\nonumber\\
\mathcal{V}
&=&
\vec{v}\cdot\vec{S}
=
-dS_x+bS_y,
\nonumber\\
\mathcal{L}
&=&
\vec{\ell}\cdot\vec{S}
=
\alpha \mathcal{C}+\gamma \mathcal{V},
\end{eqnarray}
we then have
\begin{eqnarray}
[\mathcal{L}, \mathcal{C}]
=
{\rm i}\hbar\gamma\rho \, \mathcal{C}.
\end{eqnarray}
Hence the commutator is again proportional to $\mathcal{C}$. It vanishes when
$\gamma=0$ and is nonzero when $\gamma\neq0$.

For example, after taking
\begin{eqnarray}
b=1,
\quad
d=1,
\quad
\rho={\rm i}\sqrt{2},
\quad
\alpha=0,
\quad
\gamma=1,
\end{eqnarray}
one has
\begin{eqnarray}
\vec{\beta}
=
(1,1,{\rm i}\sqrt{2}),
\qquad
\vec{\ell}
=
(-1,1,0).
\end{eqnarray}
One can directly verify that
\begin{eqnarray}
\vec{\beta}\cdot\vec{\beta}
=
1+1+\left({\rm i}\sqrt{2}\right)^2
=
0,
\end{eqnarray}
\begin{eqnarray}
\vec{\ell}\cdot\vec{\beta}
=
-1+1
=
0,
\end{eqnarray}
and
\begin{eqnarray}
\vec{\beta}\times\vec{\ell}
=
-{\rm i}\sqrt{2}\,\vec{\beta}.
\end{eqnarray}
The corresponding vectors are
\begin{eqnarray}
&& \vec{R}_1
=\vec{u}-\hat{k},\nonumber\\
&&\vec{R}_2
=\vec{u}+\hat{k},\nonumber\\
&& \vec{R}_3
= {\rm i}\sqrt{2}\,\vec{u}.
\end{eqnarray}

\emph{Analysis 3.---} The above two analyses exhaust all the possibilities of $\beta_3=0$ and
$\beta_3\neq0$. In both cases, there exists a complex number
$\kappa$ such that
\begin{eqnarray}
\vec{\beta}\times\vec{\ell}
=
\kappa\vec{\beta},
\end{eqnarray}
where
\begin{eqnarray}
\kappa
=
\left\{
\begin{array}{ll}
\varepsilon\, {\rm i}\delta,
&
\;\; \beta_3=0,
\\[1mm]
-\gamma\rho,
&
\;\; \beta_3\neq0.
\end{array}
\right.
\end{eqnarray}
Therefore,
\begin{eqnarray}
\left[
(\vec{\beta}\times\vec{\ell})\cdot\vec{S}
\right]= \kappa \vec{\beta}\cdot\vec{S}
=\kappa \, \mathcal{C}.
\end{eqnarray}

For both analyses, the matrix vector $\vec{\tau}$ and the potentials
can be written as
\begin{eqnarray}
\vec{\tau}
&=&
\vec{R}_0\openone
+
\mathcal{C}\, \vec{u}
+
\mathcal{L}\, \hat{k},
\\
\vec{{A}}(\vec{r},t)
&=&
\left[
\vec{R}_0\openone
+
\mathcal{C}\,\vec{u}
+
\mathcal{L}\,\hat{k}
\right]
{\rm e}^{{\rm i}(\vec{k}\cdot\vec{r}-\omega t)},
\\
\varphi(\vec{r},t)
&=&
\left[
(\vec{R}_0\cdot\hat{k})\openone
+
\mathcal{L}
\right]
{\rm e}^{{\rm i}(\vec{k}\cdot\vec{r}-\omega t)}.
\end{eqnarray}
The corresponding ``magnetic'' and ``electric'' fields are
\begin{eqnarray}
\vec{{B}}(\vec{r},t)
&=&
{\rm i}
\left[
(\vec{k}\times\vec{R}_0)\openone
+
\mathcal{C}(\vec{k}\times\vec{u})
\right]
{\rm e}^{{\rm i}(\vec{k}\cdot\vec{r}-\omega t)}\nonumber\\
&&-g\hbar\kappa \mathcal{C}
(\hat{k}\times\vec{u})
{\rm e}^{2{\rm i}(\vec{k}\cdot\vec{r}-\omega t)},
\\
\vec{{E}}(\vec{r},t)
&=&
-\hat{k}\times\vec{{B}}(\vec{r},t).
\end{eqnarray}

\subsection{\texorpdfstring{Waves with Arbitrary Profiles and Their Sources}{Waves with Arbitrary Profiles and Their Sources}}\label{sec:profiles}

The common exponential factor in the potentials above can be replaced by any smooth function of the wave phase. Under the same constraints, the resulting fields still satisfy the vacuum YM equations.

To show this, let us set $\vec{R}_0=0$ and choose $\hat{k}=\hat{z}$. We write $\xi=z-ct$, $\mathcal{C}=\vec{\beta}\cdot\vec{S}$, and $\mathcal{L}=\vec{\ell}\cdot\vec{S}$, and replace ${\rm e}^{{\rm i}k\xi}$ by a smooth function $p(\xi)$. The potentials become
\begin{eqnarray}\label{eq:profile-potentials}
\varphi&=&\mathcal{L}p(\xi),\nonumber\\
\vec{A}&=&(\vec{u}\mathcal{C}+\hat{z}\mathcal{L})p(\xi),\qquad
\vec{u}\cdot\hat{z}=0.
\end{eqnarray}
From Eq.~(\ref{eq:mag-2}), the fields are
\postdisplaypenalty=10000
\begin{eqnarray}\label{eq:profile-fields}
\vec{E}&=&\vec{u}\Psi,\qquad
\vec{B}=(\hat{z}\times\vec{u})\Psi,\nonumber\\
\Psi&=&\mathcal{C}p'-{\rm i}g[\mathcal{L},\mathcal{C}]p^2,
\end{eqnarray}
where $p'=dp/d\xi$.\postdisplaypenalty=0\relax

The fields remain transverse and satisfy $\vec{B}=\hat{z}\times\vec{E}$. Since $c^{-1}\partial_t p=-\partial_zp$, the terms containing $p''$ cancel in the YM equations. With $A_z=\varphi=\mathcal{L}p$, the terms containing $pp'$ also cancel between the derivative and commutator terms. The remaining term is
\begin{eqnarray}\label{eq:profile-residual}
D_\mu F^{\mu\nu}&=&-g^2(\vec{u}\cdot\vec{u})p^3
[\mathcal{C},[\mathcal{L},\mathcal{C}]]n^\nu,
\end{eqnarray}
where $n^\nu=(1,0,0,1)$ and $x^0=ct$. Using the SU(2) commutation relations, we have
\begin{eqnarray}\label{eq:profile-color-condition}
[\mathcal{C},[\mathcal{L},\mathcal{C}]]
&=&\hbar^2\big[(\vec{\ell}\cdot\vec{\beta})\vec{\beta}
-(\vec{\beta}\cdot\vec{\beta})\vec{\ell}\big]\cdot\vec{S}.
\end{eqnarray}
Thus the constraint in Eq.~(\ref{eq:master-complex-constraint}) makes Eq.~(\ref{eq:profile-residual}) vanish for any $p(\xi)$. The Bianchi identity is satisfied because the fields are derived from the potentials. No further equation for $p(\xi)$ is needed.

For example, take $\hbar=1$, $\mathcal{C}=S_x$, $\mathcal{L}=S_y$, and $\vec{u}=(1,{\rm i},0)$, with $S_a=\sigma_a/2$ and $g\neq0$. Then
\begin{eqnarray}\label{eq:profile-nonabelian-example}
E_x&=&S_xp'-gS_zp^2,\nonumber\\
D_xE_x&=&g^2p^3S_y,\nonumber\\
{}[E_x,D_xE_x]&=&{\rm i}g^2p^3(p'S_z+gp^2S_x).
\end{eqnarray}
The last expression is nonzero wherever $p\neq0$. Since $E_x$ and $D_xE_x$ both transform by conjugation, the field cannot be reduced to a single fixed color generator there. Choosing a smooth $p(\xi)$ that vanishes outside a finite interval therefore gives a genuinely non-Abelian pulse of finite duration. Its shape and duration can be varied freely.

Such a pulse propagates without an external source. To construct a source that generates it from vacuum, let $h(z)$ be a real smooth function with $h=0$ for $z\leq0$ and $h=1$ for $z\geq d$, where $d>0$. We take
\begin{eqnarray}\label{eq:source-layer-potentials}
\varphi_h&=&h\mathcal{L}p,\nonumber\\
\vec{A}_h&=&h(\vec{u}\mathcal{C}+\hat{z}\mathcal{L})p.
\end{eqnarray}
These potentials smoothly join vacuum on one side of a planar layer to the outgoing pulse on the other. Substituting Eq.~(\ref{eq:source-layer-potentials}) into the YM equations with a source, $D_\mu F_h^{\mu\nu}=J^\nu$, and using the constraint in Eq.~(\ref{eq:master-complex-constraint}), we obtain
\begin{eqnarray}\label{eq:source-layer-current}
J^0&=&-\mathcal{L}(h''p+h'p'),\nonumber\\
J^z&=&-\mathcal{L}h'p',\nonumber\\
\vec{J}_{\perp}&=&-\vec{u}\mathcal{C}(h''p+2h'p')+3{\rm i}g hh'\vec{u}[\mathcal{L},\mathcal{C}]p^2,
\end{eqnarray}
where the primes on $h$ denote derivatives with respect to $z$, and $D_\mu$ is formed from $A_{h\mu}$. The current is nonzero only within the layer. The current needed to generate the complex pulse in Eq.~(\ref{eq:profile-nonabelian-example}) must also be complex-valued. It satisfies the covariant conservation law,
\begin{eqnarray}\label{eq:source-layer-conservation}
D_\nu J^\nu&=&\frac12[D_\nu,D_\mu]F_h^{\mu\nu}\nonumber\\
&=&\frac{{\rm i}g}{2}[F_{h\,\nu\mu},F_h^{\mu\nu}]=0.
\end{eqnarray}

Choose $p(\xi)=0$ outside $[-w,w]$, with $w>0$. The fields then vanish everywhere for $t<-w/c$. The current acts for a finite time and generates the pulse. At $t>(d+w)/c$, the current has vanished and the entire pulse has left the layer. It continues to propagate freely in the source-free region $z>d$.

\section{Physical Discussion}\label{sec:V}

\emph{Discussion 1: Abelian and Non-Abelian Structures of the Wave Solutions.---}We now examine whether the above solutions can be transformed into a field containing only one fixed color generator by an SU(2) gauge transformation. Let
\begin{eqnarray}
\mathcal{C}=\vec{\beta}\cdot\vec{S},
\qquad
\mathcal{L}=\vec{\ell}\cdot\vec{S},
\qquad
f={\rm e}^{{\rm i}(\vec{k}\cdot\vec{r}-\omega t)}.
\end{eqnarray}
The traceless parts of the potentials can be written as
\begin{eqnarray}
A_0^{\rm nc}=f\mathcal{L},
\qquad
A_j^{\rm nc}=-f\left(u_j\mathcal{C}+\hat{k}_j\mathcal{L}\right).
\end{eqnarray}
For $g\neq0$, $\vec{u}\neq0$, and $\vec{\beta}\neq0$, suppose that an SU(2) gauge transformation ${\cal U}(x)$ reduces the traceless potential to a field proportional to a fixed nonzero element $T$ of the complex span of the SU(2) generators. Since the transformed traceless potential commutes with $T$, its adjoint covariant derivative satisfies
\begin{eqnarray}
D_\mu^\prime T\equiv\partial_\mu T+{\rm i}g[A_\mu^\prime,T]=0.
\end{eqnarray}
Therefore, in the original gauge there exists
\begin{eqnarray}
\mathcal{T}={\cal U}^{-1}T{\cal U}
\end{eqnarray}
satisfying
\begin{eqnarray}\label{eq:covariantly-constant-generator}
D_\mu\mathcal{T}\equiv\partial_\mu\mathcal{T}+{\rm i}g[A_\mu,\mathcal{T}]=0.
\end{eqnarray}
Because ${\cal U}$ is unitary, we also have
\begin{eqnarray}\label{eq:unitary-norm-condition}
\mathrm{Tr}(\mathcal{T}^{\dagger}\mathcal{T})=\mathrm{Tr}(T^{\dagger}T),
\end{eqnarray}
which is independent of the spacetime coordinates.

For the calculation below, we use the same transformation formula algebraically with the auxiliary complex matrix
\begin{eqnarray}
\Omega=\exp\left(-\frac{g}{k}f\mathcal{L}\right).
\end{eqnarray}
The matrix $\Omega$ need not be unitary and is not used as an allowed SU(2) gauge transformation in the classification. Using $\partial_0 f=-{\rm i}kf$ and $\partial_j f={\rm i}k\hat{k}_j f$, it gives
\begin{eqnarray}
\widetilde{A}_0^{\rm nc}=0,
\qquad
\widetilde{A}_j^{\rm nc}=-fu_j\,\Omega\mathcal{C}\Omega^{-1},
\end{eqnarray}
where
\begin{eqnarray}\label{eq:transformed-C-expansion}
f\Omega\mathcal{C}\Omega^{-1}
&=&f\mathcal{C}-\frac{g}{k}f^2[\mathcal{L},\mathcal{C}]\nonumber\\
&&+\frac{g^2}{2k^2}f^3[\mathcal{L},[\mathcal{L},\mathcal{C}]]+\cdots.
\end{eqnarray}
Applying the same change of variables to Eq.~(\ref{eq:covariantly-constant-generator}), we obtain a nonzero $\widetilde{\mathcal{T}}=\Omega\mathcal{T}\Omega^{-1}$. Since $\widetilde{A}_0^{\rm nc}=0$, the temporal component of the transformed equation gives $\partial_0\widetilde{\mathcal{T}}=0$. The spatial components and the different harmonics in Eq.~(\ref{eq:transformed-C-expansion}) then give
\begin{eqnarray}
[\mathcal{C},\widetilde{\mathcal{T}}]=0,
\qquad
[[\mathcal{L},\mathcal{C}],\widetilde{\mathcal{T}}]=0.
\end{eqnarray}
Since $\widetilde{\mathcal{T}}$ and $\mathcal{C}$ both lie in the complex span of the SU(2) generators and $\mathcal{C}\neq0$, the first relation implies $\widetilde{\mathcal{T}}\propto\mathcal{C}$. The second relation then gives
\begin{eqnarray}
[[\mathcal{L},\mathcal{C}],\mathcal{C}]
=-\hbar^2\left[(\vec{\ell}\times\vec{\beta})\times\vec{\beta}\right]\cdot\vec{S}=0,
\end{eqnarray}
and hence
\begin{eqnarray}\label{eq:Abelian-condition}
(\vec{\ell}\times\vec{\beta})\times\vec{\beta}=(\vec\ell\cdot\vec\beta)\vec\beta-(\vec\beta\cdot\vec\beta)\vec\ell=0.
\end{eqnarray}
For $\vec{\beta}\neq0$, Eq.~(\ref{eq:Abelian-condition}) gives
\begin{eqnarray}\label{eq:L-C-eigencondition}
[\mathcal{L},\mathcal{C}]=\lambda\mathcal{C}
\end{eqnarray}
with a complex constant $\lambda$.

We next use the unitary condition in Eq.~(\ref{eq:unitary-norm-condition}). Under Eq.~(\ref{eq:L-C-eigencondition}), the traceless color-electric field becomes
\begin{eqnarray}
\vec{E}^{\rm nc}={\rm i}\left(kf-g\lambda f^2\right)\vec{u}\,\mathcal{C}.
\end{eqnarray}
From Eq.~(\ref{eq:covariantly-constant-generator}), one has $[F_{\mu\nu},\mathcal{T}]=0$. At a generic phase $\vec{E}^{\rm nc}\neq0$, and therefore $[\mathcal{C},\mathcal{T}]=0$. Since $\mathcal{T}$ and $\mathcal{C}$ both lie in the complex span of the SU(2) generators and $\mathcal{C}\neq0$, this implies
\begin{eqnarray}
\mathcal{T}=h(x)\mathcal{C}.
\end{eqnarray}
The temporal component of Eq.~(\ref{eq:covariantly-constant-generator}) becomes
\begin{eqnarray}
\partial_0 h+{\rm i}g\lambda f h=0,
\end{eqnarray}
which gives
\begin{eqnarray}
h=h_0\exp\left(\frac{g\lambda}{k}f\right).
\end{eqnarray}
Therefore,
\begin{eqnarray}
\mathrm{Tr}(\mathcal{T}^{\dagger}\mathcal{T})
=|h_0|^2\exp\left[2\mathrm{Re}\left(\frac{g\lambda}{k}f\right)\right]\mathrm{Tr}(\mathcal{C}^{\dagger}\mathcal{C}).
\end{eqnarray}
Since $f={\rm e}^{{\rm i}(\vec{k}\cdot\vec{r}-\omega t)}$, Eq.~(\ref{eq:unitary-norm-condition}) can hold for all $\vec{r}$ and $t$ only when $\lambda=0$. Thus
\begin{eqnarray}\label{eq:SU2-reducibility-condition}
[\mathcal{L},\mathcal{C}]=0
\qquad\Longleftrightarrow\qquad
\vec{\beta}\times\vec{\ell}=0.
\end{eqnarray}
Conversely, if $\vec{\beta}\times\vec{\ell}=0$ and $\vec{\beta}\neq0$, then $\vec{\ell}\parallel\vec{\beta}$ and $\mathcal{L}\parallel\mathcal{C}$. In this case the original traceless potential already contains only the fixed color generator $\mathcal{C}$. Therefore, for $g\neq0$, $\vec{u}\neq0$, and $\vec{\beta}\neq0$, Eq.~(\ref{eq:SU2-reducibility-condition}) is the necessary and sufficient condition for reduction to a single color generator by an SU(2) gauge transformation.

For Case~(i), $\vec{u}=0$, and for Case~(ii), $\vec{\beta}=0$; in both cases the traceless potential contains only the fixed generator $\mathcal{L}$. For Case~(iv), $\vec{\ell}\parallel\vec{\beta}$, and for Case~(v), $\vec{\ell}=0$, so these solutions are also single-generator solutions. Case~(iii) is reducible when $\vec{\beta}\times\vec{\ell}=0$ and gauge-irreducible when $\vec{\beta}\times\vec{\ell}\neq0$. For Case~(vi), the algebraic analysis gives $\vec{\beta}\times\vec{\ell}=\kappa\vec{\beta}$; the solution is reducible for $\kappa=0$ and gauge-irreducible for $\kappa\neq0$. Thus, for $g\neq0$, the genuinely non-Abelian solutions satisfy
\begin{eqnarray}\label{eq:non-Abelian-condition}
\vec{u}\neq0,
\qquad
\vec{\beta}\neq0,
\qquad
\vec{\beta}\times\vec{\ell}\neq0.
\end{eqnarray}
They occur in Cases~(iii) and~(vi).

The reducibility criterion
established above organizes the exact wave solutions into six cases and
two families, as summarized in Table~\ref{tab:classification}. Cases~(i),
(ii), (iv), and~(v) are single-generator solutions. Cases~(iii) and~(vi)
contain both a single-generator subbranch with
\(\vec{\beta}\times\vec{\ell}=0\) and a genuinely non-Abelian subbranch
with \(\vec{\beta}\times\vec{\ell}\neq0\). Thus Family~I contains the
single-generator solutions, while Family~II contains the gauge-irreducible
subbranches of Cases~(iii) and~(vi). In Case~(iii),
\(\vec{u}\cdot\vec{u}=0\) gives circular transverse polarization; in
Case~(vi), \(\vec{u}\cdot\vec{u}\neq0\) and
\(\vec{\beta}\cdot\vec{\beta}=0\). In the present gauge, the Family~II
solutions contain the nonlinear second-harmonic term discussed below.
\vspace{5mm}
\onecolumngrid
\vspace{5mm}

\begin{table}[H]
\centering
\small
\renewcommand{\arraystretch}{1.2}
\caption{Classification of the exact plane-wave solutions under SU(2) gauge transformations. For \(g\neq0\), \(\vec{u}\neq0\), and \(\vec{\beta}\neq0\), the traceless color potential is reducible to a single fixed color generator if and only if \(\vec{\beta}\times\vec{\ell}=0\), equivalently \([\mathcal{L},\mathcal{C}]=0\). The nonvanishing conditions already stated in the text are omitted in the table for brevity.}
\label{tab:classification}
\begin{tabular}{c|c|c|c|c}
\hline
Case & Conditions & \([\mathcal{L},\mathcal{C}]\) & Gauge-reducible? & Family \\
\hline
(i)  & \(\vec{u}=0\) & \(0\) & yes & I (Abelian) \\
(ii) & \(\vec{\beta}=0\) & \(0\) & yes & I (Abelian) \\
(iii)& \(\vec{u}\neq0,\ \vec{u}\cdot\vec{u}=0,\ \vec{\beta}\neq0,\ \vec{\ell}\ \text{arbitrary}\) & \(0\) iff \(\vec{\beta}\times\vec{\ell}=0\) & iff \(\vec{\beta}\times\vec{\ell}=0\) & I if \(=0\); II if \(\neq0\) \\
(iv) & \(\vec{\ell}\parallel\vec{\beta}\) & \(0\) & yes & I (Abelian) \\
(v)  & \(\vec{\ell}=0\) & \(0\) & yes & I (Abelian) \\
(vi) & \(\vec{\beta}\cdot\vec{\beta}=0,\ \vec{\ell}\cdot\vec{\beta}=0,\ \vec{\ell}\neq0\) & \(0\) iff \(\vec{\beta}\times\vec{\ell}=0\) & iff \(\vec{\beta}\times\vec{\ell}=0\) & I if \(=0\); II if \(\neq0\) \\
\hline
\end{tabular}
\vspace{2mm}
\end{table}

\vspace{5mm}
\twocolumngrid
\vspace{5mm}

\emph{Discussion 2: The Double-Frequency Structure of the Wave Solutions.---}For the nontrivial branches with $\vec{u}\neq0$ and $\vec{\beta}\neq0$, the color-electric field can be written as
\begin{eqnarray}
\vec{E}(\vec{r},t)
&=&
{\rm i}k\left[\vec{R}_0\openone
-\left(\vec{R}_0\cdot\hat{k}\right)\hat{k}\,\openone
+(\vec{\beta}\cdot\vec{S})\,\vec{u}\right]{\rm e}^{{\rm i}\theta}\nonumber\\
&&- g\hbar\left[(\vec{\beta}\times\vec{\ell})\cdot\vec{S}\right]\vec{u}\,{\rm e}^{2{\rm i}\theta},
\label{eq:E-two-harmonics}\label{eq:E-offset}
\end{eqnarray}
where $\theta\equiv \vec{k}\cdot\vec{r}-\omega t$. Let
\begin{eqnarray}\label{eq:D-def}
\mathcal{D}=(\vec{\beta}\times\vec{\ell})\cdot\vec{S}.
\end{eqnarray}
Together with Eq.~(\ref{eq:B-1c}), Eq.~(\ref{eq:E-two-harmonics}) shows that, in the present gauge, the field strength has the double-frequency form
\begin{eqnarray}\label{eq:F-two-harmonics}
F_{\mu\nu}=F_{\mu\nu}^{(1)}{\rm e}^{{\rm i}\theta}+F_{\mu\nu}^{(2)}{\rm e}^{2{\rm i}\theta}.
\end{eqnarray}
The fundamental term comes from the derivative part of the field strength, whereas the second-harmonic term comes from the nonlinear commutator of two gauge potentials. Since the gauge potential contains only the fundamental phase and the field strength is at most quadratic in the gauge potential, no higher harmonic occurs in $F_{\mu\nu}$ for the present ansatz. The second harmonic has frequency $2\omega$ and wave vector $2\vec{k}$. Because $\omega=kc$, it also satisfies $2\omega=c|2\vec{k}|$ and therefore co-propagates with the fundamental mode at the same phase velocity. Its amplitude is proportional to $g\mathcal{D}$ and vanishes in the Abelian limit $g\to0$.

For $g\neq0$, $\vec{u}\neq0$, and $\vec{\beta}\neq0$, one has
\begin{eqnarray}
\mathcal{D}=0
\qquad\Longleftrightarrow\qquad
\vec{\beta}\times\vec{\ell}=0,
\end{eqnarray}
because $S_x$, $S_y$ and $S_z$ are linear independent. According to Eq.~(\ref{eq:SU2-reducibility-condition}), this is precisely the condition for reduction to a single fixed color generator by an SU(2) gauge transformation. Thus, in the present gauge, the single-generator branch has no nonlinear second harmonic, whereas every genuinely non-Abelian solution in Family~II contains a nonzero second-harmonic component. The frequency content of the field strength in this plane-wave representation therefore follows the same division as the gauge-reducibility classification: the reducible branch contains only the fundamental frequency (apart from special pure-gauge cases), while the genuinely non-Abelian branch contains both the fundamental and the second harmonic.

The two harmonics are phase locked, with relative phase $\theta$. Consequently, if their amplitudes have a nonzero Hermitian overlap, a quadratic Hermitian quantity contains an interference term proportional to ${\rm e}^{{\rm i}\theta}$ and its complex conjugate, corresponding to a modulation at the difference frequency $2\omega-\omega=\omega$. The decomposition in Eq.~(\ref{eq:F-two-harmonics}) refers to the present gauge representation, while the SU(2) reducibility criterion itself is gauge invariant.

\emph{Discussion 3: Energy Structure of the Double-Frequency Waves.---}The double-frequency field strength discussed above leads to a characteristic energy structure. We write the color-electric field as
\begin{eqnarray}\label{eq:E-1d}
\vec{E}(\vec{r},t)&=&\vec{E}_1\,{\rm e}^{{\rm i}\theta}+\vec{E}_2\,{\rm e}^{2{\rm i}\theta},
\end{eqnarray}

where $\theta\equiv\vec{k}\cdot\vec{r}-\omega t$, and
\begin{eqnarray}
\vec{E}_1&=&{\rm i}k\left[\vec{R}_0\openone-(\vec{R}_0\cdot\hat{k})\hat{k}\openone+\mathcal{C}\vec{u}\right],\nonumber\\
\vec{E}_2&=&-g\hbar\mathcal{D}\vec{u},
\end{eqnarray}
where $\mathcal{C}$ and $\mathcal{D}$ are the color matrices defined above. For the complex-valued fields considered here, we define the SU(2)-gauge-invariant Hermitian energy density by
\begin{eqnarray}\label{eq:Hermitian-energy-density}
\mathcal{E}&=&\frac{1}{2}\mathrm{Tr}\left(\vec{E}^{\dagger}\vec{E}+\vec{B}^{\dagger}\vec{B}\right).
\end{eqnarray}
Using $\vec{E}=-\hat{k}\times\vec{B}$, one has $\mathrm{Tr}(\vec{E}^{\dagger}\vec{E})=\mathrm{Tr}(\vec{B}^{\dagger}\vec{B})$, and hence $\mathcal{E}=\mathrm{Tr}(\vec{E}^{\dagger}\vec{E})$. Substituting Eq.~(\ref{eq:E-1d}) gives
\begin{eqnarray}\label{eq:energy-modulation}
\mathcal{E}(\theta)&=&\mathcal{E}_0+2\,\mathrm{Re}\left(\mathcal{Z}\,{\rm e}^{{\rm i}\theta}\right),
\end{eqnarray}
where
\begin{eqnarray}
\mathcal{E}_0&=&\mathrm{Tr}\left(\vec{E}_1^{\dagger}\vec{E}_1+\vec{E}_2^{\dagger}\vec{E}_2\right),\nonumber\\
\mathcal{Z}&=&\mathrm{Tr}\left(\vec{E}_1^{\dagger}\vec{E}_2\right).
\end{eqnarray}
Thus, although the field strength contains the frequencies $\omega$ and $2\omega$, its Hermitian energy density contains a phase-independent part and an interference modulation at the difference frequency $2\omega-\omega=\omega$. No $2\omega$ or higher-frequency term occurs in $\mathcal{E}(\theta)$ for this double-frequency field.

The phase-independent part has a transparent decomposition. Let
\begin{eqnarray}
\vec{R}_{0\perp}&=&\vec{R}_0-(\vec{R}_0\cdot\hat{k})\hat{k},\nonumber\\
|\vec{R}_{0\perp}|^2&\equiv&\vec{R}_{0\perp}^{\,*}\cdot\vec{R}_{0\perp},\qquad
|\vec{u}|^2\equiv\vec{u}^{\,*}\cdot\vec{u}.
\end{eqnarray}
Since $\mathrm{Tr}(\mathcal{C})=\mathrm{Tr}(\mathcal{D})=0$, the identity component does not interfere with the traceless color components, and one obtains
\begin{eqnarray}\label{eq:energy-mean-decomposition}
\mathcal{E}_0&=&k^2|\vec{R}_{0\perp}|^2\mathrm{Tr}(\openone)
+k^2|\vec{u}|^2\mathrm{Tr}(\mathcal{C}^{\dagger}\mathcal{C})\nonumber\\
&&+g^2\hbar^2|\vec{u}|^2\mathrm{Tr}(\mathcal{D}^{\dagger}\mathcal{D}).
\end{eqnarray}
Therefore, the phase-averaged energy density over one period is
\begin{eqnarray}\label{eq:average-energy-density}
\overline{\mathcal{E}}&\equiv&\frac{1}{2\pi}\int_0^{2\pi}\mathcal{E}(\theta)\,d\theta=\mathcal{E}_0.
\end{eqnarray}
In the present gauge representation, the last term in Eq.~(\ref{eq:energy-mean-decomposition}) is the contribution of the nonlinear second harmonic,
\begin{eqnarray}\label{eq:second-harmonic-energy}
\mathrm{Tr}(\vec{E}_2^{\dagger}\vec{E}_2)=g^2\hbar^2|\vec{u}|^2\mathrm{Tr}(\mathcal{D}^{\dagger}\mathcal{D})\geq0.
\end{eqnarray}
Thus the second harmonic gives a non-negative contribution of order $g^2$ to the phase-averaged energy in this representation. The separation of $\mathcal{E}_0$ into fundamental and second-harmonic pieces is gauge dependent, whereas the total phase average $\overline{\mathcal{E}}$ is determined by the gauge-invariant energy-density profile.

The phase-dependent part is fixed by the Hermitian overlap of the two harmonics. Since $\mathrm{Tr}(\mathcal{D})=0$, one finds
\begin{eqnarray}\label{eq:energy-overlap}
\mathcal{Z}={\rm i}kg\hbar|\vec{u}|^2\mathrm{Tr}(\mathcal{C}^{\dagger}\mathcal{D}).
\end{eqnarray}
Consequently, the existence of a second harmonic, $\mathcal{D}\neq0$, does not by itself require a modulated energy density: the modulation is present precisely when $\mathrm{Tr}(\mathcal{C}^{\dagger}\mathcal{D})\neq0$. In particular, for the genuinely non-Abelian subbranch of Case~(vi), $\mathcal{D}=\kappa\mathcal{C}$ with $\kappa\neq0$, and therefore
\begin{eqnarray}\label{eq:case-vi-energy-overlap}
\mathcal{Z}={\rm i}kg\hbar|\vec{u}|^2\kappa\,\mathrm{Tr}(\mathcal{C}^{\dagger}\mathcal{C})\neq0.
\end{eqnarray}
Hence every genuinely non-Abelian solution in Case~(vi) has a nonuniform gauge-invariant energy-density profile. For Case~(iii), by contrast, $\mathcal{D}\neq0$ does not force the Hermitian overlap to be nonzero, so both modulated and unmodulated energy-density profiles are possible.

Writing Eq.~(\ref{eq:energy-modulation}) as
\begin{eqnarray}
\mathcal{E}(\theta)&=&\mathcal{E}_0+2|\mathcal{Z}|\cos\left(\theta+\arg\mathcal{Z}\right),
\end{eqnarray}
the maximum and minimum energy densities over one period are
\begin{eqnarray}
\mathcal{E}_{\rm max}=\mathcal{E}_0+2|\mathcal{Z}|,\qquad \mathcal{E}_{\rm min}=\mathcal{E}_0-2|\mathcal{Z}|.
\end{eqnarray}
For a nontrivial wave with $\mathcal{E}_0>0$, the dimensionless modulation depth is
\begin{eqnarray}\label{eq:modulation-depth}
\frac{\mathcal{E}_{\rm max}-\mathcal{E}_{\rm min}}{\mathcal{E}_{\rm max}+\mathcal{E}_{\rm min}}
&=&\frac{2|\mathcal{Z}|}{\mathcal{E}_0}.
\end{eqnarray}
By the Cauchy--Schwarz inequality,
\begin{eqnarray}
|\mathcal{Z}|^2\leq\mathrm{Tr}(\vec{E}_1^{\dagger}\vec{E}_1)\,\mathrm{Tr}(\vec{E}_2^{\dagger}\vec{E}_2),
\end{eqnarray}
and therefore
\begin{eqnarray}\label{eq:modulation-bound}
0\leq\frac{2|\mathcal{Z}|}{\mathcal{E}_0}
\leq\frac{2\sqrt{\mathrm{Tr}(\vec{E}_1^{\dagger}\vec{E}_1)\mathrm{Tr}(\vec{E}_2^{\dagger}\vec{E}_2)}}{\mathrm{Tr}(\vec{E}_1^{\dagger}\vec{E}_1)+\mathrm{Tr}(\vec{E}_2^{\dagger}\vec{E}_2)}\leq1.
\end{eqnarray}
The limiting value one corresponds to $\mathcal{E}_{\rm min}=0$; thus a local zero of the energy density can occur only when the modulation bound is saturated. The double-frequency field therefore has two distinct energy effects: the nonlinear second harmonic increases the phase-averaged energy by the positive term in Eq.~(\ref{eq:second-harmonic-energy}), while the Hermitian overlap between the two harmonics controls a bounded gauge-invariant modulation of the energy-density profile.

The energy density obtained above is finite everywhere. The total energy is infinite because these ideal plane waves extend over all space without decaying. For such idealized waves, the usual requirement is a finite local energy density. The same situation occurs for classical electromagnetic plane waves. Using $\vec{B}=\hat{k}\times\vec{E}$ and $\hat{k}\cdot\vec{E}=0$, we obtain the energy flux
\begin{eqnarray}\label{eq:wave-energy-flux}
\vec{\mathcal{S}}
&\equiv&c\,\mathrm{Re}\,\mathrm{Tr}(\vec{E}^{\dagger}\times\vec{B})
=c\hat{k}\mathcal{E},\nonumber\\
\partial_t\mathcal{E}+\vec{\nabla}\cdot\vec{\mathcal{S}}&=&0,
\end{eqnarray}
where the continuity equation follows from the dependence on $\hat{k}\cdot\vec{r}-ct$.

For the wave profiles in Sec.~\ref{sec:profiles}, the energy density is
\begin{eqnarray}\label{eq:profile-energy-density}
\mathcal{E}_p&=&|\vec{u}|^2\mathrm{Tr}(\Psi^{\dagger}\Psi).
\end{eqnarray}
The example in Eq.~(\ref{eq:profile-nonabelian-example}) gives $\mathcal{E}_p=|p'|^2+g^2|p|^4$. If the smooth function $p$ vanishes outside a finite interval, the pulse has finite energy per unit transverse area,
\begin{eqnarray}\label{eq:pulse-fluence}
\mathscr{E}_{\perp}
&=&\int_{-\infty}^{\infty}\mathcal{E}_p(z-ct)\,dz\nonumber\\
&=&\int_{-\infty}^{\infty}\mathcal{S}_z(z_0,t)\,dt<\infty.
\end{eqnarray}
This is also the time-integrated energy flux through unit area at $z=z_0$. The total energy remains infinite because the transverse plane is unbounded.

These exact pulses, with different shapes and durations, provide useful references for checking numerical YM calculations. The numerical fields and energy flux can be compared directly with the exact expressions. These solutions can also be used as backgrounds for further calculations, as illustrated by the probe-gluon example in Discussion~4.

\emph{Discussion 4: A Zero-Action Critical Family of Non-Abelian Waves.---}To isolate the genuinely non-Abelian sector, we set $\vec{R}_0=0$, since the identity component is an independent Abelian wave. Fix a solution in Family~II and consider the common rescaling $\vec{\beta}\rightarrow s\vec{\beta}$ and $\vec{\ell}\rightarrow s\vec{\ell}$ with $s\geq0$. The master constraint in Eq.~(\ref{eq:master-complex-constraint}) is homogeneous of degree three under this rescaling, so every $s$ gives another exact solution. A general common complex phase multiplying $\vec{\beta}$ and $\vec{\ell}$ is equivalent to a shift of the wave phase $\theta$; the real parameter $s$ therefore parametrizes this amplitude direction. Using the amplitudes $\vec{E}_1$ and $\vec{E}_2$ of the reference member $s=1$ defined in Discussion~3, the color-electric field along this family is
\begin{eqnarray}\label{eq:scaled-E-family}
\vec{E}_s
&=&s\vec{E}_1\,{\rm e}^{{\rm i}\theta}
+s^2\vec{E}_2\,{\rm e}^{2{\rm i}\theta}.
\end{eqnarray}
Thus the fundamental component scales as $s$, whereas the nonlinear second harmonic scales as $s^2$. For every $s>0$, the genuinely non-Abelian condition $\vec{\beta}\times\vec{\ell}\neq0$ remains satisfied, while $s=0$ is the vacuum.

Denote the corresponding gauge potential by $A_\mu(s)$. Each $A_\mu(s)$ satisfies the stationary YM equation of the holomorphic action on the complexified field space,
\begin{eqnarray}\label{eq:complex-YM-action}
S_{\mathbb C}[A]
&\equiv&
-\frac14\int d^4x\,\mathrm{Tr}(F_{\mu\nu}F^{\mu\nu}).
\end{eqnarray}
Moreover, $\hat{k}\cdot\vec{B}=0$ and $\vec{E}=-\hat{k}\times\vec{B}$ give
\begin{eqnarray}\label{eq:null-invariants-F}
\mathrm{Tr}(F_{\mu\nu}F^{\mu\nu})=0
\end{eqnarray}
point by point, so $S_{\mathbb C}[A(s)]=0$ for every $s\geq0$. Whenever the boundary conditions admit a given member of the family, that member is therefore a zero-action critical configuration. The nonlinear growth of the field strength does not lift the family at the level of the holomorphic classical action.

The Hermitian energy density, however, is not flat along this family. Since the Hermitian overlap in the scaled field is $s^3\mathcal{Z}$, Eq.~(\ref{eq:energy-modulation}) becomes
\begin{eqnarray}\label{eq:energy-amplitude-family}
\mathcal{E}_s(\theta)
&=&s^2\mathrm{Tr}(\vec{E}_1^{\dagger}\vec{E}_1)
+s^4\mathrm{Tr}(\vec{E}_2^{\dagger}\vec{E}_2)\nonumber\\
&&+2s^3\mathrm{Re}\left(\mathcal{Z}\,{\rm e}^{{\rm i}\theta}\right),
\end{eqnarray}
with phase average
\begin{eqnarray}\label{eq:average-energy-amplitude}
\overline{\mathcal{E}}_s
&=&s^2\mathrm{Tr}(\vec{E}_1^{\dagger}\vec{E}_1)
+s^4\mathrm{Tr}(\vec{E}_2^{\dagger}\vec{E}_2).
\end{eqnarray}
For a genuinely non-Abelian solution, both trace factors are positive. Hence $\overline{\mathcal{E}}_s$ increases monotonically for $s>0$: the family runs continuously from the vacuum to arbitrarily large phase-averaged Hermitian energy density while remaining at zero holomorphic action. The nonlinear second-harmonic contribution dominates at large amplitude because it scales as $s^4$.

The interference between the two harmonics has a distinguished amplitude scale. From Eq.~(\ref{eq:modulation-depth}), the modulation depth along the family is
\begin{eqnarray}\label{eq:modulation-amplitude}
\frac{\mathcal{E}_{\rm max}(s)-\mathcal{E}_{\rm min}(s)}{\mathcal{E}_{\rm max}(s)+\mathcal{E}_{\rm min}(s)}
=
\frac{2s|\mathcal{Z}|}{\mathrm{Tr}(\vec{E}_1^{\dagger}\vec{E}_1)+s^2\mathrm{Tr}(\vec{E}_2^{\dagger}\vec{E}_2)}.
\end{eqnarray}
If $\mathcal{Z}=0$, the entire family is unmodulated. If $\mathcal{Z}\neq0$, the modulation depth tends to zero for both $s\rightarrow0$ and $s\rightarrow\infty$, and reaches its unique maximum at
\begin{eqnarray}\label{eq:balance-amplitude}
s_*
&=&
\sqrt{\frac{\mathrm{Tr}(\vec{E}_1^{\dagger}\vec{E}_1)}{\mathrm{Tr}(\vec{E}_2^{\dagger}\vec{E}_2)}}.
\end{eqnarray}
At $s=s_*$,
\begin{eqnarray}
 s_*^2\mathrm{Tr}(\vec{E}_1^{\dagger}\vec{E}_1)
 &=&
 s_*^4\mathrm{Tr}(\vec{E}_2^{\dagger}\vec{E}_2),
\end{eqnarray}
so the fundamental and second-harmonic contributions to the phase-averaged energy are equal. The corresponding maximal modulation depth is
\begin{eqnarray}\label{eq:max-modulation-amplitude}
&&\left.\frac{\mathcal{E}_{\rm max}(s)-\mathcal{E}_{\rm min}(s)}{\mathcal{E}_{\rm max}(s)+\mathcal{E}_{\rm min}(s)}\right|_{s=s_*}\nonumber\\
&&\quad=\frac{|\mathcal{Z}|}{\sqrt{\mathrm{Tr}(\vec{E}_1^{\dagger}\vec{E}_1)\mathrm{Tr}(\vec{E}_2^{\dagger}\vec{E}_2)}}\leq1,
\end{eqnarray}
where the inequality is precisely the Cauchy--Schwarz bound in Discussion~3. Consequently, an energy-density node occurs along the amplitude family only when
\begin{eqnarray}\label{eq:node-saturation-condition}
|\mathcal{Z}|^2
&=&
\mathrm{Tr}(\vec{E}_1^{\dagger}\vec{E}_1)\mathrm{Tr}(\vec{E}_2^{\dagger}\vec{E}_2),
\end{eqnarray}
in which case it occurs at $s=s_*$ and at $\theta+\arg\mathcal{Z}=\pi$ modulo $2\pi$.

Case~(vi) realizes this saturation identically. For the reference member $s=1$, $\mathcal{D}=\kappa\mathcal{C}$ on its genuinely non-Abelian subbranch, so
\begin{eqnarray}
\mathrm{Tr}(\vec{E}_1^{\dagger}\vec{E}_1)
&=&k^2|\vec{u}|^2\mathrm{Tr}(\mathcal{C}^{\dagger}\mathcal{C}),\nonumber\\
\mathrm{Tr}(\vec{E}_2^{\dagger}\vec{E}_2)
&=&g^2\hbar^2|\kappa|^2|\vec{u}|^2\mathrm{Tr}(\mathcal{C}^{\dagger}\mathcal{C}),\nonumber\\
|\mathcal{Z}|
&=&|kg\hbar\kappa|\,|\vec{u}|^2\mathrm{Tr}(\mathcal{C}^{\dagger}\mathcal{C}).
\end{eqnarray}
Equation~(\ref{eq:node-saturation-condition}) is therefore satisfied identically. Every genuinely non-Abelian Case~(vi) amplitude family reaches unit modulation at
\begin{eqnarray}\label{eq:case-vi-balance}
s_*&=&\frac{k}{|g|\hbar|\kappa|},
\end{eqnarray}
and contains a member with an exact energy-density node. For Case~(iii), by contrast, the saturation condition is not automatic, so the maximal modulation is generally smaller than one unless the Hermitian overlap between $\mathcal{C}$ and $\mathcal{D}$ saturates the Cauchy--Schwarz bound.

The same amplitude family has a direct semiclassical consequence.
We write $A_\mu=A_\mu(s)+a_\mu$ and expand the action
to second order in the small field $a_\mu$. The first-order term
vanishes because $A_\mu(s)$ is a stationary configuration.
The quadratic term governs the leading fluctuations in the
semiclassical expansion. In the background gauge
$D^\mu a_\mu=0$, its equation of motion is
\begin{eqnarray}\label{eq:linearized-wave-background}
D^2a_\nu+2{\rm i}g[F_{\nu\mu},a^\mu]=0,
\end{eqnarray}
where $D_\mu$ and $F_{\mu\nu}$ are evaluated on the background
$A_\mu(s)$. Because $A_\mu(s)$ is an exact continuous family of classical solutions, differentiating $D_\mu F^{\mu\nu}[A(s)]=0$ with respect to $s$ shows that $\partial A_\mu(s)/\partial s$ solves the linearized classical equations. When the boundary data do not fix $s$, the amplitude must therefore be treated as a collective coordinate of the critical family rather than as an ordinary fluctuation about an isolated saddle. Equation~(\ref{eq:average-energy-amplitude}) also shows that distinct values of $s$ have distinct SU(2)-gauge-invariant phase-averaged Hermitian energy densities, so the amplitude direction is not an ordinary SU(2) gauge orbit. At the same time, the classical factor ${\rm e}^{{\rm i}S_{\mathbb C}/\hbar}$ is independent of $s$. Therefore, in a semiclassical path integral whose boundary conditions and integration cycle admit the family, its weight along $s$ must be determined by the integration cycle, the measure, and the transverse fluctuations rather than by an $s$-dependent classical action. This zero-action but energetically nontrivial critical family is the direct reason that the present complex waves provide a useful setting for Lefschetz-thimble or related semiclassical analyses~\cite{Witten2011,Pawlowski2021}.

At leading order in the semiclassical expansion,
the quadratic action determines the gluon fluctuation modes.
Their incoming-to-outgoing mixing gives the corresponding
one-gluon propagation amplitudes. We calculate the color part
of this mixing for the non-Abelian pulse in
Eq.~(\ref{eq:profile-nonabelian-example}).
Since the background vanishes outside the pulse, the incoming
and outgoing modes are free transverse gluon waves.

We set $c=\hbar=1$ and consider a mode incident along $+x$
and polarized along $y$:
\postdisplaypenalty=10000
\begin{eqnarray}\label{eq:probe-gluon-mode}
a_2&=&Q(\xi)\,{\rm e}^{{\rm i}\omega(x-t)},
\qquad a_1=0,\nonumber\\
a_0=-a_3&=&\frac{{\rm i}gp}{\omega}[S_x,Q]\,
{\rm e}^{{\rm i}\omega(x-t)}.
\end{eqnarray}
Here $\omega>0$, $\xi=z-t$, and $Q$ is the color amplitude
of the fluctuation mode. This mode satisfies the background
gauge condition, and the quadratic fluctuation equation
(\ref{eq:linearized-wave-background}) reduces to
\begin{eqnarray*}
Q'&=&{\rm i}gp[S_y-S_x,Q].
\end{eqnarray*}
Integrating from the incoming region $\xi\to+\infty$
to the outgoing region $\xi\to-\infty$ gives
\begin{equation}\label{eq:probe-color-transport}
Q_{\rm out}=VQ_{\rm in}V^{-1},
\end{equation}
where $V={\rm e}^{-{\rm i}g(S_y-S_x)\mathcal{P}}$ and
$\mathcal{P}=\int_{-\infty}^{\infty}p(\xi)\,d\xi$.\postdisplaypenalty=0\relax

To read off the incoming-to-outgoing mode coefficients,
choose fixed color bases $S_a=\sigma_a/2$ in the two free regions.
An incoming mode with color $S_b$ emerges with
\begin{eqnarray*}
VS_bV^{-1}&=&\sum_{a=x,y,z}\alpha_{ab}S_a,\\
\alpha_{ab}&=&2\,\mathrm{Tr}
\left(S_aVS_bV^{-1}\right).
\end{eqnarray*}
With the same free-mode normalization in the incoming
and outgoing regions, $\alpha_{ab}$ is the color part
of the leading one-gluon propagation amplitude for the
chosen momentum and polarization. For example,
\begin{eqnarray*}
\alpha_{zx}&=&-\frac{1}{\sqrt{2}}
\sin\!\left(\sqrt{2}\,g\mathcal{P}\right).
\end{eqnarray*}
Under the background amplitude rescaling $p\rightarrow sp$,
we have $\mathcal{P}\rightarrow s\mathcal{P}$.
The semiclassical propagation amplitudes can therefore vary
along the family even though the classical action of every
background remains zero.

\emph{Discussion 5: The Revised Spin Angular-Momentum Waves.---}In a previous work by some of the present authors~\cite{Fan2024}, the SU(2) operator solutions of the YM equations were studied under weak- and zero-coupling approximations, and the notion of ``angular-momentum waves'' (AMW) was introduced as a non-Abelian generalization of electromagnetic waves. That analysis, however, employed the non-standard convention for the covariant derivative, \(D_\mu = \partial_\mu - {\rm i} g A_\mu\), instead of the conventional one \(D_\mu = \partial_\mu + {\rm i} g A_\mu\) used throughout the present paper (see Eq.~\eqref{eq:cova}). As a direct consequence, the field strength tensor in Ref.~\cite{Fan2024} acquired the opposite sign for the commutator term,
\(F_{\mu\nu} = \partial_\mu A_\nu - \partial_\nu A_\mu - {\rm i} g [A_\mu,A_\nu]\),
and the resulting ``magnetic'' and ``electric'' fields were written as
\begin{align}
\vec B &= \vec\nabla\times\vec A + {\rm i} g(\vec A\times\vec A),\nonumber\\
\vec E &= -\frac1c \frac{\partial\vec A}{\partial t} - \vec\nabla\varphi + {\rm i} g[\varphi,\vec A],
\end{align}
which differ by the signs of the \(g\)-dependent terms from the correct expressions in Eq.~\eqref{eq:mag-2}. This sign error propagated through the derivation and led to field expressions that are not solutions of the genuine YM equations.

With the conventional sign choice adopted in the present work, the same ansatz (\ref{eq:ansatz})
yields the corrected fields given by Eqs.~\eqref{eq:B-1c} and \eqref{eq:E-1c}:
\begin{eqnarray}
\vec B(\vec r,t)
&=& {\rm i}\big[(\vec k\times\vec R_0)\openone+(\vec\beta\cdot\vec S)(\vec k\times\vec u)\big] {\rm e}^{{\rm i}\theta}\nonumber\\
&& - g\hbar\big[(\vec\beta\times\vec\ell)\cdot\vec S\big](\hat k\times\vec u)\,{\rm e}^{2 {\rm i}\theta}, \label{eq:B-2}\\
\vec E(\vec r,t) &=& -\hat k\times\vec B(\vec r,t),\label{eq:E-2}
\end{eqnarray}
subject to the constraints \(\vec R_a=\beta_a\vec u+\ell_a\hat k\) \((a=1,2,3)\), \(\vec u\cdot\hat k=0\), and the genuine non-Abelian condition:
{\(\vec{u}\neq0,\ \vec{\beta}\neq0,\ \vec{\beta}\times\vec{\ell}\neq0\).}
The crucial difference is that the second-harmonic amplitude is now controlled by the operator \((\vec\beta\times\vec\ell)\cdot\vec S\) and the transverse vector \(\vec u\).

Importantly, the corrected expressions are not merely a cosmetic sign flip; they are an integral part of the complete classification presented in this work. In particular, the genuinely non-Abelian branch (Family~II) emerges only when the above conditions are imposed. The erroneous signs in Ref.~\cite{Fan2024} would have masked the correct algebraic constraints and prevented the identification of the truly non-Abelian propagating modes. Thus, the present revision not only fixes a technical inconsistency but also demonstrates that the previously called ``angular-momentum waves'' are, after correction, special cases of our exact solutions --- and they become genuinely non-Abelian precisely when $\vec{\beta}\times\vec{\ell}\neq0$, in accordance with Eq.~(\ref{eq:SU2-reducibility-condition}).

Eqs. (\ref{eq:B-2}) and (\ref{eq:E-2}) are the revised spin angular-momentum waves if $\vec{S}$ was viewed as the usual spin operator. Nevertheless, the physical picture suggested in Ref.~\cite{Fan2024} --- that such waves might be realized through the oscillation of spin angular momentum, e.g. via the ``spin Zitterbewegung'' of Dirac electrons --- remains an interesting possibility. The corrected fields thus provide a consistent and exact foundation for further theoretical and experimental studies of these spin-coupled non-Abelian waves.

\section{Conclusion}\label{sec:VI}

In this work, we have performed a systematic study of exact propagating wave solutions to the SU(2) YM equations in vacuum. By adopting a simple yet powerful ansatz (\ref{eq:ansatz}) for the gauge potentials, we reduced the full nonlinear YM equations to a set of algebraic constraints. Solving these constraints yielded a complete classification of solutions, which fall into two broad families.

Family~I consists of Cases~(i),~(ii),~(iv), and~(v), together with the subbranches of Cases~(iii) and~(vi) satisfying $\vec{\beta}\times\vec{\ell}=0$. Their traceless gauge potentials contain only one fixed color generator, and the corresponding field strengths reduce to those of ordinary Maxwell plane waves, possibly with matrix-valued amplitudes.

The genuinely non-Abelian family, Family~II, is characterized by Eq.~(\ref{eq:non-Abelian-condition}) and occurs in the subbranches of Cases~(iii) and~(vi) with $\vec{\beta}\times\vec{\ell}\neq0$. Case~(iii) has circular transverse polarization, while Case~(vi) has $\vec{u}\cdot\vec{u}\neq0$ and $\vec{\beta}\cdot\vec{\beta}=0$. These solutions cannot be reduced to a single fixed color generator by an SU(2) gauge transformation and propagate at the speed of light with the standard dispersion relation $\omega=kc$. Their field strengths satisfy $\mathrm{Tr}(F_{\mu\nu}F^{\mu\nu})=\mathrm{Tr}(F_{\mu\nu}\widetilde F^{\mu\nu})=0$, while the Hermitian energy density can remain nonzero. In the present gauge, the nonlinear commutator term generates a second harmonic, and the phase-averaged energy density and modulation depth quantify the resulting energy distribution. A common amplitude rescaling further generates the zero-action critical family of Discussion~4. This family connects the vacuum to genuinely non-Abelian waves, while the phase-averaged Hermitian energy density grows without bound with the amplitude.

Our results establish a direct and nontrivial connection between the recently discovered static spin-dependent solutions of the SU(2) YM equations --- where \(\vec{A}=k(\vec{r}\times\vec{S})/r^2\) and \(\varphi=\kappa/r\) --- and propagating wave solutions. The spin degree of freedom, encoded in the operators \(S_x,S_y,S_z\), plays an essential role in enabling the non-Abelian self-interaction to manifest in the wave dynamics. This link suggests a deeper interplay between the algebraic structure of the gauge group and the polarization properties of the waves, which may be relevant for understanding non-Abelian radiation and energy transport in strongly coupled gauge theories.

Compared to earlier studies on non-Abelian plane waves~\cite{Coleman1977,Guven1980,OhTeh1979,OhTeh1985,OhLaiTeh1986} and the recent progressive wave solutions by Rabinowitch~\cite{Rabinowitch2024,Rabinowitch2025a,Rabinowitch2026}, our approach offers several distinct advantages. The ansatz is extremely simple and leads to algebraic rather than differential constraints, allowing for a complete and transparent classification. Moreover, the non-Abelian nature of the solutions is explicitly controlled by a set of algebraic conditions, which makes it straightforward to identify exactly when a solution is genuinely non-Abelian versus gauge-equivalent to an Abelian one. This clarity may facilitate future studies of non-Abelian wave interactions, scattering, and stability.

The same algebraic constraints also allow arbitrary smooth wave profiles, including pulses of different shapes and durations. We have constructed a complex external current that acts for a finite time and generates a non-Abelian pulse from vacuum. The pulse then leaves the source region and propagates freely. These exact solutions provide useful references for checking numerical YM calculations. Using a non-Abelian pulse as a background, we have also obtained an explicit relation between the incoming and outgoing color amplitudes of a probe gluon. This relation can change with the pulse amplitude even though the background action remains zero.

Furthermore, recent experimental progress in creating synthetic non-Abelian gauge fields for ultracold atoms~\cite{Goldman2014,ZhangZhuZhaoYanZhu2018} raises the intriguing possibility that analogs of our wave solutions could be realized in laboratory settings. Although a direct implementation would require careful engineering of the spin-orbit coupling and the gauge potentials, the algebraic structure we have uncovered may provide useful guidance for designing such experiments.

Several directions remain open for future investigation. First, Eq.~(\ref{eq:linearized-wave-background}) provides a direct starting point for studying the stability and fluctuation spectrum of the genuinely non-Abelian waves, including the propagation of their energy-density modulation. Second, the zero-action critical family found in Discussion~4 motivates a study of its noncompact amplitude direction in gauge-fixed semiclassical path integrals and Lefschetz-thimble decompositions for specified boundary conditions. Third, the scattering of two such non-Abelian waves could reveal novel phenomena such as color-charge exchange or soliton-like interactions. Fourth, one could explore generalizations to larger gauge groups, such as SU(3), or include fermionic matter fields to study how the wave solutions interact with charged particles.

In summary, we have provided a complete classification of exact wave solutions of the SU(2) YM equations, identifying a distinguished family of genuinely non-Abelian propagating waves. These solutions enrich the known repertoire of exact solutions and offer a clear framework for understanding the interplay between non-Abelian gauge symmetry and wave propagation.

\begin{acknowledgments}
This work is supported by the Quantum Science and Technology-National Science and Technology Major Project (Grant No. 2024ZD0301000), and the National Natural Science Foundation of China (Grant No. 12275136).
\end{acknowledgments}



\begin{thebibliography}{99}

\bibitem{Yang1954}
C. N. Yang and R. L. Mills,
\emph{Conservation of Isotopic Spin and Isotopic Gauge Invariance},
\href{https://link.aps.org/doi/10.1103/PhysRev.96.191}{Physical Review \textbf{96}, 191 (1954)}.

\bibitem{Weinberg1995}
S. Weinberg,
\emph{The Quantum Theory of Fields, Vol. 2: Modern Applications}
(Cambridge University Press, 1995).

\bibitem{Zee2010}
A. Zee,
\emph{Quantum Field Theory in a Nutshell}, 2nd ed.
(Princeton University Press, 2010).

\bibitem{tHooft1974}
G. 't Hooft,
\emph{Magnetic monopoles in unified gauge theories},
\href{https://doi.org/10.1016/0550-3213(74)90486-6}{Nucl. Phys. B \textbf{79}, 276 (1974)}.

\bibitem{Polyakov1974}
A. M. Polyakov,
\emph{Particle spectrum in quantum field theory},
\href{http://jetpletters.ru/ps/1789/article_27297.shtml}{JETP Lett. \textbf{20}, 194 (1974)}.

\bibitem{JuliaZee1975}
B. Julia and A. Zee,
\emph{Poles with both magnetic and electric charges in non-Abelian gauge theory},
\href{https://doi.org/10.1103/PhysRevD.11.2227}{Phys. Rev. D \textbf{11}, 2227 (1975)}.


\bibitem{BPST1975}
A. A. Belavin, A. M. Polyakov, A. S. Schwartz, and Yu. S. Tyupkin,
\emph{Pseudoparticle solutions of the Yang-Mills equations},
\href{https://doi.org/10.1016/0370-2693(75)90163-X}{Phys. Lett. B \textbf{59}, 85 (1975)}.


\bibitem{ADHM1978}
M. F. Atiyah, N. J. Hitchin, V. G. Drinfeld, and Yu. I. Manin,
\emph{Construction of instantons},
\href{https://doi.org/10.1016/0375-9601(78)90141-X}{Phys. Lett. A \textbf{65}, 185 (1978)}.


\bibitem{NielsenOlesen1973}
H. B. Nielsen and P. Olesen,
\emph{Vortex-line models for dual strings},
\href{https://doi.org/10.1016/0550-3213(73)90350-7}{Nucl. Phys. B \textbf{61}, 45 (1973)}.

\bibitem{WuYang1969}
T. T. Wu and C. N. Yang,
\emph{Some solutions of the classical isotopic gauge field equations},
in \emph{Properties of Matter Under Unusual Conditions}, edited by H. Mark and S. Fernbach (Interscience, New York, 1969), pp. 349-354.

\bibitem{Coleman1977}
S. Coleman,
\emph{Non-Abelian plane waves},
\href{http://doi.org/10.1016/0370-2693(77)90344-6}{Phys. Lett. B \textbf{70}, 59 (1977)}.

\bibitem{Guven1980}
R. G\"uven,
\emph{Solutions for gravity coupled to non-Abelian plane waves},
\href{https://doi.org/10.1103/PhysRevD.19.471}{Phys. Rev. D \textbf{19}, 471 (1979)}.

\bibitem{OhTeh1979}
C. H. Oh and R. Teh,
\emph{Periodic solutions of the Yang--Mills field equations},
\href{https://doi.org/10.1016/0370-2693(79)90025-X}{Phys. Lett. B  \textbf{87}, 83 (1979)}.

\bibitem{OhTeh1985}
C. H. Oh and R. Teh,
\emph{Nonabelian progressive waves},
\href{https://doi.org/10.1063/1.526576}{J. Math. Phys. \textbf{26}, 841 (1985)}.

\bibitem{OhLaiTeh1986}
C. H. Oh, C. H. Lai, and R. Teh,
\emph{Color radiation in the classical Yang-Mills theory},
\href{https://doi.org/10.1103/PhysRevD.33.1133}{Phys. Rev. D \textbf{33}, 1133 (1986)}.

\bibitem{Rabinowitch2024}
A. S. Rabinowitch,
\emph{On a new class of progressive waves in Yang--Mills fields with SU(2) symmetry},
\href{https://doi.org/10.1016/j.nuclphysb.2024.116505}{Nucl. Phys. B \textbf{1001}, 116505 (2024)}.

\bibitem{Rabinowitch2025a}
A. S. Rabinowitch,
\emph{On a new class of non-Abelian transverse progressive waves},
\href{https://doi.org/10.1016/j.aop.2025.170149}{Ann. Phys. \textbf{480}, 170149 (2025)}.

\bibitem{Rabinowitch2026}
A. S. Rabinowitch,
\emph{On a wide class of solutions of SU(2) Yang-Mills equations describing non-Abelian progressive waves},
\href{https://doi.org/10.1016/j.nuclphysb.2025.117236}{Nucl. Phys. B \textbf{1022}, 117236 (2026)}.

\bibitem{Rabinowitch2019}
A. S. Rabinowitch,
\emph{On a new class of non-Abelian expanding waves},
\href{https://doi.org/10.1016/j.physletb.2008.05.044}{Phys. Lett. B \textbf{664}, 295 (2008)}.


\bibitem{ChenFanXie2025}
J. L. Chen, X. Y. Fan, and X. R. Xie,
\emph{Spin vector potential and spin Aharonov-Bohm effect},
\href{https://doi.org/10.1016/j.fmre.2023.10.003}{Fundamental Research \textbf{5}, 2500 (2025)}.

\bibitem{Aharonov1959} Y. Aharonov and D. Bohm,
\emph{Significance of Electromagnetic Potentials in the Quantum Theory},
\href{http://dx.doi.org/10.1103/PhysRev.115.485}{Phys. Rev. \textbf{115}, 485 (1959)}.



\bibitem{ZhouZhangOhChen2025a}
J. L. Zhou, Y. X. Zhang, C. H. Oh, and J. L. Chen,
\emph{Exactly Solvable Quantum Model with Spin-Dependent Coulomb Interaction},
\href{https://doi.org/10.3390/sym18061047}{Symmetry \textbf{18}, 1047 (2026)}.

\bibitem{ZhangChen2026a}
Y. X. Zhang and J. L. Chen,
\emph{Exact Solutions of the SU(2) Yang--Mills Equations from a Static Ansatz},
\href{https://arxiv.org/abs/2604.15110}{Preprint arXiv: 2604.15110 (2026)}.

\bibitem{1999Jackson}
J. D. Jackson,
\emph{Classical Electrodynamics}, 3rd ed.
(Wiley, New York, 1999).


\bibitem{Witten2011}
E. Witten,
\emph{Analytic continuation of Chern--Simons theory},
\href{https://doi.org/10.1090/amsip/050/19}{AMS/IP Stud. Adv. Math. \textbf{50}, 347 (2011)}.

\bibitem{Pawlowski2021}
J. M. Pawlowski, M. Scherzer, C. Schmidt, F. P. G. Ziegler, and F. Ziesch\'e,
\emph{Simulating Yang--Mills theories with a complex coupling},
\href{https://doi.org/10.1103/PhysRevD.103.094505}{Phys. Rev. D \textbf{103}, 094505 (2021)}.

\bibitem{AdamoIldertonMacLeod2021}
T. Adamo, A. Ilderton, and A. J. MacLeod,
\emph{One-loop multicollinear limits from 2-point amplitudes on self-dual backgrounds},
\href{https://doi.org/10.1007/JHEP12(2021)207}{J. High Energy Phys. \textbf{12}, 207 (2021)}.

\bibitem{Fan2024}
X. Y. Fan, X. R. Xie, and J. L. Chen,
\emph{Predicting angular-momentum waves based on Yang-Mills equations},
\href{https://doi.org/10.1016/j.rinp.2023.107300}{Results in Physics \textbf{56}, 107300 (2024)}.


\bibitem{Goldman2014}
N. Goldman, G. Juzeli\={u}nas, P. \"Ohberg, and I. B. Spielman,
\emph{Light-induced gauge fields for ultracold atoms},
\href{https://doi.org/10.1088/0034-4885/77/12/126401}{Rep. Prog. Phys. \textbf{77}, 126401 (2014)}.

\bibitem{ZhangZhuZhaoYanZhu2018}
D. W. Zhang, Y. Q. Zhu, Y. X. Zhao, H. Yan, and S. L. Zhu,
\emph{Topological quantum matter with cold atoms},
\href{https://doi.org/10.1080/00018732.2019.1594094}{Adv. Phys. \textbf{67}, 253 (2018)}.

\end{thebibliography}
\end{document}